\documentclass[aps,prapplied,reprint,longbibliography, amsmath,amssymb,floatfix,flushbottom]{revtex4-2}
\usepackage[T1]{fontenc}
\usepackage[utf8]{inputenc}
\usepackage[expansion=false]{microtype}
\usepackage{xcolor}
\usepackage{graphicx}
\usepackage{braket,dsfont,bm}
\newcommand{\mathbbm}[1]{\mathds{#1}}
\usepackage{amsthm}
\usepackage{booktabs,array,multirow,siunitx}
\usepackage[hidelinks]{hyperref}
\graphicspath{{figures/}}
\newtheorem{theorem}{Theorem}

\newtheorem{lemma}{Lemma}


\begin{document}
\title{Experimentally Detecting Noisy Entanglement without Full State Tomography}
\author{Yan-Han Yang}
\author{Zhi-Bo Chen}
\author{Xin-Zhu Liu}
\author{Jun-Li Jiang}
\author{Xue Yang}
\affiliation{Southwest Jiaotong University, School of Information Science and Technology, Chengdu 610031, China}
\author{Shao-Ming Fei}
\email{feishm@cnu.edu.cn}
\affiliation{Capital Normal University, School of Mathematical Sciences, Beijing 100048, China}
\affiliation{Max Planck Institute for Mathematics in the Sciences, Leipzig 04103, Germany}
\author{Zhihao Ma}
\email{mazhihao@sjtu.edu.cn}
\affiliation{Shanghai Jiao Tong University, School of Mathematical Sciences, MOE-LSC, Shanghai 200240, China}
\author{Ming-Xing Luo}
\email{mxluo@swjtu.edu.cn}
\affiliation{Southwest Jiaotong University, School of Information Science and Technology, Chengdu 610031, China}
\affiliation{Hefei National Laboratory, Hefei 230026, China}

\begin{abstract}
Quantifying entanglement in realistic noisy environments remains a central challenge in both fundamental quantum science and quantum technologies. 
In this paper, we devise an efficient method for characterizing noisy entanglement directly from measurement correlations, without the need for density matrix reconstruction. We construct an entanglement measure utilizing nonlinear two-body correlators and their convex roof extension. For two-qubit states, we derive a tight, experimentally accessible lower bound that enables entanglement certification without tomography, and show that the nonlinear correlator, even without convex roof optimization, can closely approximate both the entanglement of formation and the Tsallis-2 entanglement under moderate noise conditions. We further extend this framework to the detection and quantification of genuine multipartite entanglement in noisy generalized GHZ states. Additionally, we reveal profound connections between these correlation-based quantities and Bell nonlocality, intrinsic quantum randomness, as well as preparation uncertainty relations. Theoretical predictions are experimentally validated using a two-photon polarization-entangled platform, illustrating the practical applicability of our framework for near-term quantum devices.
\end{abstract}
\maketitle

\section{Introduction}
\label{sect:intro}

In contrast to classical correlations, entanglement can generate nonlocal correlations between spatially separated systems that defy explanation within the framework of any local hidden-variable theory~\cite{Einstein1935,Bell1964}. Beyond its fundamental significance, entanglement is now firmly established as a cornerstone resource for quantum information processing, enabling tasks such as secure quantum communication~\cite{Bennett1993}, superdense coding~\cite{Bennett1992}, and quantum networks~\cite{Gisin2002,Wehner2018}. Experimental violations of specific Bell inequalities have further provided device-independent evidence confirming that such nonlocal quantum correlations can be reliably prepared and harnessed for practical applications~\cite{Hensen2015,Giustina2015}.

Entanglement verification and quantification constitute fundamental tasks in quantum information science. For qualitative detection, entanglement witnesses provide a practical, albeit state-dependent,  approach~\cite{Peres1996,Horodecki1996}, as they generally require prior knowledge of the target state. For quantitative characterization, various entanglement measures have been proposed, including entanglement entropy~\cite{Vedral1997}, concurrence~\cite{Wootters1998}, and logarithmic negativity~\cite{Vidal2002}. These measures have found widespread application across both quantum information processing~\cite{Kanitschar2025,Cao2023} and fundamental physics exploration~\cite{QFT,RT1,Walter2016}.

Despite these significant advances, many established approaches to entanglement characterization rely, either explicitly or implicitly, on sufficiently complete prior information about the quantum state in order to construct suitable entanglement criteria or witnesses~\cite{Friis2019,Cao2024,Zhang2024,SH2022,Xu2014}. This reliance presents two critical challenges in the current noisy intermediate-scale quantum (NISQ) era. First, any entanglement prepared in the laboratory is unavoidably degraded by experimental imperfections, decoherence, and ubiquitous environmental noise. Second, full state tomography requires a large number of measurements that scales exponentially with system size~\cite{Gross2010}, rendering it infeasible for large systems. To partially mitigate this scalability challenge, several lower bounds have been established for estimating entanglement measures~\cite{GuhneReimpellWerner2007,GittsovichGuhne2010,deVicente2008CM} as well as for genuine multipartite entanglement measures~\cite{ZhangPRL2022}. An alternative approach utilizes correlation-tensor methods for multi-qubit entanglement quantification~\cite{Hassan2008} and detection~\cite{Laskowski2011}. However, these existing results either entail additional computational optimization and experimental resources, or yield bounds that lack sufficient tightness. These inherent limitations strongly motivate the exploration of more practical approaches for characterizing entanglement in realistic experimental settings.

\begin{figure}[!htbp]
\centering
\includegraphics[width=\linewidth]{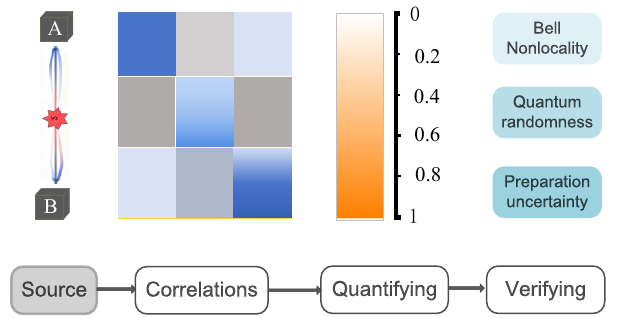}
 
\caption{Conceptual illustration of our approach. Standard Pauli measurements are performed on a bipartite quantum state produced by an unknown source $S$. The resulting joint correlation  $\langle \sigma_i \otimes \sigma_j \rangle$ is used to estimate a nonlinear correlator that directly and closely approximates entanglement (color scale) without full state reconstruction. This correlation-based quantity further connects to Bell nonlocality, quantum randomness, and uncertainty relations.}
\label{Figure1}
\end{figure}

Entanglement characterization without full state tomography has been investigated through precision-optimal statistical estimation~\cite{Brida2010,Virzi2019}, incomplete tomography~\cite{Teo2012}, multicopy witnesses~\cite{Bartkiewicz2015}, statistical-speed criteria~\cite{Pezze2016}, machine learning~\cite{Gray2018}, and tensor-network sampling~\cite{Feldman2022}. These studies provide different routes to entanglement detection and estimation, but some require prior knowledge of the state family or are limited to two-qubit systems. Meanwhile, connections between entanglement, uncertainty, and nonlocality~\cite{Cohen2020} have been explored through local uncertainty criteria~\cite{Hofmann2003}, entropic uncertainty relations~\cite{Li2011}, joint-measurement uncertainty~\cite{Matsuyama2021}, and relativistic-independence bounds~\cite{Carmi2019,Atzori2024}. 

In this paper,  we address these challenges by introducing a correlation-based method for characterizing noisy entanglement without full state tomography. We first prove that a specific nonlinear function of two-body correlators, together with its convex roof extension~\cite{Horodecki2009}, defines a valid entanglement measure. Subsequently, we derive a tight, experimentally accessible lower bound for arbitrary two-qubit noisy entanglement, enabling entanglement certification solely from correlation data. We then demonstrate that the present correlator evaluated without convex roof optimization can closely approximate both the entanglement of formation and the Tsallis-$2$ entanglement whenever the noise strength is moderate, going beyond existing methods~\cite{Guhne2009,EntanglementWitness,SH2022,Horodecki2009}. Furthermore, we generalize this method to the certification and approximation of genuine multipartite entanglement in noisy GHZ-states. The resulting quantities have interesting relationships with other fundamental manifestations of quantumness, including Bell nonlocality, quantum randomness, and uncertainty relations (see Figure \ref{Figure1}). We finally validate theoretical predictions through experiments conducted on a two-photon polarization-entangled platform, conclusively confirming the practical applicability of our approach.

\section{Entanglement quantifications from correlations of two-qubit states}

To illustrate the main idea, we consider two-qubit generalized Werner states~\cite{Werner}, a paradigmatic model for realistic entanglement subjected to white noise, defined as:
\begin{equation}\label{Werner2}
\rho_v = (1-v)\ket{\psi(\theta)}\bra{\psi(\theta)} + \frac{v}{4}\mathbbm{1}_4,
\end{equation}
where $\ket{\psi(\theta)} = \cos\theta\ket{00} + \sin\theta\ket{11}$, $v \in (0,1)$ denotes the noise strength, and $\mathbbm{1}_4$ is the $4 \times 4$ identity matrix. These states constitute one of the most important resources for quantum key distribution~\cite{E91,Bennett1993}, quantum error correction~\cite{Gottesman1999}, and quantum networks~\cite{Wehner2018}. The conventional approach to quantifying entanglement in such mixed states relies on the entanglement of formation~\cite{Wootters1998,Horodecki2009}, defined as $E_F(\rho) = h_2\bigl(\frac{1+\sqrt{1-\mathcal{C}(\rho)^2}}{2}\bigr)$, where $h_2(x) = -x\log_2 x - (1-x)\log_2(1-x)$ denotes the binary entropy and $\mathcal{C}(\rho)$ is the concurrence \cite{Horodecki2009}. However, this method generally necessitates full state tomography, and existing lower bounds for entanglement measures lack sufficient tightness.

Our approach, in contrast, leverages directly accessible two-body correlations, entirely circumventing the need for full state tomography. Specifically, we construct a $3 \times 3$ correlation matrix $C = (C_{ij})$ with entries $C_{ij} = \mathrm{Tr}\bigl[(\sigma_i \otimes \sigma_j)\rho\bigr]$ for $i,j \in \{1,2,3\}$, where $\sigma_1, \sigma_2, \sigma_3$ denote the Pauli matrices $X, Y, Z$, respectively. We then prove that the quantity 
\begin{align}
L =& |C_{11}C_{22}C_{33} + C_{12}C_{23}C_{31} + C_{13}C_{21}C_{32} \notag \\
&- C_{11}C_{23}C_{32} - C_{12}C_{21}C_{33} - C_{13}C_{22}C_{31}|^{1/3}
\label{eq:L}
\end{align}
together with its convex roof extension for mixed states~\cite{Horodecki2009}, defines a valid entanglement measure. 

\begin{theorem}\label{Theorem 1}
For any two-qubit pure state $\ket{\psi}$, define the quantity \begin{align}\label{eq:determinant-based}
E_C(\ket{\psi})=\lvert\det C(\ket{\psi})\rvert^{1/3}=L(\ket{\psi}), 
\end{align}
and further extend to mixed states via the convex roof~\cite{Horodecki2009}:
\begin{align}
  E_C(\rho)
  = \min_{\{p_i,\ket{\psi_i}\}}\sum_i p_i\,E_C(\ket{\psi_i}),
\end{align}
where the minimum is over all pure-state decompositions
$\rho=\sum_i p_i\ket{\psi_i}\!\bra{\psi_i}$.
The quantity $E_C(\rho)$ is an entanglement measure.
\end{theorem}

\begin{figure}[!htbp]
\centering
\includegraphics[width=\linewidth]{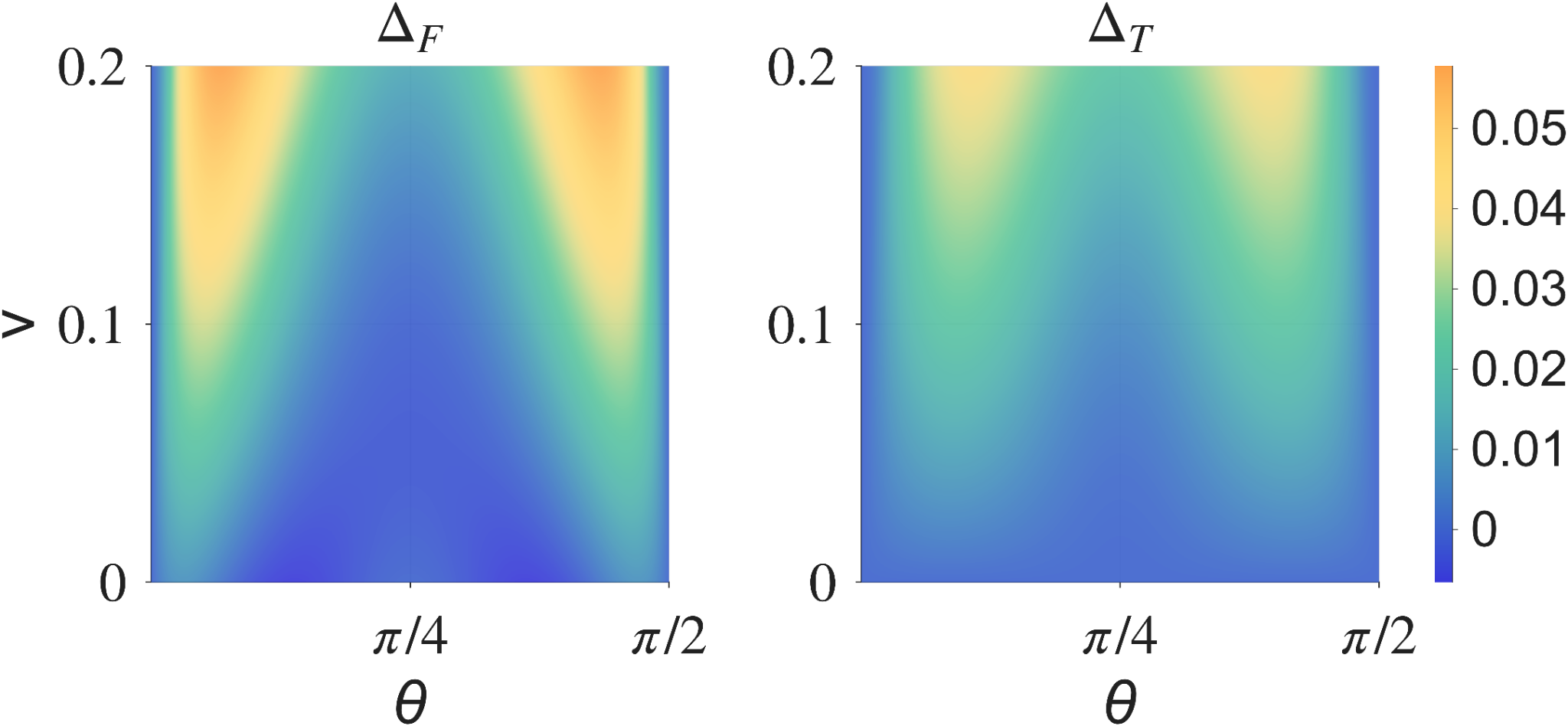}

\caption{Correlation-based entanglement approximation for generalized Werner states \eqref{Werner2}. (a)~Deviation $\Delta_F = L^{9/4}(\rho_v) - E_F(\rho_v)$ between the correlation-based quantity and the entanglement of formation. (b)~Deviation $\Delta_T = L^3(\rho_v) - T_2(\rho_v)$ between the correlation-based quantity and the Tsallis-2 entanglement.}
\label{Fig2error}
\end{figure}

Importantly, $E_C$ admits the following tight, experimentally accessible lower bound for arbitrary two-qubit mixed states $\rho$:  
\begin{equation}
\label{E_C}
E_C(\rho) \geq \max\Bigl\{0,\, {\textstyle\frac{1}{2}}(|C_{11}| + |C_{22}| + |C_{33}| - 1)\Bigr\},
\end{equation}
where the bound is saturated for isotropic states (the form~\eqref{Werner2} with $\theta=\pi/4$; see Appendix~\ref{app:two-qubit-bound} for more general lower bounds). As an entanglement-detection criterion, it is no stronger than the de Vicente criterion~\cite{deVicente2007Bloch,deVicente2007Concurrence,deVicente2008CM}, since it provides a lower bound on the trace norm of the correlation matrix. Its advantage is that it involves only diagonal correlation entries, allowing entanglement to be certified directly from experimental data obtained using just three measurement settings.

Beyond certification, the quantity $L$ also serves as a faithful approximation to existing entanglement measures, without invoking the convex roof construction. As illustrated in Figure \ref{Fig2error}, for generalized Werner states in the experimentally relevant moderate-noise regime ($v<0.2$, satisfied in the majority of current experimental platforms~\cite{Mahmudlu2023,Saha2025}), we establish the approximation guarantees:
\begin{eqnarray}\label{eqn2}
\max_{\theta\in(0,\pi/2),v\in(0,0.2)}
\bigl|E_F(\rho_v)-L^{9/4}(\rho_v)\bigr|\leq0.058,
\\
\label{eqn3}
\max_{\theta\in(0,\pi/2),v\in(0,0.2)}
\bigl|T_2(\rho_v)-L^3(\rho_v)\bigr|\leq0.04,
\end{eqnarray}
where $T_2(\rho_v)$ denotes the Tsallis-$2$ entanglement (defined via convex roof extension of the pure-state quantity $T_2(|\psi\rangle)=2(1-\mathrm{Tr}\rho_A^2)$ for the reduced state $\rho_A$~\cite{Tsallis}). While $E_F$ and $T_2$ require full state tomography, $L(\rho_v)$ is evaluated directly from the measured correlation matrix.

We emphasize that the approximation and the lower bound serve complementary roles. The lower bound~\eqref{E_C} is rigorous: it vanishes for all separable states and saturates for isotropic states. The approximation, on the other hand, provides a quantitatively accurate estimate of the full entanglement measure in the moderate-noise regime. In experiments, if $L^{9/4}(\rho_v) > 0.058$ or $L^3(\rho_v) > 0.04$, one can conclude that the experimental state possesses bipartite entanglement under moderate noise levels. Since $L$ is invariant under local unitary transformations, the approximations~\eqref{eqn2} and~\eqref{eqn3} hold for arbitrary two-qubit pure states subject to moderate white noise. For high-dimensional systems, the present method can be applied on projected two-qubit subspaces~\cite{Hu2020,Lib2025,Erhard2020}, providing a route to entanglement characterization in complex quantum systems.

\section{Correlation-based entanglement measure in arbitrary dimensions}\label{sec:bipartite}

We first specify the local operator basis used to construct the correlation
matrix. The generators of $\mathbbm{SU}(d)$, the higher-dimensional generalizations of the Pauli matrices, are chosen to be Hermitian, traceless, and normalized such that
$\mathrm{Tr}(\Lambda_i\Lambda_j)=2\delta_{ij}$~\cite{Kimura2003}. They consist of the
off-diagonal generators
\begin{align}
\Lambda_{pq}=\ket{p}\bra{q}+\ket{q}\bra{p}, \\
\Lambda'_{pq}=-\mathrm{i}\ket{p}\bra{q}
+\mathrm{i}\ket{q}\bra{p}, 
\end{align}
with $1\leq p<q\leq d$, and the diagonal traceless generators 

\begin{equation}
\Lambda_l
=\sqrt{\frac{2}{l(l+1)}}
\left(\sum_{j=1}^{l}\ket{j}\bra{j}
-l\ket{l+1}\bra{l+1}\right),
\end{equation}
with $1\leq l\leq d-1$. Here $\ket{p}\bra{q}$ denotes the matrix unit whose $(p,q)$ entry is one and
whose other entries vanish. There are $d^2-1$ generators of $\mathbbm{SU}(d)$.

A quantity qualifies as an entanglement measure~\cite{Gour2019} if it vanishes on separable states, is invariant under local unitary transformations, and is non-increasing under local operations and classical communication (LOCC)~\cite{Horodecki2009}. We now give the complete definition for a general $d_1\otimes d_2$ bipartite state.
For generators $\{\Lambda_i^{(A)}\}_{i=1}^{d_1^2-1}$ and
$\{\Lambda_j^{(B)}\}_{j=1}^{d_2^2-1}$, define unnormalized correlation matrix $C(\rho)$ with the elements as:
\begin{align}
C_{ij}(\rho)
=\frac{1}{2}\mathrm{Tr}\!\left[
\rho\left(\Lambda_i^{(A)}\otimes\Lambda_j^{(B)}\right)\right],
\end{align}
where $1\leq i\leq d_1^2-1$, 
$1\leq j\leq d_2^2-1$. Let $d=\min\{d_1,d_2\}$ and let
$\sigma_k(C)$, $k=1,\ldots,d^2-1$, be the singular values of the correlation matrix $C$. For a pure state $\ket{\psi}$, set
\begin{align}\label{eq:E_Cformula}
E_C(\ket{\psi})
= \left[ \prod_{k=1}^{d^2-1}\sigma_k\!\big( C(\ket{\psi})\big) \right]^{1/(d^2-1)},
\end{align}
and for a mixed state use the convex roof extension~\cite{Horodecki2009}
\begin{align}
  E_C(\rho)
  = \min_{\{p_i,\ket{\psi_i}\}}\sum_i p_i\,E_C(\ket{\psi_i}),
\end{align}
where the minimum is over all pure-state decompositions
$\rho=\sum_i p_i\ket{\psi_i}\!\bra{\psi_i}$.
This section uses the unnormalized convention of Appendix~\ref{app:unequal-dim}. For $d_1=d_2=d$, the normalized quantities are $C^{\mathrm{norm}}=dC$ and $E_C^{\mathrm{norm}}=dE_C$, recovering Appendix~\ref{app:equal-dim} and, for $d=2$, Eq.~(\ref{eq:determinant-based}).

\begin{theorem}
    The quantity $E_C(\rho)$ is an entanglement measure for arbitrary bipartite states.
\end{theorem}
The proof of the theorem is given in Appendix~\ref{app:unequal-dim}. The most critical step is that we prove Eq.~(\ref{eq:E_Cformula}) is a concave function of the Schmidt coefficients, and further derive the LOCC monotonicity from the results of entanglement monotones~\cite{Vidal2000}.

\section{Genuine multipartite entanglement measure}\label{sec:gme}

The correlation-based method can be extended to quantify genuine multipartite entanglement (GME), which represents the strong form of multipartite quantum correlations that cannot be reduced to entanglement shared among subgroups of parties~\cite{Sy,Guhne2009}. Here, we focus on noisy generalized GHZ states~\cite{GHZ1989,Pan2001}:
\begin{equation}\label{Werner}
\rho_{\mathrm{GHZ}} = (1-v)\ket{\Phi(\theta)}\bra{\Phi(\theta)} + \frac{v}{2^n}\mathbbm{1},
\end{equation}
where $\ket{\Phi(\theta)} = \cos\theta\ket{0}^{\otimes n} + \sin\theta\ket{1}^{\otimes n}$, $n\geq3$ and $\mathbbm{1}$ is the $2^n \times 2^n$ identity matrix. These states are key resources for quantum metrology~\cite{GHZMetrology2,GHZMetrology1}, quantum communications~\cite{Proietti2021}, and quantum computation~\cite{GHZQC1,GHZQC2}.

Our construction proceeds in two stages. First, for any bipartition $I_1|I_2$ of the $n$ parties, we generalize the entanglement measure $E_C$ to arbitrary bipartitions via correlation matrices constructed from Gell-Mann observables (see Sec.~\ref{sec:bipartite} or Appendix~\ref{app:unequal-dim}). We then follow the approach~\cite{Ma2011} to prove that the normalized $N$-qubit quantity
\begin{equation}
E_{\mathrm{GME}}(\ket{\varphi}) = 2\min_{I_1|I_2} E_{I_1|I_2}(\ket{\varphi}),
\end{equation}
together with its convex roof extension to mixed states, defines a genuine multipartite entanglement measure (see Appendix~\ref{app:gme}). To detect noisy GME without full state tomography,  we derive an experimentally accessible lower bound (see Appendix~\ref{app:gme-bound})
\begin{equation}
\label{eq:GME-bound}
E_{\mathrm{GME}}(\rho) \geq \frac{1}{4}\big(|C_{111}-C_{122}-C_{212}-C_{221}|-2\big) ,
\end{equation}
for arbitrary three-qubit states, where $C_{ijk}=\mathrm{Tr}(\rho( \sigma_i \otimes \sigma_j \otimes \sigma_k))$. More general lower bounds are provided in Appendix~\ref{app:gme-bound}. Furthermore, for the moderate-noise regime ($v\leq 0.1$), we approximate the GME-concurrence~\cite{Ma2011,GMECon} by a single quantity depending solely on the correlation matrix, with a maximum approximation error of $0.058$ (see Sec.~\ref{sec:gme} and Appendix~\ref{app:ghz}). These results offer an efficient and experimentally practical method for both certifying and quantifying genuine multipartite entanglement from correlation data alone.

For an $N$-partite state with local dimensions
$n_k=\dim\mathcal{H}_k$, introduce $\Lambda_0^{(k)}
=\sqrt{2}\mathbbm{1}_{n_k}/\sqrt{n_k}$ and define the generalized Bloch
correlation tensor
\begin{equation}
T_{i_1i_2\cdots i_N}
=\operatorname{Tr}\!\left[
\rho\bigotimes_{k=1}^{N}
\frac{\Lambda_{i_k}^{(k)}}{\sqrt{2}}
\right],
\end{equation}
where $0\leq i_k\leq n_k^2-1$. For every bipartition $I_1|I_2$, reshape the tensor into a matrix and remove the row indexed by the all-zero tuple on $I_1$ and the column indexed by the all-zero tuple on $I_2$. These two indices correspond to the identity operators of the respective groups. Denote the resulting traceless correlation matrix by $T_{I_1|I_2}$. All other rows and columns, including those with zero indices at individual sites, are retained. For a pure state, $E_{I_1|I_2}(\ket{\varphi})$ is the geometric mean of all $d^2-1$ singular values of this matrix, with $d$ the smaller Hilbert-space dimension of the two groups, as in Eq.~(\ref{eq:E_Cformula}).
This construction does not require repeated measurements for each
bipartition. A single fixed orthonormal set of local generators at each site
provides one set of joint local measurements from which the full
tensor $T$ is obtained, and every $T_{I_1|I_2}$ is obtained from those same data by reshaping and removing the grouped identity row and column (see Appendix~\ref{app:gme}).

Equivalently, for the $N$-qubit noisy generalized GHZ states, write
\begin{equation}
\rho_{v,N} = (1-v)\ket{\Phi_N(\theta)}\bra{\Phi_N(\theta)} + \frac{v}{2^N}\mathbbm{1},
\end{equation}
where $\ket{\Phi_N(\theta)} = \cos\theta\ket{0}^{\otimes N} + \sin\theta\ket{1}^{\otimes N}$, $N\geq3$ and $\mathbbm{1}$ is the $2^N \times 2^N$ identity matrix.
For the bipartition $1|2\cdots N$, let $C(\rho_{v,N})$ denote the corresponding bipartite correlation matrix, and let
$\sigma_1(C),\sigma_2(C),\sigma_3(C)$ be its three singular values. We define the direct generalization of the correlator (\ref{eq:L}):
\begin{align}
L=2\big[\sigma_1(C)\sigma_2(C)\sigma_3(C)\big]^{1/3},
\end{align}
where the factor $2$ is the normalization used for $N$-qubit systems.
The correlator $L$ can be used to approximate the GME-concurrence. For $N=3$, $N=4$, and $N\geq5$, we use $L^{1.8}$, $L^{1.9}$, and $L^2$, respectively. Appendix~\ref{app:ghz} gives the uniform approximation guarantee
\begin{equation}\label{eq:gme-approximation}
\max_{\theta\in(0,\pi/2), v\in(0,0.1)}
\left|C_{\rm GM}(\rho_{v,N})-L^{\alpha_N}(\rho_{v,N})\right|\leq0.058,
\end{equation}
where $\alpha_3=1.8$, $\alpha_4=1.9$, and $\alpha_N=2$ for $N\geq5$, and $C_{\rm GM}$ denotes the GME-concurrence~\cite{Ma2011}.

\section{Connection to other quantumness}

In this section we show the present entanglement measure can be related to other quantumness. 

\subsection{Bell nonlocality}

Our entanglement measure enables a simplified approach to verifying Bell nonlocality in a one-sided device-independent scenario~\cite{Bell1964}. Consider the celebrated CHSH inequality~\cite{CHSH1969}:
\begin{equation}
\mathcal{B} = |A_0 B_0 + A_0 B_1 + A_1 B_0 - A_1 B_1| \leq 2,
\end{equation}
where $A_i$ and $B_j$ are dichotomic local observables. In a one-sided trusted-measurement setting, where one party's measurement device is characterized while the other remains untrusted, quantum mechanics allows coherent superpositions of measurement bases. Specifically, we can express
\[
\begin{aligned}
\langle A_i\otimes B_j\rangle
={}\cos\vartheta\,\langle A_i\otimes\sigma_z\rangle+(-1)^j\sin\vartheta\,\langle A_i\otimes\sigma_x\rangle,
\end{aligned}
\]
where $B_j=\cos\vartheta\,\sigma_z
+(-1)^j\sin\vartheta\,\sigma_x$ are dichotomic observables
on the trusted side. This decomposition allows the CHSH correlator to be evaluated from the measured correlations $\langle A_0 \otimes \sigma_x \rangle$, $\langle A_0 \otimes \sigma_z \rangle$, $\langle A_1 \otimes \sigma_x \rangle$, and $\langle A_1 \otimes \sigma_z \rangle$---precisely the data used to construct our correlation matrix. Thus, our framework provides a unified approach to both entanglement quantification and Bell nonlocality certification for states of the form $\ket{\psi(\theta)}$.

\subsection{Quantum randomness}

Intrinsic quantum randomness is characterized by the uncertainty of measurement outcomes conditioned on a purifying system~\cite{Meng2024}. The measurement produces a classical-quantum state \[
\rho_{ZR}=\sum_j p_j\ket{j}\bra{j}\otimes\rho_j,
\]
where $Z$ stores the outcomes and $R$ is the purifying system~\cite{Coles2012}. We consider the conditional min-entropy $H_{\min}(Z|R)$, von Neumann entropy $H(Z|R)$, and max-entropy $H_{\max}(Z|R)$~\cite{Konig2009}.

For the two-qubit pure state $\ket{\psi(\theta)}_{AB}=\cos\theta\ket{00}+\sin\theta\ket{11}$, we consider measurements on $A$, with $R=B$. Since $L^3=\sin^2 2\theta$, we obtain
\[
\cos^2\theta=\frac{1}{2}\bigl(1+\sqrt{1-L^3}\bigr),
\qquad 0\leq\theta\leq\pi/4.
\] Combining this with Ref.~\cite{Meng2024}, the maximal intrinsic randomness over rank-one projective measurements on $A$ can be expressed entirely in terms of $L$:
\begin{align}
H_{\min}^* &= 1 - \log_2(1 + \sqrt{L^3}), \label{eqn5} \\
H^* &= 1 - h_2\bigl({\textstyle\frac{1}{2}}(1 + \sqrt{1-L^3})\bigr), \label{eqn6} \\
H_{\max}^* &= \log_2(1 + \sqrt{1-L^3}). \label{eqn7}
\end{align}  
The quantity $H^*=1-S(\rho_A)$, with $S(\rho_A)$ the von Neumann entropy of the reduced state, admits a particularly simple approximation $H_{\mathrm{approx}}^* = 1 - L^{9/4} $, with a maximum deviation of only $0.008$ across all values of $\theta$. These relations establish a direct quantitative link between bipartite entanglement and intrinsic quantum randomness.

\subsection{Quantum uncertainty relations}

The uncertainty principle is a cornerstone of quantum mechanics, asserting fundamental limits on the simultaneous predictability of incompatible observables~\cite{Robertson1929}. While traditional formulations focus on individual observable pairs~\cite{Friedland2013}, recent work has revealed deep connections between uncertainty relations and other quantum properties~\cite{Werner2017,Klyachko2007,Coles2017,Yang2025}.

We establish a direct quantitative link between our entanglement measure and variance-based uncertainty relations. For any two-qubit pure state $\ket{\psi}$, the total variance of local Pauli measurements satisfies (Appendix~\ref{app:uncertainty}):
\begin{equation}\label{eqn8}
\begin{aligned}
\Delta V^2
&=\sum_{i=1}^{3}
\bigl[(\Delta\sigma_i^A)^2+(\Delta\sigma_i^B)^2\bigr]\\
&=4+2L^3(\ket{\psi}),
\end{aligned}
\end{equation}
where $(\Delta\sigma_i^A)^2 = \langle(\sigma_i^A)^2\rangle - \langle\sigma_i^A\rangle^2$ denotes the variance on subsystem $A$. Simultaneously, the total variance of joint two-qubit Pauli measurements obeys:
\begin{equation}\label{eqn9}
\begin{aligned}
\Delta C^2
&=\sum_{i,j=1}^{3}
\bigl[\Delta(\sigma_i\otimes\sigma_j)\bigr]^2\\
&=8-2L^3(\ket{\psi}).
\end{aligned}
\end{equation}

These relations show that, for two-qubit pure states, increasing entanglement increases local uncertainty while reducing the total variance of joint Pauli observables. They imply
\[
4\leq\Delta V^2\leq6,
\quad
6\leq\Delta C^2\leq8,
\]
with $\Delta V^2=\Delta C^2=6$ attained precisely for maximally entangled states. Thus, entanglement determines the distribution of uncertainty between local and correlation observables.

\begin{figure}[!htbp]
\centering
\includegraphics[width=\linewidth]{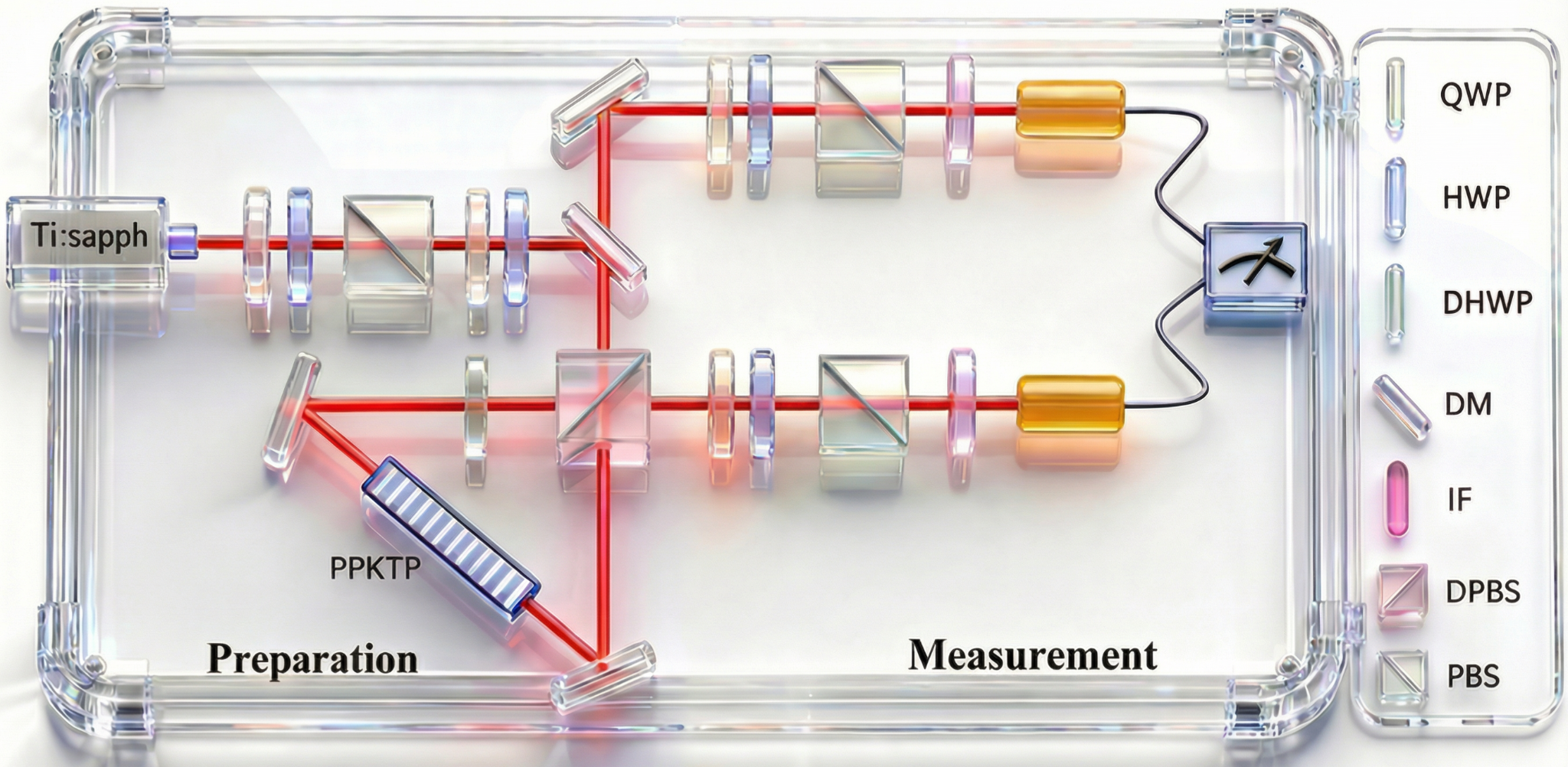}

\caption{Experimental apparatus. The setup comprises two modules: state preparation and state measurement. In the preparation stage, a cavity-stabilized Ti:sapphire laser (405~nm, 0.03~nm linewidth) pumps a type-II phase-matched PPKTP crystal ($15 \times 2 \times 1$~mm$^3$) within a Sagnac interferometer, generating polarization-entangled photon pairs at 810~nm via spontaneous parametric down-conversion (SPDC). A dual-wavelength polarizing beam splitter (DPBS) separates the pump from the signal and idler photons. Wave plate combinations (HWP-QWP) before the interferometer control the prepared state. In the measurement module, HWP-QWP pairs at each output implement projective measurements in the Pauli eigenbases. Components: half-wave plate (HWP), dual-wavelength half-wave plate (DHWP), quarter-wave plate (QWP), polarizing beam splitter (PBS), dichroic mirror (DM), interference filter (IF).}
\label{setup}
\end{figure}

\begin{figure*}[!t]
\centering
\includegraphics[width=\textwidth]{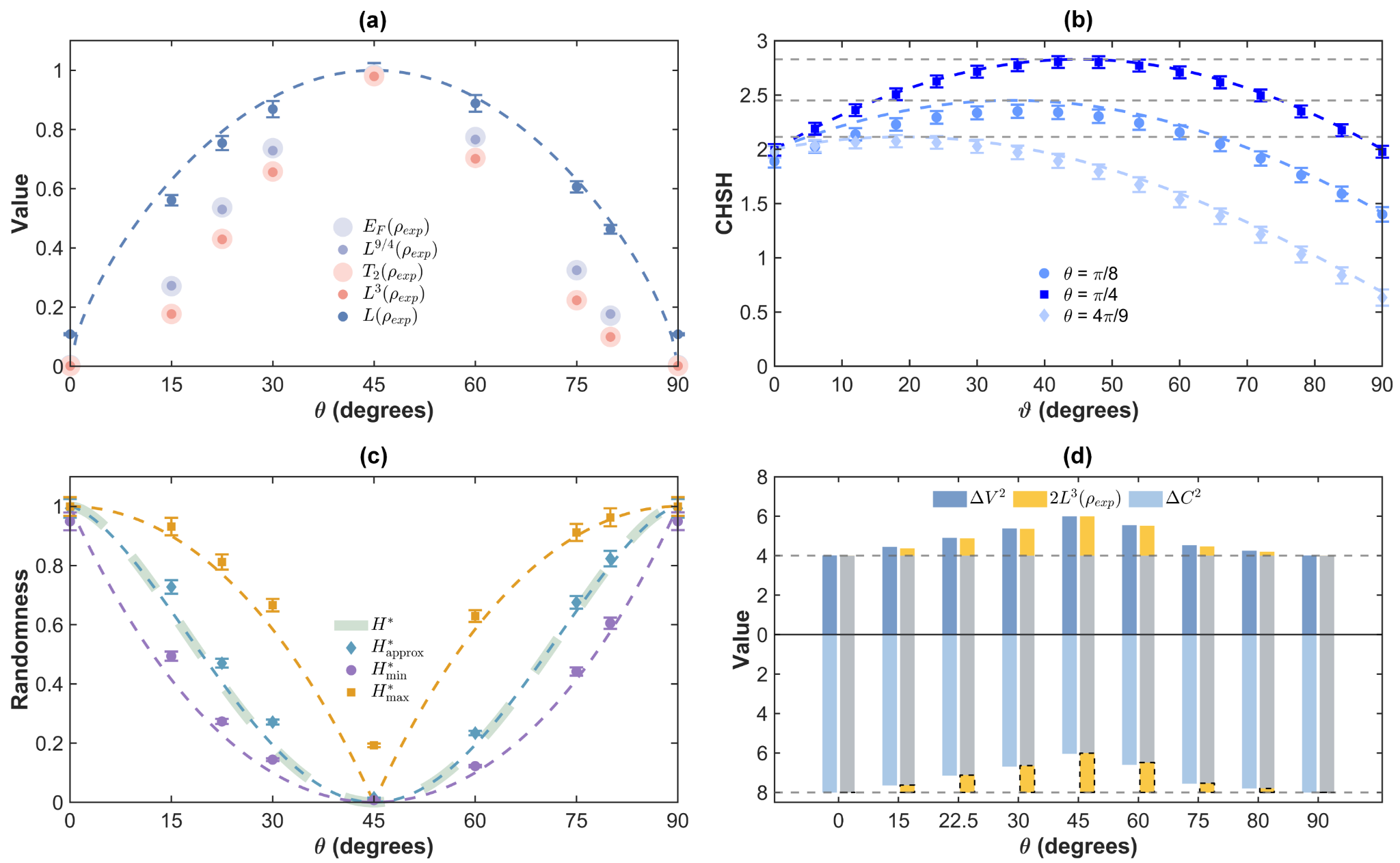}

\caption{ Experimental validation of the correlation-based entanglement framework. (a)~The quantities $L^{9/4}$ and $L^3$ computed from measured correlations (symbols) compared with the entanglement of formation $E_F$ and Tsallis-2 entanglement $T_2$ obtained from reconstructed density matrices (symbols), verifying Eqs.~\eqref{eqn2} and~\eqref{eqn3}. (b) CHSH central estimates as a function of the measurement angle $\vartheta$ for three states with $\theta=\pi/8$, $\pi/4$, and $4\pi/9$. For $\theta=4\pi/9$, the central estimates lie only slightly above the local bound of 2. { (c) Intrinsic randomness measures $H^*_{\min}$, $H^*$, $H^*_{\max}$, and the approximation $H^*_{\mathrm{approx}}$ 
as functions of $\theta$, illustrating Eqs.~(22)--(24). (d) Local variance $\Delta V^2$ and joint variance $\Delta C^2$ as functions of $\theta$, illustrating the uncertainty relations (25) and (26). For visual comparison, $\Delta C^2$ is displayed below the horizontal axis using a reflected positive scale. In panels (a)--(c), 
the curves represent theoretical predictions and the symbols denote experimental data, with error bars indicating statistical uncertainties where shown.} }
\label{result}
\end{figure*}

\section{Experimental validations}

\subsection{Experimental setup}

We experimentally validate our theoretical predictions using a polarization-entangled two-photon platform, as illustrated in Figure \ref{setup}. In the state preparation stage, a cavity-stabilized Ti:sapphire laser operating at 405~nm with a spectral width of 0.03~nm pumps a periodically poled KTiOPO$_4$ (PPKTP) crystal under type-II phase-matching conditions. The PPKTP crystal (dimensions $15 \times 2 \times 1$~mm$^3$) is placed within a Sagnac interferometer configuration, generating degenerate 810~nm photon pairs via spontaneous parametric down-conversion (SPDC). The horizontal and vertical polarization states $\ket{H}$ and $\ket{V}$ encode the logical states $\ket{0}$ and $\ket{1}$, respectively. A dual-wavelength polarizing beam splitter (DPBS) separates the pump beam from the down-converted photons while erasing which-path information between the counter-propagating paths. A dual-wavelength half-wave plate (DHWP) inside the Sagnac loop rotates the polarizations of both the 405~nm pump and the 810~nm down-converted photons, enabling bidirectional pumping of the PPKTP crystal and coherent recombination of the counter-propagating two-photon amplitudes at the DPBS. This configuration achieves a photon-pair generation rate of 0.34~MHz with 60\% collection efficiency. By adjusting the HWP-QWP combination preceding the interferometer, we prepare a family of states $\ket{\psi(\theta)} = \cos\theta\ket{HV} + \sin\theta\ket{VH}$ with
$\theta\in\left\{
0,\frac{\pi}{12},\frac{\pi}{8},\frac{\pi}{6},\frac{\pi}{4},
\frac{\pi}{3},\frac{5\pi}{12},\frac{4\pi}{9},\frac{\pi}{2}
\right\}$.

In the measurement module, we perform local projective measurements in the eigenbases of the three Pauli operators. For each observable \(M_u\in\{\sigma_x,\sigma_y,\sigma_z\}\), we denote its eigenstates by \(|\varphi_u^a\rangle\), where \(a\in\{0,1\}\) labels the two measurement outcomes corresponding to the eigenvalues \(+1\) and \(-1\), respectively. The associated projectors are defined as $M_{a|u}\equiv |\varphi_u^a\rangle\langle\varphi_u^a|$. 

Experimentally, these projective measurements are implemented by adjusting the optic-axis angles of the QWP-HWP pairs placed at the two interferometer outputs (Fig.~\ref{setup}), corresponding to four wave plates in total. Measurements \(\{M_{a|u}\}\) are independently performed on one photon and \(\{M_{b|v}\}\) on the other, with \(M_u,M_v\in\{\sigma_x,\sigma_y,\sigma_z\}\). All nine combinations of local measurement settings \((u,v)\in\{\sigma_x,\sigma_y,\sigma_z\}^{\otimes 2}\) are measured. For each configuration, coincidence counts are accumulated for \(100~\mathrm{s}\), and the entire measurement sequence is repeated 100 times to obtain sufficient statistics.

Let \(N_{u,v}^{a,b}\) denote the coincidence count associated with outcomes \(a\) and \(b\), conditioned on the measurement settings \(u\) and \(v\), respectively. Since the outcomes \(a=0\) and \(a=1\) correspond to the eigenvalues \(+1\) and \(-1\) of \(M_u\), respectively, and similarly for \(b\), the corresponding two-photon correlator is evaluated as
\begin{align}
\langle M_u^1 M_v^2\rangle
\equiv
\frac{N_{u,v}^{0,0}-N_{u,v}^{0,1}-N_{u,v}^{1,0}+N_{u,v}^{1,1}}
{N_{u,v}^{0,0}+N_{u,v}^{0,1}+N_{u,v}^{1,0}+N_{u,v}^{1,1}}.
\label{correlator}
\end{align}
The measured polarization projections and coincidence statistics are subsequently used to reconstruct the two-photon density matrix following established polarization tomography techniques~\cite{ap2006,jm2001}.

To validate the proposed entanglement measure, the correlation matrices $C(\ket{\psi})$ are shown in Table \ref{DetC}.

\begin{table*}[!t]
\caption{The $3\times3$ correlation matrices $C(\ket{\psi})$ for the experimental states
$|\psi(\theta)\rangle=\cos\theta\,|HV\rangle+\sin\theta\,|VH\rangle$.
The parameter $\theta$ takes nine values:
$0$, $\frac{\pi}{12}$, $\frac{\pi}{8}$, $\frac{\pi}{6}$,
$\frac{\pi}{4}$, $\frac{\pi}{3}$, $\frac{5\pi}{12}$,
$\frac{4\pi}{9}$, and $\frac{\pi}{2}$.}
\label{DetC}

\centering
\renewcommand{\arraystretch}{1.1}
\setlength{\tabcolsep}{6pt}
\setlength{\arraycolsep}{3.5pt}
\small

\begin{tabular*}{\textwidth}{@{\extracolsep{\fill}}ccc@{}}
\toprule

$\theta=0$
&
$\theta=\frac{\pi}{12}$
&
$\theta=\frac{\pi}{8}$
\\[0.5ex]

$\left(\begin{array}{rrr}
0.0162 & -0.0317 & 0.0174\\
0.0306 & 0.0170 & 0.0173\\
0.0457 & 0.0066 & -0.9980
\end{array}\right)$
&
$\left(\begin{array}{rrr}
0.4177 & 0.0381 & 0.0262\\
-0.0386 & 0.4188 & 0.0167\\
0.0568 & 0.0015 & -0.9975
\end{array}\right)$
&
$\left(\begin{array}{rrr}
0.7000 & -0.0628 & -0.1472\\
0.0777 & 0.6503 & 0.0428\\
0.0930 & 0.0769 & -0.9439
\end{array}\right)$
\\

\midrule

$\theta=\frac{\pi}{6}$
&
$\theta=\frac{\pi}{4}$
&
$\theta=\frac{\pi}{3}$
\\[0.5ex]

$\left(\begin{array}{rrr}
0.8305 & 0.1361 & -0.0483\\
-0.1469 & 0.7995 & 0.0243\\
0.0827 & 0.0024 & -0.9637
\end{array}\right)$
&
$\left(\begin{array}{rrr}
0.9886 & -0.0435 & 0.0344\\
0.0412 & 0.9871 & 0.0684\\
0.0354 & 0.0642 & -0.9962
\end{array}\right)$
&
$\left(\begin{array}{rrr}
0.8476 & -0.1075 & -0.0636\\
0.1205 & 0.8328 & 0.0310\\
0.0340 & 0.0653 & -0.9745
\end{array}\right)$
\\

\midrule

$\theta=\frac{5\pi}{12}$
&
$\theta=\frac{4\pi}{9}$
&
$\theta=\frac{\pi}{2}$
\\[0.5ex]

$\left(\begin{array}{rrr}
0.4590 & -0.1176 & -0.1278\\
0.1205 & 0.4579 & -0.0471\\
-0.0203 & 0.0135 & -0.9885
\end{array}\right)$
&
$\left(\begin{array}{rrr}
0.3168 & 0.0250 & -0.1480\\
-0.0209 & 0.3144 & -0.0038\\
-0.0081 & 0.0216 & -0.9877
\end{array}\right)$
&
$\left(\begin{array}{rrr}
0.0378 & -0.0002 & -0.1306\\
0.0027 & 0.0348 & 0.0303\\
0.0167 & 0.0242 & -0.9903
\end{array}\right)$
\\

\bottomrule
\end{tabular*}
\end{table*}

\subsection{Experimental results}

Our experimental results, summarized in Figure \ref{result}, validate the theoretical predictions. All prepared states exhibit fidelities exceeding 0.98 with respect to the target states (Appendix~\ref{app:experimental}). 

Figure \ref{result}(a) demonstrates the accuracy of our correlation-based entanglement quantification. The quantity $L^{9/4}$ approximates the entanglement of formation $E_F$ with a maximum deviation of 0.008, substantially outperforming the von Neumann entropy of the reduced state $S(\rho_A)$, which deviates by up to 0.054. Similarly, $L^3$ approximates the Tsallis-2 entanglement $T_2$ with a maximum deviation of 0.003, compared to 0.066 for the direct purity-based estimate $2(1 - \mathrm{Tr}\,\rho_A^2)$. These results confirm that our correlation-based approach provides robust entanglement quantification under realistic experimental noise.

Figure \ref{result}(b) validates the connection between our measure and Bell nonlocality through one-sided device-independent tests on states $\cos\theta\ket{HV} + \sin\theta\ket{VH}$ with $\theta \in \{\frac{\pi}{8}, \frac{\pi}{4}, \frac{4\pi}{9}\}$. Using fixed local measurements $A_0 = B_0 = \sigma_z$ and $A_1 = B_1 = \sigma_x$, we evaluate the CHSH correlator $\mathcal{B} = -2\cos\vartheta\,\langle A_0 \otimes B_0 \rangle + 2\sin\vartheta\,\langle A_1 \otimes B_1 \rangle$ while scanning the parameter $\vartheta$ in $6^\circ$ increments. For $\theta=\pi/8$ and $\theta=\pi/4$, the CHSH central estimates exceed the local bound of 2, with the latter approaching $2\sqrt{2}$ near $\vartheta=45^\circ$. For $\theta=4\pi/9$, the maximum central estimate is $2.074$ at $\vartheta=18^\circ$, representing only a slight excess above the local bound. We note that our setup is not designed to close the locality or detection loopholes~\cite{aerts1999,larsson2014,ballance2015,rosenfeld2017,miklin2022}; additional measurements for varying $\theta$ are presented in Appendix~\ref{app:experimental}.

Figure \ref{result}(c) confirms the entanglement-randomness relations~\eqref{eqn5}--\eqref{eqn7}. Experimental data (symbols) agree with theoretical predictions (curves) within statistical uncertainties over $N = 100$ trials. The expected ordering $H_{\min}^* \leq H^* \leq H_{\max}^*$ is observed throughout, with all three measures coinciding only at the extremal values of $L$. The simple approximation $H_{\mathrm{approx}}^* = 1 - L^{9/4}$ deviates from the exact $H^*$ by at most 0.0081 across all $\theta$, demonstrating its utility for practical randomness estimation.

Figure \ref{result}(d) verifies the uncertainty relations~\eqref{eqn8} and~\eqref{eqn9}. The measured local variance $\Delta V^2$ and joint variance $\Delta C^2$ closely follow the theoretical forms $4 + 2L^3$ and $8 - 2L^3$, respectively. As entanglement increases, $\Delta V^2$ grows from 4 toward 6 while $\Delta C^2$ decreases from 8 toward 6, beautifully illustrating the complementarity between local and joint quantum uncertainty. All data fall within the theoretical bounds, with a maximum deviation of 0.07, arising from statistical fluctuations.

\section{Discussion and outlook}

Different from approaches based on entanglement witnesses~\cite{Guhne2009,Horodecki2009}, Bell nonlocality~\cite{Brunner2014}, or direct fidelity estimation~\cite{Flammia2011}, we have introduced a correlation-based framework for quantifying entanglement that operates directly on measurement data without requiring full state tomography or explicit convex-roof optimization. The same framework can be extended to genuine multipartite entanglement via minimization over bipartitions. Further extensions may address basis-dependent sensitivity to calibration drift and finite-sample errors~\cite{Huang2020}, the combinatorial overhead of multipartite convex roof constructions~\cite{Orus2014}, and applications in open quantum systems and higher-dimensional scenarios.  

In summary, we have introduced an entanglement measure derived from determinants and singular values of the correlation matrix. This method delivers high-fidelity approximations of the entanglement of formation for noisy states and generalizes to multipartite settings. We have established fundamental ties to Bell nonlocality, quantum randomness, and uncertainty relations. Experimental implementation on a two-photon platform confirms its practicality, offering an efficient and robust route for entanglement characterization with broad relevance to quantum information processing and foundational studies.

\begin{acknowledgments}

This work was supported by the National Natural Science Foundation of China (Grant Nos.~62671521, 12405024, 12371132 and 62601664),  China Postdoctoral Science Foundation (Grant No.~2026M803048), the Fundamental Research Funds for the Central Universities (Grant Nos.~2682026CX168 and 2682025CX034), and the Sichuan Science and Technology Program (Grant No.~2026QYTQ0002).

\end{acknowledgments}

\section*{Author Contribution Statement}

Y.-H.Y. contributed to the theoretical analysis, performed the experiments, and analyzed the data. Z.-B.C. contributed to the theoretical framework and derivations, and constructed the experimental setup. M.-X.L. conceived the original idea and supervised the theoretical and experimental work. All authors contributed to writing and revising the manuscript.

\section*{Competing interests}

The authors declare no conflict of interest.

\section*{Data Availability Statement}

{
There are no publicly available research data or software supporting this manuscript. The experimental data are available from the authors upon reasonable request.
}

\appendix
\numberwithin{theorem}{section}
\numberwithin{lemma}{section}
\numberwithin{example}{section}

\section{Proof of the two-qubit lower bound}\label{app:two-qubit-bound}

We first prove a lemma relating $E_C$ to the correlation matrix.

\begin{lemma}\label{app:2-qubit-e-c}
For any two-qubit state $\rho$,
\begin{align}
  E_C(\rho)\;\geq\;\tfrac{1}{2}\!\bigl(\lVert C(\rho)\rVert_1 - 1\bigr),
\end{align}
where $\lVert\cdot\rVert_1$ denotes the trace norm (sum of singular values).
\end{lemma}

\begin{proof}
Let $\ket{\varphi}$ be a two-qubit pure state with Schmidt decomposition
$\ket{\varphi}=\sqrt{\lambda_1}\ket{00}+\sqrt{\lambda_2}\ket{11}$
(any pure state can be brought to this form by local unitaries, which
leave both $E_C$ and the singular values of $C$ invariant).
The singular values of $C(\ket{\varphi})$ are
$\{2\sqrt{\lambda_1\lambda_2},\;2\sqrt{\lambda_1\lambda_2},\;1\}$,
so we have
\begin{align}\label{app:eq-tracenorm-pure}
  \tfrac{1}{2}\!\bigl(\lVert C(\ket{\varphi})\rVert_1-1\bigr)
  = 2\sqrt{\lambda_1\lambda_2}\,.
\end{align}
Since $\lambda_1+\lambda_2=1$, the AM--GM inequality gives
$4\lambda_1\lambda_2\le 1$, and therefore $t^{1/3}\ge t^{1/2}$ applied to $t=4\lambda_1\lambda_2\in[0,1]$ yields
\begin{equation}\label{app:eq-ec-pure-bound}
\begin{aligned}
E_C(\ket{\varphi})&=(4\lambda_1\lambda_2)^{1/3}\\
&\geq(4\lambda_1\lambda_2)^{1/2}=2\sqrt{\lambda_1\lambda_2}\\
&=\tfrac12\bigl(\lVert C(\ket{\varphi})\rVert_1-1\bigr).
\end{aligned}
\end{equation}

For a mixed state $\rho$, let $\{p_i,\ket{\varphi_i}\}$ be an optimal
pure-state decomposition realizing $E_C(\rho)=\sum_i p_i\,E_C(\ket{\varphi_i})$. Applying \eqref{app:eq-ec-pure-bound} to each term and then using the convexity of the trace norm
($\lVert\sum_i p_i C_i\rVert_1\le\sum_i p_i\lVert C_i\rVert_1$) together with the linearity $C(\rho)=\sum_i p_i\,C(\ket{\varphi_i})$, we obtain
\begin{equation}
\begin{aligned}
E_C(\rho)&\geq\sum_i p_i\,\tfrac12\bigl(\lVert C(\ket{\varphi_i})\rVert_1-1\bigr)\\
&=\tfrac12\Bigl(\sum_i p_i\lVert C(\ket{\varphi_i})\rVert_1-1\Bigr)\\
&\geq\tfrac12\bigl(\lVert C(\rho)\rVert_1-1\bigr).
\end{aligned}
\end{equation}

\end{proof}

\medskip
\noindent\textbf{Proof of Inequality~\eqref{E_C}.}
For any matrix $M$, the trace norm satisfies
$\lVert M\rVert_1\ge\sum_k\lvert M_{kk}\rvert$
(see, e.g., Proposition~2.1 of Ref.~\cite{NuclearNorm}: choosing $B$
to be the diagonal sign matrix with $B_{kk}=\operatorname{sgn}(M_{kk})$
gives $\lVert M\rVert_1\ge\operatorname{Tr}(B^t M)=\sum_k\lvert M_{kk}\rvert$).
Applied to the $3\times 3$ correlation matrix $C(\rho)$ this gives
\begin{align}
  \lVert C(\rho)\rVert_1
  \;\geq\; |C_{11}|+|C_{22}|+|C_{33}|\,.
\end{align}
Combining with Lemma~\ref{app:2-qubit-e-c} and noting $E_C\ge 0$, we arrive at
\begin{align}\label{app:e-c}
  E_C(\rho)
  \;\geq\;
  \max \Bigl\{0,\;\tfrac{1}{2}\bigl(|C_{11}|+|C_{22}|+|C_{33}|-1\bigr)\Bigr\}.
\end{align}
Note that the left-hand side of the inequality is LU-invariant, while the right-hand side is not. This implies that we can obtain a tighter lower bound via optimization. For example, 
\begin{align}
  E_C(\rho) \geq \max \Bigl\{0,\;\tfrac{1}{2}\bigl(|C_{i_1j_1}|+|C_{i_2j_2}|+|C_{i_3j_3}|-1\bigr)\Bigr\}  
\end{align}
holds for all $\{i_1,i_2,i_3\} = \{j_1,j_2,j_3\} = \{1,2,3\}$.

\medskip
\textbf{Tightness for isotropic states.}
Consider the isotropic state
\begin{align}
  \rho_v = (1-v)\ket{\Phi}\!\bra{\Phi}
           + \tfrac{v}{4}\mathbbm{1}_4\,,
  \quad
  \ket{\Phi}=\tfrac{1}{\sqrt{2}}\bigl(\ket{00}+\ket{11}\bigr).
\end{align}
A direct computation gives
$C(\rho_v)=\operatorname{diag}\!\bigl(1-v,\,-(1-v),\,1-v\bigr)$,
so the right-hand side of \eqref{app:e-c} equals
$\max\!\bigl\{0,\,1-\tfrac{3v}{2}\bigr\}$. It remains to show that $E_C(\rho_v)$ equals this expression. 

We use the isotropic-state formula of Vollbrecht and Werner~\cite{VollbrechtWerner2001}. Let $\rho_F$ denote the isotropic state with fidelity
$F=\langle\Phi|\rho_F|\Phi\rangle$. Then
\begin{align}\label{app:eq-vw}
  E_C(\rho_F)=\mathrm{co}(\varepsilon)(F),
\end{align}
where
$\varepsilon(F)
 =\inf\bigl\{E_C(\ket{\psi}):\lvert\langle\Phi|\psi\rangle\rvert^2=F\bigr\}$
and $\mathrm{co}(f)$ denotes the convex envelope of $f$, i.e., $\mathrm{co}(f)(x) = \inf \{\sum_i p_i f(x_i) \mid \sum_i p_i x_i=x, p_i>0, \sum_i p_i =1\}$.

For a pure state $\ket{\psi}$ with concurrence $\mathcal{C}$,
$E_C(\ket{\psi})=\mathcal{C}^{2/3}$ and the fidelity satisfies
$F\le\tfrac{1}{2}(1+\mathcal{C})$, with equality attained by
$\ket{\psi}=\cos\theta\,\ket{00}+\sin\theta\,\ket{11}$.
Hence
\begin{align}
  \varepsilon(F)=
  \begin{cases}
    0, & F\le\tfrac{1}{2},
    \\
    (2F-1)^{2/3}, & F\ge\tfrac{1}{2}.
  \end{cases}
\end{align}

To compute $\mathrm{co}(\varepsilon)$, note that the function $g(F):=(2F-1)^{2/3}$
is concave on $[\tfrac12,1]$ (its second derivative is negative there). Therefore $g$ lies above every chord, and in particular above the line $\ell(F)=2F-1$ joining $(F,g)=(\tfrac12,0)$ to $(1,1)$. Conversely, any convex function $h\le\varepsilon$ on $[0,1]$ satisfies $h\le 0$ on $[0,\tfrac12]$ and $h(1)\le 1$, so by convexity
$h(F)\le 2F-1$ for every $F\in[\tfrac12,1]$.
Thus we have 
\begin{align}
  \mathrm{co}(\varepsilon)(F)=\max\!\bigl\{0,\,2F-1\bigr\}.
\end{align}

Finally, note $F=\langle\Phi|\rho_v|\Phi\rangle=1-\tfrac{3v}{4}$. Substituting into the formula above yields
\begin{align}
  E_C(\rho_v)
  = \max\!\Bigl\{0,\;1-\tfrac{3v}{2}\Bigr\},
\end{align}
which coincides with the right-hand side of \eqref{app:e-c}.
Hence the bound is tight for all isotropic states $\rho_v$.

\section{\texorpdfstring{$d \otimes d$}{d x d} bipartite entanglement measure}\label{app:equal-dim}

This section shows that $E_C$, defined via the determinant of the correlation matrix, is a valid entanglement measure for $d\!\otimes\! d$ bipartite quantum systems.

Let $\{\Lambda_i\}_{i=1}^{d^2-1}$ be the generators of
$\mathbbm{SU}(d)$~\cite{Kimura2003}, normalized so that
$\mathrm{Tr}(\Lambda_i\Lambda_j)=2\delta_{ij}$. For a bipartite state $\rho$ on
$\mathcal{H}_A\!\otimes\!\mathcal{H}_B$ with $\dim\mathcal{H}_A=\dim\mathcal{H}_B=d$, the \emph{correlation matrix} is the $(d^2\!-\!1)\times(d^2\!-\!1)$ matrix
\begin{equation}\label{app:correlation-matrix}
\begin{aligned}
  C_{ij}(\rho)=\tfrac{d}{2}\,\langle\Lambda_i\otimes\Lambda_j\rangle_\rho=\tfrac{d}{2}\,\mathrm{Tr}\bigl(\rho\,(\Lambda_i\otimes\Lambda_j)\bigr),
\end{aligned}
\end{equation}
with $1\le i,j\le d^2-1$.
For a pure state $\ket{\psi}$, define the quantity 
\begin{align}\label{app:e}
  E_C(\ket{\psi})
  := D(\ket{\psi})^{1/(d^2-1)}
\end{align}
with $ D(\ket{\psi}):=\lvert\det C(\ket{\psi})\rvert$, and further extend to mixed states via the convex roof~\cite{Horodecki2009}:
\begin{align}\label{app:convex-roof-extension}
  E_C(\rho)
  = \min_{\{p_i,\ket{\psi_i}\}}\sum_i p_i\,E_C(\ket{\psi_i}),
\end{align}
where the minimum is over all pure-state decompositions
$\rho=\sum_i p_i\ket{\psi_i}\!\bra{\psi_i}$.

\begin{theorem}\label{app:theorem-s1}
The quantity $E_C(\rho)$ is an entanglement measure, i.e., it satisfies the following properties:
\begin{itemize}
    \item[(1)] Vanishing on separable states: if $\rho$ is separable, then $E_C(\rho) = 0$. 
    \item[(2)] Local unitary invariance: for any local unitary transformation $U_A \otimes U_B$, $E_C((U_A \otimes U_B) \rho (U_A^\dagger \otimes U_B^\dagger)) = E_C(\rho)$.
  \item[(3)] LOCC monotonicity: for any LOCC operation $\mathcal{E}(\rho) = \sum_k (A_k \otimes B_k) \rho (A_k^\dagger \otimes B_k^\dagger)$ with $\sum_k A_k^\dagger A_k \otimes B_k^\dagger B_k = \mathbbm{1}$, $\mathbbm{1}$ is the identity operator, $E_C(\mathcal{E}(\rho)) \leq E_C(\rho)$.
  \item[(4)] $E_C(\rho) =1 $ if and only if $\rho = \ket{\psi}\bra{\psi}$ is the maximally entangled state, that is $\ket{\psi} = \frac{1}{\sqrt{d}}  \sum_i \ket{i}_A\ket{i}_B $, where $\ket{i}_A$ and $\ket{i}_B$ are orthonormal bases of $\mathcal{H}$.
  \item[(5)] For pure states, $E_C(\ket{\psi}) > 0$ if and only if $\ket{\psi}$ is an irreducible entangled state, defined as one that cannot be described by a lower-dimensional bipartite quantum system.
\end{itemize}

\end{theorem}

\noindent\textbf{Remark.}
A quantity qualifies as an entanglement measure~\cite{Gour2019} if it (i)~vanishes on
separable states and (ii)~is non-increasing under LOCC.  Since local
unitaries are reversible LOCC operations, property~(2) follows from~(3);
we prove it independently first because it is used in subsequent arguments.

\subsection{Vanishing on Separable States}

For a product state $\ket{\psi} = \ket{\psi_A} \otimes \ket{\psi_B}$, it is easy to obtain that 
\begin{equation}
\begin{aligned}
C(\ket{\psi})_{ij}
&=\frac{d}{2}\bra{\psi_A}\bra{\psi_B}(\Lambda_i\otimes\Lambda_j)\ket{\psi_A}\ket{\psi_B}\\
&=\frac{d}{2}\bra{\psi_A}\Lambda_i\ket{\psi_A}\bra{\psi_B}\Lambda_j\ket{\psi_B}\\
&=\frac{d}{2}r_i s_j,
\end{aligned}
\end{equation}
where $r_i =\bra{\psi_A} \Lambda_i \ket{\psi_A}$ and $s_j=\bra{\psi_B} \Lambda_j \ket{\psi_B}$. This means that $   C(\ket{\psi})=\frac{d}{2}R^T S$, where two vectors $R$ and $S$ are defined by $R=(r_1,r_2,...,r_{d^2-1})$ and $S=(s_1,s_2,...,s_{d^2-1})$. Then $C(\ket{\psi})$ is a rank-$1$ matrix, which implies $\det C(\ket{\psi}) = 0$. 

Suppose $\rho$ is a separable mixed state, i.e., $\rho = \sum_i p_i \ket{\varphi_i}\bra{\varphi_i}$, where $\ket{\varphi_i}$ is a product state. From the definition of quantity $E_C(\rho)$ for mixed states, we have $E_C(\rho) = \sum_i p_i E_C(\ket{\varphi_i}) =0$. This completes the proof. 

\subsection{Local Unitary Invariance}

From Lemma 2 in Ref.~\cite{LU}, for any two local-unitary equivalent bipartite states $\rho$ and $\rho' = (U_A \otimes U_B) \rho (U_A^\dagger \otimes U_B^\dagger)$, we have 
\begin{align}\label{app:lu}
C(\rho') = O_A C(\rho) O_B,
\end{align}
where $O_A$ and $O_B$ are two unit-determinant orthogonal matrices in $SO(d^2-1)$, and depend on unitary matrices $U_A$ and $U_B$. With this fact, it follows that 
\begin{equation}
\begin{aligned}
\det(C(\rho'))&=\det(O_A C(\rho)O_B)\\
&=\det(O_A)\det(C(\rho))\det(O_B)\\
&=\det(C(\rho)).
\end{aligned}
\end{equation}
Thus, for pure states, the determinant of the correlation matrix, and hence $D$, is invariant under local unitary transformations.

Now, consider two local-unitary equivalent mixed states $\rho$ and $\rho' = (U_A \otimes U_B) \rho (U_A^\dagger \otimes U_B^\dagger)$ with unitary matrices $U_A$ and $U_B$. Note for any pure state decomposition of $\rho= \sum_i p_i \rho_i$, there is a pure state decomposition of $\rho'$ as $\rho' = \sum_i p_i (U_A \otimes U_B) \rho_i (U_A^\dagger \otimes U_B^\dagger)$. This implies that the optimal decomposition of $\rho$ corresponds to the optimal decomposition of $\rho'$. So, we have
\begin{equation}
\begin{aligned}
E_C(\rho)&=\sum_i p_i E_C(\ket{\psi_i})\\
&=\sum_i p_i E_C((U_A\otimes U_B)\ket{\psi_i})\\
&=E_C(\rho').
\end{aligned}
\end{equation}

\subsection{LOCC monotonicity}

Next, we show that $E_C$ is an entanglement monotone \cite{Vidal2000}, and hence it naturally satisfies LOCC monotonicity \cite{Vidal2000, Eltschka2014}. We will derive the formula for $D=|\det C|$ in Lemma \ref{app:lemma-3} below, which is also useful in other sections. We further show that $E_C=D^{1/(d^2-1)}$ is a concave function, thereby establishing it as an entanglement monotone. Note that any bipartite entangled pure state admits a Schmidt decomposition as 
\begin{align}
\ket{\psi} = \sum_{i=1}^d \sqrt{\lambda_i} \ket{\phi_i}_A\ket{\varphi_i}_B,
\end{align}
where $\lambda_i$'s are Schmidt coefficients, $\{\ket{\phi_i}\}_A$ and $\{\ket{\varphi_i}\}_B$ are local orthogonal bases of systems A and B, respectively. This means there exists a local unitary transformation $U_A \otimes U_B$ such that 
\begin{equation}
(U_A\otimes U_B)\ket{\psi}
=\sqrt{\lambda_1}\ket{11}
+\sqrt{\lambda_2}\ket{22}
+\cdots+\sqrt{\lambda_d}\ket{dd},
\end{equation}
By using the local unitary invariance of $\det C$, without loss of generality, it is sufficient to prove the formula of $D=|\det C|$ for $\ket{\psi} = \sum_i \sqrt{\lambda_i} \ket{ii}$. 

The $d^2-1$ generators of $\mathbbm{SU}(d)$ consist of diagonal and off-diagonal matrices. The latter have two types, real symmetric and purely imaginary antisymmetric:
\begin{equation}\label{app:off-diagonal-generators}
\begin{aligned}
\Lambda_{pq}&=\ket{p}\bra{q}+\ket{q}\bra{p},\\
\Lambda'_{pq}&=-\mathrm{i}\ket{p}\bra{q}+\mathrm{i}\ket{q}\bra{p},
\end{aligned}
\end{equation}
for $1\leq p<q\leq d$. Together, they are enumerated as $\{\Lambda_m\}_{m=d}^{d^2-1}$. The diagonal traceless generators are
\begin{align}\label{app:diagonal-generators}
\Lambda_l &= \sqrt{ \frac{2}{l(l+1)} } \Big( \sum_{j=1}^l \ket{j}\bra{j}- l \ket{l+1}\bra{l+1} \Big),
\end{align} 
for $1\leq l\leq d-1$, where $\ket{p}\bra{q}$ denotes the matrix whose $(p,q)$-th component is $1$ and all other components are $0$.

Consider diagonal generators first, i.e., $\Lambda_1,\allowbreak \Lambda_2,\allowbreak \cdots,\allowbreak \Lambda_{d-1}$. Denote the matrix 
\begin{align}\label{app:p}
P=(C_{ij})_{1 \leq i,j \leq d-1} \ , 
\end{align}
where $C_{ij} = \frac{d}{2}\langle \Lambda_i \otimes \Lambda_j \rangle$, and $P$ is a submatrix of the correlation matrix $C$.

\begin{lemma}\label{app:detp}
For $d \otimes d$-dimensional bipartite pure states $\ket{\psi} = \sum_i^d a_i \ket{ii}$, there is
\begin{align}
\det P(\ket{\psi}) = d^{d-2} S_{d-1}(|a_1|^2,|a_2|^2,...,|a_d|^2) \ ,
\end{align}
where $S_{d-1}$ is the $(d-1)$th elementary symmetric polynomial defined by 
\[
S_{d-1}(x_1,...,x_d) = \sum_{1\leq i_1<i_2<...<i_{d-1} \leq d} x_{i_1} x_{i_2} ... x_{i_{d-1}}.
\]

\end{lemma}

\begin{proof}
For 2-qubit states, the lemma can be verified with simple evaluations. We then start with $3 \otimes 3$-dimensional state. For any bipartite state $\ket{\psi} = a \ket{11} +b\ket{22} +c\ket{33}$, we have
\begin{equation}\label{app:c10}
\begin{aligned}
P(\ket{\psi})
&\quad=3\begin{pmatrix}
\tfrac{1}{2}(|a|^2+|b|^2) & \tfrac{1}{2\sqrt{3}}(|a|^2-|b|^2)\\
\tfrac{1}{2\sqrt{3}}(|a|^2-|b|^2) & \tfrac{1}{6}(|a|^2+|b|^2+4|c|^2)
\end{pmatrix}\\[3pt]
&\quad=3B\begin{pmatrix}
|a|^2 & 0 & 0\\
0 & |b|^2 & 0\\
0 & 0 & |c|^2
\end{pmatrix}B^T.
\end{aligned}
\end{equation}
where the matrix $B$ is obtained by deleting the first row of the Helmert matrix $H_3$ and given by  
\begin{align}
B=\begin{pmatrix}
\frac{1}{\sqrt{2}} & -\frac{1}{\sqrt{2}} & 0 \\
\frac{1}{\sqrt{6}} & \frac{1}{\sqrt{6}} & \frac{-2}{\sqrt{6}} 
\end{pmatrix} .
\end{align}
Let $a=a_1,  b=a_2$ and $c=a_3$. Using the Cauchy--Binet formula~\cite{CauchyBinet}, it follows that 
\begin{align}
\det P(\ket{\psi}) &= \det(3 B \ \text{diag}(|a|^2,|b|^2,|c|^2) \ B^T)  \nonumber\\ 
\label{app:c13}
&= 3^2 \sum_{S \subset I_3, |S|=2} (\det B_S)^2 \prod_{i \in S} |a_i|^2 \ ,
\end{align}
where $I_3$ denotes the index set $\{ 1,2,3 \}$, $|S|$ denotes the number of elements in the subset $S \subset I_3$, and $B_S$ is obtained by keeping all rows of $B$ but only those columns whose indices lie in $S$, for example, 
\begin{align}
B_{\{1,2\}}=\begin{pmatrix}
\frac{1}{\sqrt{2}} & -\frac{1}{\sqrt{2}}  \\
\frac{1}{\sqrt{6}} & \frac{1}{\sqrt{6}} 
\end{pmatrix} .
\end{align}
It can be directly verified that $\lvert\det B_S\rvert = \frac{1}{\sqrt{3}}$ for all index subsets $S$. This further implies that
\begin{equation}\label{app:c15}
\begin{aligned}
\det P(\ket{\psi})=3\sum_{\substack{S\subset I_3\\ |S|=2}}\prod_{i\in S}|a_i|^2
=3S_2(|a_1|^2,|a_2|^2,|a_3|^2),
\end{aligned}
\end{equation}
where $S_2$ denotes the second elementary symmetric polynomial. We have proven the case of $d=3$.

We proceed to prove the general case. Consider a bipartite entangled state as $\ket{\psi} = \sum_{i=1}^d a_i \ket{ii}$, define a $(d-1) \times d$ matrix $B_d = (B_{ij})$ with 
\begin{align}\label{app:b}
B_{ij}=
\begin{cases}
   \frac{1}{\sqrt{i(i+1)}} & \text{if} \ j<i+1 ;\\
   -\frac{i}{\sqrt{i(i+1)}} & \text{if} \ j=i+1 ; \\
   0                   & \text{if} \ j>i+1 .
\end{cases}
\end{align}
The matrix $B_d$, obtained by deleting the first row of the Helmert matrix $H_d$, satisfies $B_d B_d^T = \mathbbm{1}_{d-1}$ with the $d-1$-rank identity matrix $\mathbbm{1}_{d-1}$. Equation~(\ref{app:diagonal-generators}) implies that 
\begin{widetext}
\begin{equation}\label{app:a26}
\begin{aligned}
C_{ij}(\ket{\psi})
&=\frac{d}{2}\bra{\psi}\Lambda_i\otimes\Lambda_j\ket{\psi}\\
&=\frac{d}{\sqrt{ij(i+1)(j+1)}}
\bra{\psi}\Biggl[
\Bigl(\sum_{k=1}^i\ket{k}\bra{k}
-i\ket{i+1}\bra{i+1}\Bigr)
\otimes
\Bigl(\sum_{l=1}^j\ket{l}\bra{l}
-j\ket{j+1}\bra{j+1}\Bigr)
\Biggr]\ket{\psi}\\
&=\frac{d}{\sqrt{ij(i+1)(j+1)}}\Biggl(
\sum_{k=1}^{\min\{i,j\}}|a_k|^2
-j\delta_{j\leq d-2}\delta_{j\leq i-1}|a_{j+1}|^2
-i\delta_{i\leq d-2}\delta_{i\leq j-1}|a_{i+1}|^2
+ij\delta_{ij}|a_{i+1}|^2
\Biggr).
\end{aligned}
\end{equation}
\end{widetext}
where the function $\delta_{j\leq q}$ is defined by $\delta_{j\leq q} = 1 $ if $j\leq q$ and  $\delta_{j\leq q} = 0 $ if $j > q$. The last equality (\ref{app:a26}) is based on the fact that $k \leq i \leq d-1$ and $l \leq j \leq d-1$. Recall Eq.~(\ref{app:b}), it follows that $B_{ik}=\delta_{k \leq i}\frac{1}{\sqrt{i(i+1)}} - \delta_{k,i+1}\frac{i}{\sqrt{i(i+1)}}$. This implies the $i$-th row and $j$-th column matrix element of the matrix $B_d \ \text{diag}(|a_1|^2,|a_2|^2,\cdots,|a_d|^2)  {B_d}^T$ satisfies
\begin{widetext}
\begin{equation}\label{app:a31}
\begin{aligned}
&\sum_k B_{ik}|a_k|^2 B_{jk}
=\sum_k\frac{\delta_{k\leq\min\{i,j\}}|a_k|^2}{\sqrt{i(i+1)}\sqrt{j(j+1)}}
-\frac{j\delta_{j\leq d-2}\delta_{j\leq i-1}|a_{j+1}|^2}{\sqrt{i(i+1)}\sqrt{j(j+1)}} 
-\frac{i\delta_{i\leq d-2}\delta_{i\leq j-1}|a_{i+1}|^2}{\sqrt{i(i+1)}\sqrt{j(j+1)}}
+\frac{ij\delta_{ij}|a_{i+1}|^2}{\sqrt{i(i+1)}\sqrt{j(j+1)}}\\
&\quad=\frac{1}{\sqrt{ij(i+1)(j+1)}}\Biggl(
\sum_{k=1}^{\min\{i,j\}}|a_k|^2
-j\delta_{j\leq d-2}\delta_{j\leq i-1}|a_{j+1}|^2
-i\delta_{i\leq d-2}\delta_{i\leq j-1}|a_{i+1}|^2
+ij\delta_{ij}|a_{i+1}|^2\Biggr)\\
&\quad=\frac{1}{d}C_{ij}(\ket{\psi}).
\end{aligned}
\end{equation}
\end{widetext}
where the definition of the function $\delta_{j\leq d-2}$ ensures that the condition of $j+1=k<i+1$ does not contradict the fact that $B_d$ has at most $d-1$ rows. So, similar to Eq.~(\ref{app:c10}), by using Eq.~(\ref{app:a31}), we have 
\begin{align}\label{app:a25}
P(\ket{\psi}) = d B_d \ \text{diag}(|a_1|^2,|a_2|^2,\cdots,|a_d|^2)  {B_d}^T.
\end{align}

Similar to Eq.~(\ref{app:c13}), using the Cauchy--Binet formula~\cite{CauchyBinet} implies that 
\begin{align}
\det P(\ket{\psi}) &= d^{d-1} \sum_{S \subset I_d, |S|=d-1} (\det B_S)^2 \prod_{i \in S} |a_i|^2.
\end{align}
It remains to show $\lvert\det B_{d,S}\rvert=\frac{1}{\sqrt{d}}$ for every $(d-1)$-element subset $S\subset\{1,\dots,d\}$. Note that $B_d B_d^T=\mathbbm{1}_{d-1}$, so $\sum_S(\det B_{S})^2=1$ by Cauchy--Binet applied to $\det(\mathbbm{1}_{d-1})$. By the structure of the Helmert matrix, all $\binom{d}{d-1}=d$ maximal minors of $B_d$ have the same absolute value (this can be verified by expanding along the last nonzero column of each $B_{S}$; see also~\cite{CauchyBinet}). Hence $d(\det B_{S})^2=1$, giving $|\det B_{S}|=1/\sqrt{d}$. So, we get that 
\begin{align}
\det P(\ket{\psi}) &= d^{d-2} \sum_{S \subset I_d, |S|=d-1}  \ \prod_{i \in S} |a_i|^2  
\nonumber\\
&= d^{d-2} S_{d-1}(|a_1|^2,|a_2|^2,\cdots,|a_d|^2). \label{app:a28}
\end{align}
This completes the proof of the lemma.

\end{proof}

Next, consider the off-diagonal generators of $\mathbbm{SU}(d)$ in Eq.~(\ref{app:off-diagonal-generators}). Denote all the off-diagonal generators as $\Lambda_{d}^{od}, \cdots,\Lambda_{d^2-1}^{od}$.

\begin{lemma}\label{app:lemma-2}
For any $d \otimes d$-dimensional bipartite pure state $\ket{\psi} = \sum_i^d a_i \ket{ii}$ with non-negative real coefficients $a_i$, there are 
\begin{itemize}
    \item [(1)] $C_{ij}(\ket{\psi
})=0$ if $i \leq d-1$ and $j > d-1$, or $i > d-1$ and $j \leq d-1$, i.e., $\langle \Lambda_i \otimes \Lambda_j^{od} \rangle = \langle \Lambda_i^{od} \otimes \Lambda_j \rangle =0$;
\item[(2)]$C_{ij}(\ket{\psi})= \pm d \delta_{ij} a_k a_l$ if $i,j > d-1$, where $k$ and $l$ depend on $i,j$, i.e., $\frac{d}{2}\langle \Lambda_i^{od} \otimes \Lambda_j^{od} \rangle  =  \pm d \delta_{ij} a_k a_l$, $\Lambda_i^{od}$, $\Lambda_j^{od}$ are $\ket{k}\bra{l} + \ket{l}\bra{k} $ or $ -\mathrm{i} \ket{k}\bra{l} +\mathrm{i} \ket{l}\bra{k} $.
\end{itemize}
\end{lemma}

\begin{proof}
Denote $\langle \Lambda_i \otimes \Lambda_j^{od} \rangle = \bra{\psi} \Lambda_i \otimes \Lambda_j^{od} \ket{\psi}$. Recalling Eqs.(\ref{app:off-diagonal-generators},\ref{app:diagonal-generators}), we have 
\begin{equation}
\begin{aligned}
&\langle\Lambda_\mu\otimes\Lambda_\nu^{od}\rangle
=\sqrt{\frac{2}{\mu(\mu+1)}}\sum_{k,l}a_k a_l\\
&\quad\times\bra{kk}\Biggl[
\Biggl(\sum_{u=1}^{\mu}\ket{u}\bra{u}
-\mu\ket{\mu+1}\bra{\mu+1}\Biggr)\\
&\quad\otimes
\bigl(-\mathrm{i}\ket{p}\bra{q}
+\mathrm{i}\ket{q}\bra{p}\bigr)
\Biggr]\ket{ll},
\end{aligned}
\end{equation}
then we can obtain that 
$\langle \Lambda_i \otimes \Lambda_j^{od} \rangle =0$ since $p<q$, where the two cases of $\Lambda_j^{od} = -\mathrm{i} \ket{p}\bra{q} +\mathrm{i} \ket{q}\bra{p}$ and $\Lambda_j^{od}  = \ket{p}\bra{q} +\ket{q}\bra{p}$ are the same. Following the same proof procedure, we have $\langle \Lambda_i^{od} \otimes \Lambda_j \rangle =0$.

On the other hand, the quantity $\langle \Lambda_i^{od} \otimes \Lambda_j^{od} \rangle$ is given by 
\begin{equation}
\begin{aligned}
\langle\Lambda_i^{od}\otimes\Lambda_j^{od}\rangle
={}&\bra{\psi}\bigl(\ket{k}\bra{l}+\ket{l}\bra{k}\bigr)\\
&\otimes\bigl(\ket{u}\bra{v}+\ket{v}\bra{u}\bigr)\ket{\psi}\\
={}&\delta_{ku}\delta_{lv}a_k a_l
\Bigl[\bra{kk}(\ket{kk}\bra{ll})\ket{ll}\\
&+\bra{ll}(\ket{ll}\bra{kk})\ket{kk}\Bigr]\\
={}&2\delta_{ij}a_k a_l,
\end{aligned}
\end{equation}
where $k<l$ and $u<v$. 

We can obtain a similar result for complex generators $\Lambda_p^{od} = -\mathrm{i} \ket{k}\bra{l} +\mathrm{i} \ket{l}\bra{k}, \ \Lambda_q^{od} = -\mathrm{i} \ket{u}\bra{v} +\mathrm{i} \ket{v}\bra{u}$ in Eq.~(\ref{app:off-diagonal-generators}). In fact, we obtain that $\langle \Lambda_p^{od} \otimes \Lambda_q^{od} \rangle = -2\delta_{pq} a_k a_l$. By using the equality of $C_{ij} = \frac{d}{2}\langle \Lambda_i \otimes \Lambda_j \rangle$, the lemma follows.

\end{proof}

\begin{lemma}\label{app:lemma-3}
For any $d \otimes d$ pure state $\ket{\psi}$, we have
\begin{align}
| \det(C) | = d^{d^2-2} \ S_{d-1}(\rho_A) \ \big( \det(\rho_A) \big)^{d-1}
\end{align}
where $\rho_A= {\rm Tr}_B\ket{\psi}\bra{\psi}$ and 
\[
S_{k}(\rho_A) = \sum_{i_1<...<i_k} \lambda_{i_1} \lambda_{i_2}\cdots\lambda_{i_k}
\]
 is the $k$-th elementary symmetric polynomial of eigenvalues of $\rho_A$.
\end{lemma}

\begin{proof}
Since $\det C$ and the eigenvalues of $\rho_A$ are locally unitary invariant, without loss of generality, it is sufficient to prove the lemma for $\ket{\psi} = \sum_{i=1}^d a_i \ket{ii}$. By Lemma \ref{app:lemma-2}, the matrix $C(\ket{\psi})$ is a block matrix given by 
\begin{align}\label{app:c-block}
C(\ket{\psi})=
\begin{pmatrix}
P(\ket{\psi}) & 0 \\
0 & Q(\ket{\psi}) \\ 
\end{pmatrix}
\end{align}
where $P=(C_{ij})_{1 \leq i,j \leq d-1}$, defined in  Eq.~(\ref{app:p}), and $Q=(C_{ij})_{d-1 < i,j \leq d^2-1}$, $Q(\ket{\psi})$ is a diagonal matrix, see Lemma \ref{app:lemma-2}(2). By Lemma \ref{app:detp} we have
\begin{align}
\det C(\ket{\psi}) &= \det P(\ket{\psi}) \det Q(\ket{\psi})  \notag \\
&= d^{d-2} S_{d-1}(|a_1|^2,|a_2|^2,...,|a_d|^2) \det Q(\ket{\psi})  \notag \\
&= d^{d-2} S_{d-1}(\rho_A) \det Q(\ket{\psi}) \ . \label{app:detc}
\end{align}
From the local unitary invariance of $\det C$, $\det C(\ket{\psi})$ is symmetric with respect to Schmidt coefficients. For example, when $d=3$ from Lemma \ref{app:lemma-2}(2) it follows that  $Q(\ket{\psi})= 3{\rm diag}(\pm ab,\pm ab,\pm ac,\pm ac,\pm bc,\pm bc)$ which implies $\det Q(\ket{\psi}) = \pm 3^6 a^4 b^4 c^4$. 

In general, since each product $a_i a_j$ with $i<j$ appears twice up to a sign in the diagonal entries of $Q$, we have 
\begin{equation}\label{app:a36}
\begin{aligned}
\det Q(\ket{\psi})&=\pm d^{d^2-d}\prod_{i=1}^d|a_i|^{2(d-1)}\\
&=\pm d^{d^2-d}(\det\rho_A)^{d-1}.
\end{aligned}
\end{equation}
Combining this result with Eq.~(\ref{app:detc}) completes the proof.

\end{proof}

Note that the quantity 

\[
\mathcal{C}_k(\ket{\psi}) = \big( S_k(\rho_A)/S_k(\frac{1}{d},\cdots,\frac{1}{d})\big)^{\frac{1}{k}}
\]
 is the $k$-th concurrence monotone~\cite{Gour2005}, and $G(\ket{\psi}) = d (\det\rho_A)^{\frac{1}{d}}$ is G-concurrence~\cite{Gour2005}. By Lemma \ref{app:lemma-3}, we have the following formula:
\begin{align}\label{app:lc}
D(\ket{\psi}) = \mathcal{C}_{d-1}(\ket{\psi})^{d-1} \ G(\ket{\psi})^{d^2 -d} \ ,
\end{align}
where $D(\ket{\psi}) = | \det C(\ket{\psi}) |$. Both $\mathcal{C}_{d-1}(\ket{\psi})$ and $G(\ket{\psi})$ are entanglement monotones and are non-increasing under LOCC. 

In what follows, we prove that $D^{\frac{1}{d^2-1}}$ is an entanglement monotone \cite{Vidal2000}. We have shown $E_C=D^{\tfrac{1}{d^2-1}}$ satisfies all conditions except for concavity. We now proceed to show that $E_C$ is concave. It has been shown that ${S_k(\rho_A)}^{\frac{1}{k}}$ is concave for all $k$~\cite{S_kconcave, Gour2005}, and their geometric mean $\big( \prod_{k=1}^n {S_{i_k}(\rho_A)}^{\frac{1}{i_k}} \big)^{\frac{1}{n}}$ is also concave~\cite{Concave}. By Lemma \ref{app:lemma-3} we obtain that 
\begin{align}
    D^{\frac{1}{d^2-1}} = |\det C|^{\frac{1}{d^2-1}} = d^{\frac{d^2-2}{d^2-1}} \big( (e_{d-1})^{d-1} (e_d)^{d^2-d} \big)^\frac{1}{d^2-1} ,
\end{align}
where $e_k =S_k(\rho_A)^{\frac{1}{k}}$. This means $D^{\frac{1}{d^2-1}}$ is concave, so $E_C=D^{\frac{1}{d^2-1}}$ is an entanglement monotone. This completes the proof of Theorem \ref{app:theorem-s1}.
\refstepcounter{example}\label{app:example}
\noindent\textbf{Example~\theexample.} We show that the quantity $E_C > 0$ for irreducible entangled states (defined as one that cannot be described by a lower-dimensional bipartite quantum system) in high-dimensional Hilbert space. For $d=3$, the generators reduce to the eight Gell-Mann matrices~\cite{Kimura2003} as 
\begin{equation}\label{app:su31}
\begin{aligned}
\Lambda_1&=\begin{pmatrix}0&1&0\\1&0&0\\0&0&0\end{pmatrix},&
\Lambda_2&=\begin{pmatrix}0&-\mathrm{i}&0\\\mathrm{i}&0&0\\0&0&0\end{pmatrix},\\[3pt]
\Lambda_3&=\begin{pmatrix}0&0&1\\0&0&0\\1&0&0\end{pmatrix},&
\Lambda_4&=\begin{pmatrix}0&0&-\mathrm{i}\\0&0&0\\\mathrm{i}&0&0\end{pmatrix},\\[3pt]
\Lambda_5&=\begin{pmatrix}0&0&0\\0&0&1\\0&1&0\end{pmatrix},&
\Lambda_6&=\begin{pmatrix}0&0&0\\0&0&-\mathrm{i}\\0&\mathrm{i}&0\end{pmatrix},\\[3pt]
\Lambda_7&=\begin{pmatrix}1&0&0\\0&-1&0\\0&0&0\end{pmatrix},&
\Lambda_8&=\tfrac{1}{\sqrt{3}}\begin{pmatrix}1&0&0\\0&1&0\\0&0&-2\end{pmatrix}.
\end{aligned}
\end{equation}
Now, consider a $3 \otimes 3$-dimensional bipartite pure state $a\ket{00}+b\ket{11}+c\ket{22}$ with $a^2+b^2+c^2=1$, $a,b,c$ are real numbers. The correlation matrix is given by 
\begin{equation}
\begin{aligned}
C&=\begin{pmatrix}Q_3&0\\0&P_3\end{pmatrix},\\
Q_3&=\operatorname{diag}(3ab,-3ab,3ac,-3ac,3bc,-3bc),\\
P_3&=\begin{pmatrix}
\tfrac32(a^2+b^2)&\tfrac{\sqrt3}{2}(a^2-b^2)\\
\tfrac{\sqrt3}{2}(a^2-b^2)&\tfrac12(a^2+b^2+4c^2)
\end{pmatrix}.
\end{aligned}
\end{equation}
This implies $|\det C| = 2187 (a^2b^2+a^2c^2+b^2c^2) a^4b^4c^4 = 3^7 \cdot S_2(\rho_A) \cdot (\det \rho_A)^2$, where eigenvalues of $\rho_A$ are given by $a^2,b^2$ and $c^2$. This is consistent with Lemma \ref{app:lemma-3}. The new bipartite entanglement measure for this state is given by $E_C = \big( 3^7 (a^2b^2+a^2c^2+b^2c^2) a^4b^4c^4 \big)^{1/8} >0$ if and only if $|a|,|b|,|c|>0$. In general, properties (4) and (5) in Theorem \ref{app:theorem-s1} follow from Lemma \ref{app:lemma-3}. This completes the proof of Theorem \ref{app:theorem-s1}.

\section{Generalization to any bipartite states}\label{app:unequal-dim}

We have focused on $d \otimes d$-dimensional bipartite entangled states in Appendix~\ref{app:equal-dim}. In this section, we extend the aforementioned entanglement measure to general $d_1 \otimes d_2$-dimensional states. 

For any $d_1 \otimes d_2$-dimensional quantum states, define a correlation matrix $C$ with elements:
\begin{equation}\label{app:no-coefficient-c}
\begin{gathered}
C_{ij}=\frac12\operatorname{Tr}(\rho\Lambda_i\otimes\Lambda_j),\\
1\leq i\leq d_1^2-1,\qquad 1\leq j\leq d_2^2-1,
\end{gathered}
\end{equation}
where $\{ \Lambda_i \}$ and $\{ \Lambda_j \}$ are generators of $\mathbbm{SU}(d_1)$ and $\mathbbm{SU}(d_2)$, respectively. Note that the definition herein differs from that in Eq.~(\ref{app:correlation-matrix}), as we do not incorporate a normalization constant. Define the quantity for pure states as 
\begin{align}\label{app:d2}
    D(\ket{\psi}) = \prod_{i=1}^{\min \{d_1^2-1, d_2^2-1\}} \sigma_i(C),
\end{align}
where $\sigma_i(C)$ are singular values of $C(\ket{\psi})$. Thus, $E_C$ can be generalized as $E_C(\ket{\psi}) = D(\ket{\psi})^{\frac{1}{d^2-1}}$ with $d=\min\{d_1,d_2\}$, i.e., the geometric mean of the singular values, which reduces to the measure defined in Eq.~(\ref{app:e}) when $d_1=d_2$ (differing only by a normalization constant). We then extend $E_C$ to mixed states via the convex roof extension~\cite{Horodecki2009}. We show that this generalization remains an entanglement measure.

\begin{theorem}\label{app:thms2}
The quantity $E_C(\rho)$ is an entanglement measure for all $d_1 \otimes d_2$-dimensional quantum states with any integers $d_i\geq 2$, i.e., it satisfies the following properties:
\begin{itemize}
    \item[(1)] Vanishing on separable states: if $\rho$ is separable, then $E_C(\rho) = 0$. 
    \item[(2)] Local unitary invariance: for any local unitary transformation $U_A \otimes U_B$, $E_C((U_A \otimes U_B) \rho (U_A^\dagger \otimes U_B^\dagger)) = E_C(\rho)$.
  \item[(3)] LOCC monotonicity: for any LOCC operation $\mathcal{E}(\rho) = \sum_k (A_k \otimes B_k) \rho (A_k^\dagger \otimes B_k^\dagger)$ with $\sum_k A_k^\dagger A_k \otimes B_k^\dagger B_k = \mathbbm{1}$, $E_C(\mathcal{E}(\rho)) \leq E_C(\rho)$.
\end{itemize}
\end{theorem}

The proofs of properties (1) and (2) are similar to those in Appendix~\ref{app:equal-dim}. Note that for a separable pure state, its correlation matrix $C=\frac{1}{2}R^T S$ is a rank-$1$ matrix. Since a rank-$1$ matrix has only one non-zero singular value, it follows that $D(\ket{\psi})=0$. Similar to Eq.~(\ref{app:lu}), if $\ket{\varphi'} = (U_A \otimes U_B) \ket{\varphi}$, then $C(\ket{\varphi'}) = O_A C(\ket{\varphi}) O_B$. Consequently, the singular values of the correlation matrix $C$ are local unitary invariant; this means $E_C(\ket{\varphi})$ is local unitary invariant. 

Next, we need to prove the LOCC monotonicity. 

\subsection{Preliminaries}

Using the standard generators of $\mathbbm{SU}(d)$, the set of generators for $\mathbbm{SU}(m)$ can always be embedded into the generators for higher-dimensional $\mathbbm{SU}(n)$ ($m<n$). For instance, the generators of $\mathbbm{SU}(2)$, three Pauli matrices, can be embedded into the generator set of $\mathbbm{SU}(3)$, which correspond to $\Lambda_1, \Lambda_2, \Lambda_7$ in Eq.~(\ref{app:su31}). 

Without loss of generality, for a $d_1 \otimes d_2$-dimensional bipartite quantum state, let $d_1 \leq d_2$. The $d_1 \otimes d_2$-dimensional states can be regarded as $d_2 \otimes d_2$-dimensional states, and we prove that the correlation matrix of the former can be embedded into that of the latter. 

Let us first consider an example. $\ket{\psi} = a\ket{00}+ b\ket{11}$ is a $2 \otimes 3$-dimensional pure state, the correlation matrix is
\begingroup
\setlength{\arraycolsep}{3pt}
\begin{align}\label{app:d4}
    C=
    \begin{pmatrix}
ab& 0 & 0 & 0 & 0 & 0 & 0 & 0 \\
0 &-ab& 0 & 0 & 0 & 0 & 0 & 0 \\
0 & 0 & 0 & 0 & 0 & 0 &\frac{1}{2}&\frac{1}{2\sqrt{3}}(a^2-b^2)  \\
\end{pmatrix}
\end{align}
Regard $\ket{\psi}$ as a $3 \otimes 3$-dimensional state, by Eq.~(\ref{app:no-coefficient-c}), the correlation matrix is given by 
\begin{align}
    \widetilde{C}=
\begin{pmatrix}
ab& 0 & 0 & 0 & 0 & 0 & 0 & 0 \\
0 &-ab& 0 & 0 & 0 & 0 & 0 & 0 \\
0 & 0 & 0 & 0 & 0 & 0 & 0 & 0 \\
0 & 0 & 0 & 0 & 0 & 0 & 0 & 0 \\
0 & 0 & 0 & 0 & 0 & 0 & 0 & 0 \\
0 & 0 & 0 & 0 & 0 & 0 & 0 & 0 \\
0 & 0 & 0 & 0 & 0 & 0 &\frac{1}{2}&\frac{1}{2\sqrt{3}}(a^2-b^2)  \\
0 & 0 & 0 & 0 & 0 & 0 &\frac{1}{2\sqrt{3}}(a^2-b^2)&\frac{1}{6} \\
\end{pmatrix} 
\end{align}
\endgroup
By retaining only the 1st, 2nd, and 7th rows of $\widetilde{C}$, we obtain $C$. Note that the indices 1, 2, and 7 correspond to those of the Pauli matrices embedded into the Gell-Mann matrices.

\begin{lemma}\label{app:lemma-4}
Consider a $d_1 \otimes d_2$-dimensional pure state $\ket{\psi} = \sum_{i=1}^{d_1} a_i \ket{ii}$, $d_1  \leq d_2$, the correlation matrix of the state is $C(\ket{\psi})$. Regard $\ket{\psi}$ as a $d_2 \otimes d_2$-dimensional state, the corresponding correlation matrix is denoted as $\widetilde{C}(\ket{\psi})$ using the generators of $\mathbbm{SU}(d_2)$.  $\widetilde{C}(\ket{\psi})$ retains only the embedded rows, and the matrix obtained by deleting the other rows is $C(\ket{\psi})$, where the embedded rows refer to the rows corresponding to the indices of the $\mathbbm{SU}(d_1)$ generators embedded into the $\mathbbm{SU}(d_2)$ generators.
\end{lemma}

\begin{proof}
There exists an embedding 
\begin{align}
\Phi: \mbox{generators of} \ \mathbbm{SU}(d_1) \to \mbox{generators of} \ \mathbbm{SU}(d_2)    
\end{align}
where $\Phi$ is the operation of padding the $d_1 \times d_1$ matrix with zero elements to form a $d_2 \times d_2$ matrix. To make a distinction, among the generators of $\mathbbm{SU}(d_2)$, those embedded images $\Phi(\Lambda_i)$ are referred to as embedded generators, represented by
\begin{equation}
\Phi(\Lambda_i) = 
\begin{pmatrix}
\Lambda_i & 0 \\
0         & 0 \\
\end{pmatrix} .
\end{equation}
Similarly, padding the matrix $\ket{\psi}\bra{\psi}$ with zero elements forms a $d_2^2 \times d_2^2$ matrix. The resultant matrix  $\Phi(\ket{\psi}\bra{\psi})$ corresponds to the density matrix of the quantum state obtained by regarding $\ket{\psi}$ as a $d_2 \otimes d_2$ bipartite state, i.e.,  
\begin{equation}
\Phi(\ket{\psi}\bra{\psi}) = 
\begin{pmatrix}
\ket{\psi}\bra{\psi} & 0 \\
0         & 0 \\
\end{pmatrix} .
\end{equation}

Next, we calculate the correlation matrix $\widetilde{C}$ corresponding to the quantum state obtained by regarding $\ket{\psi}$ as a $d_2 \otimes d_2$-dimensional bipartite state, consider those embedded generators, we have 
\begin{equation}
\begin{aligned}
\widetilde{C}_{ij}
&=\tfrac12\operatorname{Tr}\bigl(\Phi(\ket{\psi}\bra{\psi})\Phi(\Lambda_i)\otimes\Lambda_j\bigr)\\
&=\tfrac12\operatorname{Tr}\bigl(\ket{\psi}\bra{\psi}\Lambda_i\otimes\Lambda_j\bigr)\\
&=C_{ij},
\end{aligned}
\end{equation}
This equation stems from the following fact:
\begin{equation}
\begin{aligned}
\Phi(\ket{\psi}\bra{\psi})\Phi(\Lambda_i)\otimes\Lambda_j
={}&\begin{pmatrix}
\ket{\psi}\bra{\psi} & 0\\0&0
\end{pmatrix}\\
&\quad\times\begin{pmatrix}
\Lambda_i\otimes\Lambda_j & 0\\0&0
\end{pmatrix}\\
={}&\begin{pmatrix}
\ket{\psi}\bra{\psi}\,\Lambda_i\otimes\Lambda_j&0\\0&0
\end{pmatrix},
\end{aligned}
\end{equation}
where $i$ is the index corresponding to the embedded generator. We have proven that the corresponding matrix elements of $\widetilde{C}$ are equal to those of $C$. Therefore, $C$ can be obtained by retaining the rows of $\widetilde{C}$ that correspond to the embedded generator indices.

\end{proof}

Next, we present the expression of $D(\ket{\psi})$ for pure states.

\begin{lemma}\label{app:lemma-5}
For any $d_1 \otimes d_2$-dimensional pure state $\ket{\varphi}$ with $d_1 \leq d_2$, the quantity (\ref{app:d2}) is given by 
\begin{equation}
\begin{aligned}
D(\ket{\varphi})
={}&\frac{\det(\rho_A)^{d_1-1}}{\sqrt{d_1d_2}}\\
&\quad\times\sqrt{(d_2-d_1)S_{d_1-1}(\rho_A^2)
+S_{d_1-1}(\rho_A)^2},
\end{aligned}
\end{equation}
where $\rho_A = {\rm Tr}_B \ket{\varphi}\bra{\varphi}$, 
\[
S_{k}(\rho_A) = \sum_{1\leq i_1<\cdots<i_k\leq d_1} \lambda_{i_1} \lambda_{i_2} \cdots \lambda_{i_{k}}
\]
 is the elementary symmetric polynomial of spectrum of $\rho_A$, and we define $S_0(\rho_A) =1$.
\end{lemma}

\begin{proof}
Since $D$ is local unitary invariant, it is sufficient to prove the result for $\ket{\psi} = \sum_{i=1}^{d_1} \sqrt{\lambda_i} \ket{ii}$. From Lemma \ref{app:lemma-4}, the correlation matrix $C$ can be obtained by deleting certain rows from $\widetilde{C}$. Since $\widetilde{C}$ is a block-diagonal matrix according to Eq.~(\ref{app:c-block}), $C$ is a block-diagonal matrix defined by 
\begin{align}\label{app:d8}
C=
\begin{pmatrix}
P & 0 \\
0 & Q \\ 
\end{pmatrix} ,
\end{align}
where the row indices corresponding to $P$ are diagonal generators of $\mathbbm{SU}(d_1)$ and those corresponding to $Q$ are off-diagonal generators of $\mathbbm{SU}(d_1)$. 

We first calculate the product of the singular values of $P$, based on Lemma \ref{app:detp}. From Eq.~(\ref{app:a25}), it follows that $\widetilde{P} = B_{d_2} \ \text{diag}(\lambda_1,\lambda_2,\cdots,\lambda_{d_2})B_{d_2}^T$, where $\widetilde{P}$ is the block of $\widetilde{C}$ that corresponds to the diagonal generators, and $\lambda_{d_1+1} = \lambda_{d_1+2}=\cdots=\lambda_{d_2}=0$. 

By Lemma \ref{app:lemma-4}, $P$ can be obtained by deleting certain rows from $\widetilde{P}$, i.e., 
\begin{align}
    P&= (\mathbbm{1}_{d_1-1},0) B_{d_2} \text{diag}(\lambda_1,\cdots,\lambda_{d_1},0,\cdots,0) B_{d_2}^T \nonumber\\
    &= B_{d_1} A (\mathbbm{1}_{d_1},0) B_{d_2}^T,
\end{align}
where $B_{k}$ is given in Eq.~(\ref{app:b}), $A=\text{diag}(\lambda_1,\lambda_2,\cdots,\lambda_{d_1})$ and $(\mathbbm{1}_{d_1},0)$ is a block matrix consisting of the identity matrix and zeros. Then we have
\begin{align}
    PP^T&= B_{d_1}A(\mathbbm{1}_{d_1},0) B_{d_2}^T B_{d_2} (\mathbbm{1}_{d_1},0)^T A B_{d_1}^T
    \nonumber
    \\    
    &= B_{d_1} A \big( \mathbbm{1}_{d_1}-\frac{1}{d_2}\boldsymbol{1}* \boldsymbol{1}^T \big) A B_{d_1}^T,
    \label{app:d10}
\end{align}
where $\boldsymbol{1}=(1,\cdots, 1)^T$, and the equality $B_{d_2}^T B_{d_2} = \mathbbm{1}_{d_2}-\frac{1}{d_2}\boldsymbol{1}* \boldsymbol{1}^T$ is a property of the Helmert matrix. 

Note $PP^T$ is a $(d_1-1) \times (d_1-1)$ matrix, which depends on the number of diagonal generators of $\mathbbm{SU}(d_1)$. The equation (\ref{app:d10}) is similar to $(B_{d_1} A B_{d_1}^T)^2 = B_{d_1} A \big(\mathbbm{1}_{d_1}- \frac{1}{d_1}\boldsymbol{1}* \boldsymbol{1}^T \big) A B_{d_1}^T$. Denote $W := B_{d_1} A B_{d_1}^T$. By Eq.~(\ref{app:d10}), it follows that 
\begin{equation}
\begin{aligned}
PP^T&=B_{d_1}A^2 B_{d_1}^T-\frac{1}{d_2}\boldsymbol{v}*\boldsymbol{v}^T,\\
W^2&=B_{d_1}A^2 B_{d_1}^T-\frac{1}{d_1}\boldsymbol{v}*\boldsymbol{v}^T,
\end{aligned}
\end{equation}
where $\boldsymbol{v} = B_{d_1}(\lambda_1,\cdots,\lambda_{d_1})^T$. We utilize this relationship to derive the formula for the product of the singular values of matrix $P$. In fact, from the equation $\det(X- \boldsymbol{u}*\boldsymbol{u}^T) = (1- \boldsymbol{u}^T X^{-1} \boldsymbol{u})\det X $, we obtain
\begin{align}\label{app:d12}
    \det PP^T &= (1 - \frac{1}{d_2}\boldsymbol{v}^T M^{-1} \boldsymbol{v} ) \det M \ , \\
    \det (W^2) &= (1 - \frac{1}{d_1}\boldsymbol{v}^T M^{-1} \boldsymbol{v} ) \det M \ , \label{app:d13}
\end{align}
where $M=B_{d_1} A^2 B_{d_1}^T$. This proves the desired identity on the open set where $M$ is invertible. Since both sides of the above equations are polynomial functions of the Schmidt coefficients $\{\lambda_i\}$, the identity extends automatically to all $\{\lambda_i\}$ by polynomial continuation. In particular, the resulting polynomial identity remains valid even when $M$ is singular.

We then calculate $\det W^2$ and $\det M$, and solve for $\det PP^T$. Recall Eqs.~(\ref{app:a25},\ref{app:a28}), from Lemma \ref{app:detp} we have proven that $\det \big( B_d \ \text{diag}(x_1,x_2,\cdots,x_d) B_d^T \big)  = \frac{1}{d} S_{d-1}(x_1,...,x_d)$. So, we have
\begin{equation}
\begin{aligned}
\det W^2
&=\bigl(\det B_{d_1} A B_{d_1}^T\bigr)^2\\
&=\frac{1}{d_1^2}
\bigl(S_{d_1-1}(\lambda_1,\ldots,\lambda_{d_1})\bigr)^2\\
&=\frac{1}{d_1^2}S_{d_1-1}(\rho_A)^2,
\end{aligned}
\end{equation}
and
\begin{equation}
\begin{aligned}
\det M
&=\det(B_{d_1}A^2 B_{d_1}^T)\\
&=\frac{1}{d_1}
S_{d_1-1}(\lambda_1^2,\ldots,\lambda_{d_1}^2)\\
&=\frac{1}{d_1}S_{d_1-1}(\rho_A^2).
\end{aligned}
\end{equation}
Substitute into Eq.~(\ref{app:d13}) to solve $\boldsymbol{v}^T M^{-1} \boldsymbol{v} = d_1- \frac{{S_{d_1-1}(\rho_A)}^2}{S_{d_1-1}(\rho_A^2)}$, and then by substituting back into Eq.~(\ref{app:d12}) we obtain
\begin{equation}
\det PP^T
=\frac{(d_2-d_1)S_{d_1-1}(\rho_A^2)
+S_{d_1-1}(\rho_A)^2}{d_1d_2}.
\end{equation}
Thus, the product of the singular values $\{s_i\}$ of $P$ is given by
\begin{equation}
\prod_i s_i
=\sqrt{\frac{(d_2-d_1)S_{d_1-1}(\rho_A^2)
+S_{d_1-1}(\rho_A)^2}{d_1d_2}}.
\end{equation}

Finally, we compute the product of the singular values of $Q$ in Eq.~(\ref{app:d8}). From Lemma \ref{app:lemma-4}, if we delete certain columns of $C$, we obtain the correlation matrix corresponding to $\ket{\psi}$, which is regarded as a $d_1 \otimes d_1$-dimensional state. Since the deleted columns do not affect the main diagonal entries, from Eq.~(\ref{app:a36}) in Lemma \ref{app:lemma-3} the product of the singular values of $Q$ is given by $\det(\rho_A)^{d_1-1}$. Notably, $Q$ here carries no factor of $d$. The product of the singular values of $C$ is the product of the singular values of $P$ and $Q$. This has completed the proof of the lemma.

\end{proof}

The product of singular values of the correlation matrix in Eq.~(\ref{app:d4}) is
\begin{equation}
\begin{aligned}
D&=a^2b^2\sqrt{\frac14+\frac1{12}(a^2-b^2)^2}\\
&=\frac{\lambda_1\lambda_2}{\sqrt6}\sqrt{1+\lambda_1^2+\lambda_2^2},
\end{aligned}
\end{equation}
which is consistent with Lemma \ref{app:lemma-5}. Setting $d_1 = d_2 =d$, Lemma \ref{app:lemma-5} implies Lemma \ref{app:lemma-3}:
\begin{equation}
\begin{aligned}
|\det C'|&=d^{d^2-1}|\det C|=d^{d^2-1}D\\
&=d^{d^2-2}\det(\rho_A)^{d-1}S_{d-1}(\rho_A).
\end{aligned}
\end{equation}

\subsection{LOCC Monotonicity}\label{app:sec-locc-asymmetric}

As we established in Appendix~\ref{app:equal-dim}, a function of pure quantum states qualifies as an entanglement monotone~\cite{Vidal2000} (and is thus non-increasing under any local operations and classical communication, LOCC) if it is concave in the Schmidt coefficients of the state and vanishes on all product states. For our candidate measure $E_C(\ket{\psi})=D(\ket{\psi})^{1/(d_1^2-1)}$, we already treated the case of equal local dimensions $d_1=d_2$ in Appendix~\ref{app:equal-dim}. Throughout this section, we therefore assume $d_2>d_1$ and use the shorthand $d:=d_1$ for simplicity.

We begin our proof by showing that $E_C$ is concave as a function of the Schmidt probability vector $\boldsymbol{\lambda}=(\lambda_1,\ldots,\lambda_d)$, where each $\lambda_i\ge 0$ and the entries satisfy the normalization condition $\sum_i\lambda_i=1$. Using Lemma~\ref{app:lemma-5}, we can rewrite the pure-state quantity $D$ as
\begin{equation}
\bigl(D(\boldsymbol{\lambda})\bigr)^2
=\frac{S_d(\boldsymbol{\lambda})^{2(d-1)}}{d\,d_2}
\Bigl[K S_{d-1}(\boldsymbol{\lambda}^2)+S_{d-1}(\boldsymbol{\lambda})^2\Bigr],
\end{equation}
with $K:=d_2-d>0$.
This will be extended to simplify the analysis. Define the extended function
\begin{equation}\label{app:e-c-x-73}
\begin{aligned}
E_C(\boldsymbol{x})
&:=\frac{S_d(\boldsymbol{x})^{\frac{1}{d+1}}}
{(d\,d_2)^{\frac{1}{2(d^2-1)}}}\\
&\quad\times
\Bigl[K S_{d-1}(\boldsymbol{x}^2)
+S_{d-1}(\boldsymbol{x})^2\Bigr]^{\frac{1}{2(d^2-1)}},
\end{aligned}
\end{equation}
where $\boldsymbol{x}=(x_1,\ldots,x_d)\in\mathbb{R}_+^d$, $\boldsymbol{x}^2=(x_1^2,\ldots,x_d^2)$, $\mathbb{R}_+$ denotes the set of all non-negative real numbers, and $\mathbb{R}_{++}$ denotes the set of all strictly positive real numbers. Note that $E_C(\boldsymbol{x})$ is a positive homogeneous function of degree one. Our proof that $E_C$ is concave on $\mathbb{R}_+^d$ proceeds in two sequential steps:

\textbf{Step 1.} The logarithm of $E_C$ is concave on  $\mathbb{R}_{++}^d$.

For strictly positive entries $x_i>0$, from identities $S_d(x)=\prod_{i=1}^d x_i$, $\ S_{d-1}(x)=\big(\prod_{i=1}^d x_i\big)\sum_{i=1}^d x_i^{-1}$, and $\ S_{d-1}(x^2)=\big(\prod_{i=1}^d x_i\big)^2\sum_{i=1}^d x_i^{-2}$, one can rewrite $E_C(\boldsymbol{x})$ into
\begin{equation}\label{app:e-c-x}
\begin{aligned}
E_C(\boldsymbol{x})
&=\frac{\bigl(\prod_{i=1}^d x_i\bigr)^{\frac{d}{d^2-1}}}
{(d\,d_2)^{\frac{1}{2(d^2-1)}}}\\
&\quad\times
\Biggl[
\Bigl(\sum_{i=1}^d x_i^{-1}\Bigr)^2
+K\sum_{i=1}^d x_i^{-2}
\Biggr]^{\frac{1}{2(d^2-1)}}.
\end{aligned}
\end{equation}

The following leverages a standard result for homogeneous functions to simplify our task: for any positive, degree-one homogeneous function on $\mathbb{R}_{++}^d$, concavity of the function is equivalent to concavity of its logarithm. 

We verify this equivalence explicitly for completeness. Let $\boldsymbol{x},\boldsymbol{y}\in\mathbb{R}_{++}^d$ be arbitrary, and define $a:=E_C(\boldsymbol{x})>0$ and $b:=E_C(\boldsymbol{y})>0$. By the degree-one homogeneity of $E_C$, the scaled vectors $\boldsymbol{x}/a$ and $\boldsymbol{y}/b$ belong to the upper level set
\begin{align}
\Omega:=\{\boldsymbol{z}\in\mathbb{R}_{++}^d \mid E_C(\boldsymbol{z})\ge 1\}.
\end{align}
If $\log E_C$ is concave, then $\Omega$ is a convex set. For any convex combination parameter $0\le\theta\le 1$, it follows that
\begin{equation}
\begin{aligned}
\frac{\theta\boldsymbol{x}+(1-\theta)\boldsymbol{y}}{\theta a+(1-\theta)b}
={}&\frac{\theta a}{\theta a+(1-\theta)b}\frac{\boldsymbol{x}}{a}\\
&+\frac{(1-\theta)b}{\theta a+(1-\theta)b}\frac{\boldsymbol{y}}{b}\in\Omega,
\end{aligned}
\end{equation}
which immediately implies the bound $E_C\!\left(\frac{\theta \boldsymbol{x}+(1-\theta)\boldsymbol{y}}{\theta a+(1-\theta)b}\right)\ge 1$. Applying the degree-one homogeneity of $E_C$, it yields 
\begin{equation}\label{app:e-c-concave}
\begin{aligned}
E_C(\theta\boldsymbol{x}+(1-\theta)\boldsymbol{y})
={}&\bigl(\theta a+(1-\theta)b\bigr)\\
&\times E_C\!\left(
\frac{\theta\boldsymbol{x}+(1-\theta)\boldsymbol{y}}
{\theta a+(1-\theta)b}\right)\\
\geq{}&\theta a+(1-\theta)b,
\end{aligned}
\end{equation}
which is the definition of concavity for $E_C$. For the remainder of this step, it is sufficient to prove that $\log E_C$ is concave on $\mathbb{R}_{++}^d$.

\begin{lemma}\label{app:log-concave}
    The function $\log E_C(\boldsymbol{x})$ defined in Eq.~(\ref{app:e-c-x}) is concave on the strictly positive orthant $\mathbb{R}_{++}^d$.
\end{lemma}
\begin{proof}
The proof starts by rearranging Eq.~(\ref{app:e-c-x}) to isolate the logarithmic terms. Taking the logarithm of both sides, it follows
\begin{equation}
\begin{aligned}
&(d^2-1)\log E_C(\boldsymbol{x})\\
&\quad=-\frac12\log(dd_2)+d\sum_{i=1}^d\log x_i
+\frac12\log T(\boldsymbol{x}),
\end{aligned}
\end{equation}
where we have used an auxiliary function $T(\boldsymbol{x}) = \Big(\sum_{i=1}^d x_i^{-1}\Big)^2 + K\sum_{i=1}^d x_i^{-2}$. The constant term $-\frac{1}{2}\log(dd_2)$ does not affect concavity, so it suffices to show that the function
\begin{align}\label{app:s76}
G(\boldsymbol{x})
:=
d\sum_{i=1}^d \log x_i+\frac{1}{2} \log T(\boldsymbol{x})
\end{align}
is concave on $\mathbb{R}_{++}^d$.

The concavity of $G$ can be shown if its second directional derivative is non-positive for all directions. Let $\boldsymbol{h}=(h_1,\ldots,h_d)\in\mathbb{R}^d$ be an arbitrary direction vector, and let $\partial_{\boldsymbol{h}}$ denote the directional derivative along $\boldsymbol{h}$, defined as $\partial_{\boldsymbol{h}} f(\boldsymbol{x}) := \left.\frac{\mathrm{d}}{\mathrm{d}t}f(\boldsymbol{x}+t\boldsymbol{h})\right|_{t=0}$. A straightforward calculation gives the second directional derivative of the first term of $G$:
\begin{align}
\partial_{\boldsymbol{h}}^2 \Big(d\sum_{i=1}^d \log x_i \Big)
= -d\sum_{i=1}^d \frac{h_i^2}{x_i^2}.
\end{align}

The first directional derivative of the auxiliary function $T(\boldsymbol{x})$ is given by
\begin{equation}
\begin{aligned}
\partial_{\boldsymbol{h}}T
&=-2\Bigl(\sum_i x_i^{-1}\Bigr)\Bigl(\sum_i x_i^{-2}h_i\Bigr)\\
&\quad-2K\sum_i x_i^{-3}h_i,
\end{aligned}
\end{equation}
and the second directional derivative is
\begin{equation}
\begin{aligned}
\partial_{\boldsymbol{h}}^2T={}&2\Bigl(\sum_i x_i^{-2}h_i\Bigr)^2 +4\Bigl(\sum_i x_i^{-1}\Bigr)\Bigl(\sum_i x_i^{-3}h_i^2\Bigr)\\
&+6K\sum_i x_i^{-4}h_i^2.
\end{aligned}
\end{equation}

To simplify the subsequent analysis, introduce the substitution $a_i:=h_i/x_i$, which rewrites the above identities in the more compact form
\begin{align}\label{app:s80}
\partial_{\boldsymbol{h}}^2 \Big(d\sum_{i=1}^d \log x_i \Big)=-d\sum_{i=1}^d a_i^2,
\end{align}
\begin{equation}
\begin{aligned}
\partial_{\boldsymbol{h}}T
&=-2\Bigl(\sum_i x_i^{-1}\Bigr)\Bigl(\sum_i x_i^{-1}a_i\Bigr)\\
&\quad-2K\sum_i x_i^{-2}a_i,
\end{aligned}
\end{equation}
and
\begin{equation}
\begin{aligned}
\partial_{\boldsymbol{h}}^2T={}&2\Bigl(\sum_i x_i^{-1}a_i\Bigr)^2
+4\Bigl(\sum_i x_i^{-1}\Bigr)\Bigl(\sum_i x_i^{-1}a_i^2\Bigr)\\
&+6K\sum_i x_i^{-2}a_i^2.
\end{aligned}
\end{equation}
We use these results to compute the second directional derivative of the second term of $G$, which gives
\begin{widetext}
\begin{equation}
\begin{aligned}
\partial_{\boldsymbol{h}}^2\!\left(\frac12\log T\right)
={}&\frac{\bigl(\sum_i x_i^{-1}a_i\bigr)^2
+2\bigl(\sum_i x_i^{-1}\bigr)\bigl(\sum_i x_i^{-1}a_i^2\bigr)}{T}
+\frac{3K\sum_i x_i^{-2}a_i^2}{T}\\
&-2\left(\frac{\bigl(\sum_i x_i^{-1}\bigr)\bigl(\sum_i x_i^{-1}a_i\bigr)
+K\sum_i x_i^{-2}a_i}{T}\right)^2.
\end{aligned}
\end{equation}

Applying the Cauchy--Schwarz inequality yields
\begin{align}
\Big(\sum_i x_i^{-1}a_i\Big)^2
\le
\Big(\sum_i x_i^{-1}\Big)\Big(\sum_i x_i^{-1}a_i^2\Big).
\end{align}
Substituting this bound into the previous expression gives

\begin{equation}
\begin{aligned}
\partial_{\boldsymbol{h}}^2\!\left(\frac12\log T\right)
\leq{}3\,\frac{\bigl(\sum_i x_i^{-1}\bigr)\bigl(\sum_i x_i^{-1}a_i^2\bigr)
+K\sum_i x_i^{-2}a_i^2}{T}-2\left(\frac{\bigl(\sum_i x_i^{-1}\bigr)\bigl(\sum_i x_i^{-1}a_i\bigr)
+K\sum_i x_i^{-2}a_i}{T}\right)^2.
\end{aligned}
\end{equation}
\end{widetext}

Now, define a probability distribution over the indices $i=1,2,\dots,d$ by setting $\mu_i:=\frac{1}{T}\Big( \big(\sum_j x_j^{-1}\big)x_i^{-1}+Kx_i^{-2} \Big)$. By construction, each $\mu_i\ge 0$ and $\sum_i\mu_i=1$. This rewrites the present bound as
\begin{align}\label{app:s86}
\partial_{\boldsymbol{h}}^2\!\left(\frac{1}{2}\log T\right)
\le
3\sum_i \mu_i a_i^2-2\Big(\sum_i \mu_i a_i\Big)^2.
\end{align}

Recognize the term $\sum_i \mu_i a_i^2-(\sum_i \mu_i a_i)^2$ as the variance of the values $\{a_i\}$ under the probability distribution $\{\mu_i\}$, which is non-negative by definition. For any real constant $c$, the identity holds
\begin{align}
\sum_i \mu_i(a_i-c)^2
=
\sum_i \mu_i a_i^2-2c\sum_i \mu_i a_i+c^2,
\end{align}
which is minimized when $c$ equals the weighted mean $\sum_i \mu_i a_i$. Choosing $c=\frac{1}{2}(\max_i a_i+\min_i a_i)$, we obtain the following bounds
\begin{equation}\label{app:s88}
\begin{aligned}
&\sum_i\mu_i a_i^2-\Bigl(\sum_i\mu_i a_i\Bigr)^2\\
&\quad=\sum_i\mu_i\Bigl(a_i-\sum_i\mu_i a_i\Bigr)^2\\
&\quad=\min_{c\in\mathbb R}\sum_i\mu_i(a_i-c)^2\\
&\quad\leq\frac14\bigl(\max_i a_i-\min_i a_i\bigr)^2
\leq\frac12\sum_i a_i^2.
\end{aligned}
\end{equation}
To clarify these bounds, let $\max_i a_i=M$ and $\min_i a_i=m$. The second-to-last inequality holds because every $x \in [m,M]$ satisfies $|\frac{M+m}{2}-x| \leq \frac{M-m}{2}$. The final inequality follows from the algebraic inequality $(M-m)^2 \leq M^2 + m^2 + 2|Mm| \leq 2(M^2 + m^2)$. 

Combining Eqs.~(\ref{app:s86}) and~(\ref{app:s88}) implies the upper bound
\begin{align}
\partial_{\boldsymbol{h}}^2\!\left(\frac{1}{2}\log T\right) \leq \sum_{i=1}^d a_i^2+ \sum_{i=1}^d \mu_i a_i^2 \leq 2\sum_{i=1}^d a_i^2.
\end{align}
Combining this result with Eqs.~(\ref{app:s76}) and~(\ref{app:s80}) yields the second directional derivative of $G$:
\begin{align}
\partial_{\boldsymbol{h}}^2 G(\boldsymbol{x}) \leq
-d\sum_{i=1}^d a_i^2+2\sum_{i=1}^d a_i^2 =
-(d-2)\sum_{i=1}^d a_i^2 \leq 0.
\end{align}
Since the direction vector $\boldsymbol{h}$ is arbitrary, this non-positive second derivative confirms that $G$ is concave on $\mathbb{R}_{++}^d$. It follows immediately that $\log E_C$ is concave on $\mathbb{R}_{++}^d$, which completes the proof of the lemma.

\end{proof}

\textbf{Step 2.} The function $E_C$ is concave on  $\mathbb{R}_+^d$.

Having established that $E_C$ is concave on  $\mathbb{R}_{++}^d$ via Eq.~(\ref{app:e-c-concave}), we now extend this concavity result to $\mathbb{R}_+^d$ using a standard continuity argument.

First, note that the extended function $E_C$ defined in Eq.~(\ref{app:e-c-x-73}) is continuous on all of $\mathbb{R}_+^d$. For arbitrary vectors $\boldsymbol{x},\boldsymbol{y}\in\mathbb{R}_+^d$,  construct regularized strictly positive approximations $\boldsymbol{x}^{(\varepsilon)}:=\boldsymbol{x}+\varepsilon \mathbf{1}$ and $\boldsymbol{y}^{(\varepsilon)}:=\boldsymbol{y}+\varepsilon \mathbf{1}$ for any $\varepsilon>0$, where $\mathbf{1}=(1,\ldots,1)$ denotes the all-ones vector. By construction, $\boldsymbol{x}^{(\varepsilon)},\boldsymbol{y}^{(\varepsilon)}\in\mathbb{R}_{++}^d$, so the concavity of $E_C$ on $\mathbb{R}_{++}^d$ gives the inequality
\begin{align}
E_C\big(\theta \boldsymbol{x}^{(\varepsilon)}+(1-\theta)\boldsymbol{y}^{(\varepsilon)}\big)
\ge
\theta E_C\big(\boldsymbol{x}^{(\varepsilon)}\big)+(1-\theta)E_C\big(\boldsymbol{y}^{(\varepsilon)}\big)
\end{align}
for any $0\le\theta\le1$. We take the limit as $\varepsilon\to 0^+$ and use the continuity of $E_C$ to obtain
\begin{align}
E_C\big(\theta \boldsymbol{x}+(1-\theta)\boldsymbol{y}\big)
\ge
\theta E_C(\boldsymbol{x})+(1-\theta)E_C(\boldsymbol{y}),
\end{align}
which confirms that $E_C$ is concave on all of $\mathbb{R}_+^d$. In particular, this result holds for Schmidt probability vectors $\boldsymbol{\lambda}$, which lie on the probability simplex.

Combined with the fact that $E_C$ vanishes on all product states, this concavity result establishes that $E_C$ is an entanglement monotone~\cite{Vidal2000}, which completes the proof of Theorem~\ref{app:thms2}.

\section{Genuine multipartite entanglement measure}\label{app:gme}

In this section, we introduce a genuine multipartite entanglement measure $E_{\mathrm{GME}}$.

For an $N$-partite pure state $\ket{\varphi} \in \mathcal{H}_1 \otimes \mathcal{H}_2 \otimes...\otimes \mathcal{H}_N$, define the generalized Bloch representation of $\ket{\varphi}$:
\begin{equation}\label{app:bloch}
T_{i_1,\ldots,i_N}
:=\operatorname{Tr}\!\left[
\ket{\varphi}\bra{\varphi}
\bigotimes_{k=1}^{N}
\frac{\Lambda_{i_k}^{(k)}}{\sqrt{2}}
\right],
\end{equation}
with $0\leq i_k\leq(\dim\mathcal H_k)^2-1$,
where $\Lambda_{i_k>0}^{(k)}$ are generators of $\mathbbm{SU}(n_k)$, $\Lambda_0^{(k)}:=\frac{\sqrt{2} \mathbbm{1}_{n_k}}{\sqrt{n_k}}$ with $n_k = {\rm dim} \mathcal{H}_k$. Let $V_{d}$ be the linear space of $d \times d$ Hermitian matrices. Then $\{ \frac{1}{\sqrt{2}}\Lambda_0^{(k)}, \frac{1}{\sqrt{2}}\Lambda_1^{(k)},...,\frac{1}{\sqrt{2}}\Lambda_{{n_k}^2-1}^{(k)} \}$ is an orthonormal basis of $V_{n_k}$, where the inner product is defined as $\langle A,B \rangle := {\rm Tr}(AB)$. Moreover, from the definition, it is easy to verify $V_{p} \otimes V_{q} = V_{pq}$. So, $V_{pq}$ has two orthonormal bases:
\begin{equation}
\begin{gathered}
\left\{\frac{\Lambda_i^{(1)}}{\sqrt2}\otimes
\frac{\Lambda_j^{(2)}}{\sqrt2}
\,\middle|\,\substack{0\leq i\leq p^2-1\\0\leq j\leq q^2-1}\right\}
\quad\text{and}\\[3pt]
\left\{\frac{\Lambda_v}{\sqrt2}\,\middle|\,
0\leq v\leq p^2q^2-1\right\},
\end{gathered}
\end{equation}
where $\Lambda_i^{(1)}$, $\Lambda_j^{(2)}$ and $\Lambda_v$ are the generators of $\mathbbm{SU}(p)$, $\mathbbm{SU}(q)$ and $\mathbbm{SU}(pq)$, respectively; $\Lambda_0^{(1)}$, $\Lambda_0^{(2)}$ and $\Lambda_0$ are $\sqrt{2} \mathbbm{1}_{p}/\sqrt{p}$, $\sqrt{2} \mathbbm{1}_{q}/\sqrt{q}$, and $\sqrt{2} \mathbbm{1}_{pq}/\sqrt{pq}$, respectively. Thus, for an $N$-partite pure state $\ket{\varphi}$ and a given bipartition
$I|J$ of all parties, where $I=\{i_1,\dots,i_p\}$ and $J=\{j_1,\dots,j_q\}$,
let $D_I=\prod_{k\in I}n_k$ and $D_J=\prod_{k\in J}n_k$. Reshape the tensor in Eq.~(\ref{app:bloch}) and remove the all-zero row index on $I$ and the all-zero column index on $J$, corresponding to the grouped identity operators. The remaining product operators form orthonormal bases of the traceless Hermitian operator spaces of dimensions $D_I^2-1$ and $D_J^2-1$. Denote the resulting $(D_I^2-1)\times(D_J^2-1)$ matrix by $T_{I|J}$. This matrix and the bipartite correlation matrix in Eq.~(\ref{app:no-coefficient-c}) differ only by orthogonal changes of basis. More precisely,
\begin{align}
T_{I|J}(\ket{\varphi}) = O_I\, C(\ket{\varphi})\, O_J,
\end{align}
Here $T_{I|J}$ uses the product-operator bases with the grouped identity elements excluded, while $C$ uses the Gell-Mann bases of the two groups in Eq.~(\ref{app:no-coefficient-c}). The real orthogonal matrices $O_I$ and $O_J$ describe the basis changes in the corresponding traceless Hermitian operator spaces. From Appendix~\ref{app:unequal-dim}, the geometric mean of the singular values of $T_{I|J}$ remains a bipartite entanglement measure. This means $E=D^{1/(d^2-1)}$ is independent of the choice of orthonormal basis. 

Now, we establish multipartite entanglement measure and genuine multipartite entanglement measure that are entirely based on measurement values:
\begin{align}
    E(\ket{\varphi}) &:= \sum_{I_1} E_{I_1|I_2}(\ket{\varphi}) \ , \\
    E_{{\rm GME}}(\ket{\varphi}) &:= \min_{I_1|I_2} E_{I_1|I_2}(\ket{\varphi}) \ ,
    \label{app:egme}
\end{align}
where the sum and min run over all bipartite partitions $I_1|I_2$, and  $E_{I_1|I_2}(\ket{\varphi})$ is the geometric mean of the singular values of $T_{I_1|I_2}(\ket{\varphi})$. In this case, it is sufficient to use only a single set of measurements (\ref{app:bloch}). Finally, we extend these quantities to mixed states by the convex-roof construction~\cite{Horodecki2009}; the resulting quantities are multipartite entanglement measures.

\section{Proof of the GME lower bound}\label{app:gme-bound}

We prove a lower bound on the genuine multipartite entanglement
measure $E_{\mathrm{GME}}$ in terms of the Mermin correlator,
valid for any choice of local measurement basis.

Appendix~\ref{app:gme} uses the unnormalized convention. For $N$-qubit systems, the main text and the following appendices use $E_{\mathrm{GME}}^{\mathrm{norm}}=2E_{\mathrm{GME}}$, denoted simply by $E_{\mathrm{GME}}$; the bipartite quantities $E_{A|B}$ retain their unnormalized values.

Consider a three-qubit state $\rho$. For each party $m=1,2,3$ fix two traceless Hermitian observables $X_m,Y_m$ satisfying $\mathrm{Tr}(X_m^2)=\mathrm{Tr}(Y_m^2)=2$ and $\mathrm{Tr}(X_m Y_m)=0$ (i.e.\ orthonormal with respect to
$\langle A,B\rangle=\tfrac12\mathrm{Tr}(AB)$). The three-qubit Mermin operator is defined by
\begin{equation}\label{app:eq-mermindefsm}
\begin{aligned}
M_3 := {}& X_1\otimes X_2\otimes X_3
          -X_1\otimes Y_2\otimes Y_3 \\
         &{}-Y_1\otimes X_2\otimes Y_3
          -Y_1\otimes Y_2\otimes X_3.
\end{aligned}
\end{equation}
Two facts will be used:
\begin{enumerate}
\item[\textbf{(F1)}]
  For orthogonal local settings, every biseparable state $\tau$ satisfies
  $|\langle M_3\rangle_\tau|\le 2$~\cite{OrthogonalMermin}.
\item[\textbf{(F2)}] In general, $\|M_3\|_\infty\le 4$ (spectral norm).
\end{enumerate}

\begin{lemma}\label{app:lemma-s9}
For any three-qubit state $\rho$ and any orthogonal local observables
$\{X_m,Y_m\}_{m=1}^3$,
\begin{align}\label{app:eq-mainboundsm}
  E_{\mathrm{GME}}(\rho)
  \;\geq\;
  \frac{1}{4}\bigl(|\langle M_3\rangle_\rho|-2\bigr).
\end{align}
\end{lemma}

\begin{proof}
The argument proceeds in four steps. 

\textbf{Step~1.}
Let $\ket{\psi}$ be a three-qubit pure state and fix a bipartition $A|B$ with $A$ a single qubit and $B$ the remaining two qubits ($\dim\mathcal{H}_A=2$, $\dim\mathcal{H}_B=4$). Because $\dim\mathcal{H}_A=2$, the Schmidt rank across $A|B$ is at most~$2$, so  
\begin{equation}
\ket{\psi}=\cos\theta\,\ket{\phi_0}_{\!A}\ket{\varphi_0}_{\!B}
+\sin\theta\,\ket{\phi_1}_{\!A}\ket{\varphi_1}_{\!B},
\end{equation}
with $\theta\in[0,\pi/2]$ and $\braket{\phi_i|\phi_j}=\braket{\varphi_i|\varphi_j}=\delta_{ij}$. Define the biseparable comparison state
as $\sigma_{A|B}
  := \cos^2\!\theta\;\ket{\phi_0\varphi_0}\!\bra{\phi_0\varphi_0}
    +\sin^2\!\theta\;\ket{\phi_1\varphi_1}\!\bra{\phi_1\varphi_1}$. Being a mixture of product states across $A|B$, $\sigma_{A|B}$ is biseparable, which means that fact~\textbf{(F1)} gives $|\langle M_3\rangle_{\sigma_{A|B}}|\le 2$.

Denote $\rho=\ket{\psi}\bra{\psi}$. Note the difference $\rho-\sigma_{A|B}
 =\cos\theta\sin\theta
  \bigl(\ket{\phi_0\varphi_0}\!\bra{\phi_1\varphi_1}
       +\ket{\phi_1\varphi_1}\!\bra{\phi_0\varphi_0}\bigr)$
is a rank-$2$ Hermitian operator whose nonzero eigenvalues are
$\pm\cos\theta\sin\theta$. Its trace norm is then given by 
$\|\rho-\sigma_{A|B}\|_1=2\cos\theta\sin\theta=\sin 2\theta$.

Applying the triangle inequality and H\"older's inequality
$|\mathrm{Tr}(AB)|\le\|A\|_\infty\|B\|_1$~\cite{von-Neumann-trace-inequality},
together with fact~\textbf{(F2)}, yields
\begin{equation}\label{app:m3in}
\begin{aligned}
|\langle M_3\rangle_\rho|
&\leq|\langle M_3\rangle_{\sigma_{A|B}}|
+\|M_3\|_\infty\|\rho-\sigma_{A|B}\|_1\\
&\leq2+4\sin2\theta.
\end{aligned}
\end{equation}
The bipartite concurrence across $A|B$ for this $2\!\otimes\!4$
pure state is given by 
$\mathcal{C}_{A|B}(\ket{\psi})
 =\sqrt{2(1-\mathrm{Tr}\rho_A^2)}
 =2\cos\theta\sin\theta
 =\sin 2\theta$,
so, Eq.\eqref{app:m3in} gives
\begin{align}\label{app:s90}
  \mathcal{C}_{A|B}(\ket{\psi})
  \;\geq\; \tfrac{1}{4}\bigl(|\langle M_3\rangle_\rho|-2\bigr).
\end{align}

\textbf{Step~2.} Since both $E_{A|B}$ and $\mathcal{C}_{A|B}$ are invariant under local unitaries, assume the Schmidt form $\ket{\psi}=\cos\theta\,\ket{0}\ket{00}+\sin\theta\,\ket{1}\ket{11}$
with $\theta\in[0,\pi/2]$. The $2\!\otimes\!4$ correlation matrix $T=(T_{i,jk})$ with
$T_{i,jk}=\frac{1}{2\sqrt{2}}\,\mathrm{Tr} \bigl(\ket{\psi}\!\bra{\psi}\;\sigma_i\otimes\sigma_{jk}\bigr)$
(where $\sigma_{jk}=\sigma_j \otimes \sigma_k$, $\sigma_0 = \mathbbm{1}$, $1\le i\le 3$, $0\le j,k\le 3$, $(j,k)\ne(0,0)$) has singular values
\begin{align}
  \underbrace{\tfrac{1}{4}\sqrt{5+\cos 4\theta}}_{\displaystyle s_1},\quad
  \underbrace{\cos\theta\sin\theta}_{\displaystyle s_2},\quad
  \underbrace{\cos\theta\sin\theta}_{\displaystyle s_3}\,,
\end{align}
this gives
\[
\begin{aligned}
E_{A|B}(\ket{\psi})&=(s_1\,s_2\,s_3)^{1/3}\\
&=\bigl(\tfrac14\sqrt{5+\cos 4\theta}\;\cos^2\!\theta\sin^2\!\theta\bigr)^{1/3}.
\end{aligned}
\]
Writing $x:=\cos\theta\sin\theta\in[0,\tfrac12]$ and using
$\cos 4\theta=1-8x^2$, it depends on the inequality $\tfrac14\sqrt{6-8x^2}\ge x$ (equivalently $6-8x^2\ge 16x^2$, i.e., $x^2\le\tfrac14$), which holds for all $x\in[0,\tfrac12]$. Therefore, it follows 
\begin{equation}\label{app:eq-eab-vs-c}
\begin{aligned}
E_{A|B}(\ket{\psi})
&=(s_1 x^2)^{1/3}\\
&\geq(x\cdot x^2)^{1/3}=x\\
&=\cos\theta\sin\theta
=\tfrac12\mathcal C_{A|B}(\ket{\psi}).
\end{aligned}
\end{equation}

\textbf{Step~3.} Since the bipartition $A|B$ in Step~1 was arbitrary and the normalized GME measure is
$E_{\mathrm{GME}}(\ket{\psi})=2\min_{A|B}E_{A|B}(\ket{\psi})$, combining \eqref{app:s90} and \eqref{app:eq-eab-vs-c} gives that 
\begin{equation}\label{app:eq-pure-gme-mermin}
\begin{aligned}
E_{\mathrm{GME}}(\ket{\psi})
&=2\min_{A|B}E_{A|B}(\ket{\psi})\\
&\geq\min_{A|B}\mathcal C_{A|B}(\ket{\psi})\\
&\geq\tfrac14\bigl(|\langle M_3\rangle_\rho|-2\bigr).
\end{aligned}
\end{equation}

\textbf{Step~4.} Let $\{p_i,\ket{\psi_i}\}$ be an optimal decomposition realizing the convex roof $E_{\mathrm{GME}}(\rho)=\sum_i p_i\,E_{\mathrm{GME}}(\ket{\psi_i})$. Applying Eq.\eqref{app:eq-pure-gme-mermin} to each term and using the convexity of the absolute value together with the linearity of expectation values ($\sum_i p_i\langle M_3\rangle_{\psi_i}=\langle M_3\rangle_\rho$), we obtain that 
\begin{equation}
\begin{aligned}
E_{\mathrm{GME}}(\rho)
&\geq\sum_i p_i\,\tfrac14\bigl(|\langle M_3\rangle_{\psi_i}|-2\bigr)\\
&\geq\tfrac14\Bigl(\Bigl|\sum_i p_i\langle M_3\rangle_{\psi_i}\Bigr|-2\Bigr)\\
&=\tfrac14\bigl(|\langle M_3\rangle_\rho|-2\bigr).
\end{aligned}
\end{equation}
Since $E_{\mathrm{GME}}\ge 0$, the bound \eqref{app:eq-mainboundsm} follows.

\end{proof}

\textbf{Recovering Eq.~\eqref{eq:GME-bound}.}
Choosing Pauli measurements
$X_m=\sigma_1$, $Y_m=\sigma_2$ for each $m=1,2,3$
(which satisfy the orthogonality conditions), Lemma~\ref{app:lemma-s9}
reduces to inequality~\eqref{eq:GME-bound} in the main text.

\textbf{Basis-independent formulation.} Optimizing over all orthogonal local settings defines the
local-unitary invariant $K:=\max_{\{X_m,Y_m\}}|\langle M_3\rangle_\rho|$. Equation~\eqref{app:eq-mainboundsm} then implies the basis-independent bound $E_{\mathrm{GME}}(\rho)\ge\tfrac{1}{4}(K-2)$. For \emph{arbitrary} $\pm1$-outcome observables $X_m,Y_m$ (not necessarily orthogonal), the biseparable Mermin bound relaxes from $2$ to $2\sqrt{2}$~\cite{OrthogonalMermin}, yielding the setting-independent estimate $E_{\mathrm{GME}}(\rho) \ge\tfrac{1}{4}\bigl(|\langle M_3\rangle_\rho|-2\sqrt{2}\bigr)$. 

\section{Estimating the multipartite entanglement measure of noisy GHZ states}\label{app:ghz}

This section demonstrates that our method can approximate the genuine multipartite concurrence (GME-concurrence) \cite{Ma2011} of $N$-qubit GHZ states with white noise. 

\begin{figure*}[!tp]
\begin{minipage}[t]{0.48\textwidth}
\centering
\includegraphics[width=\linewidth]{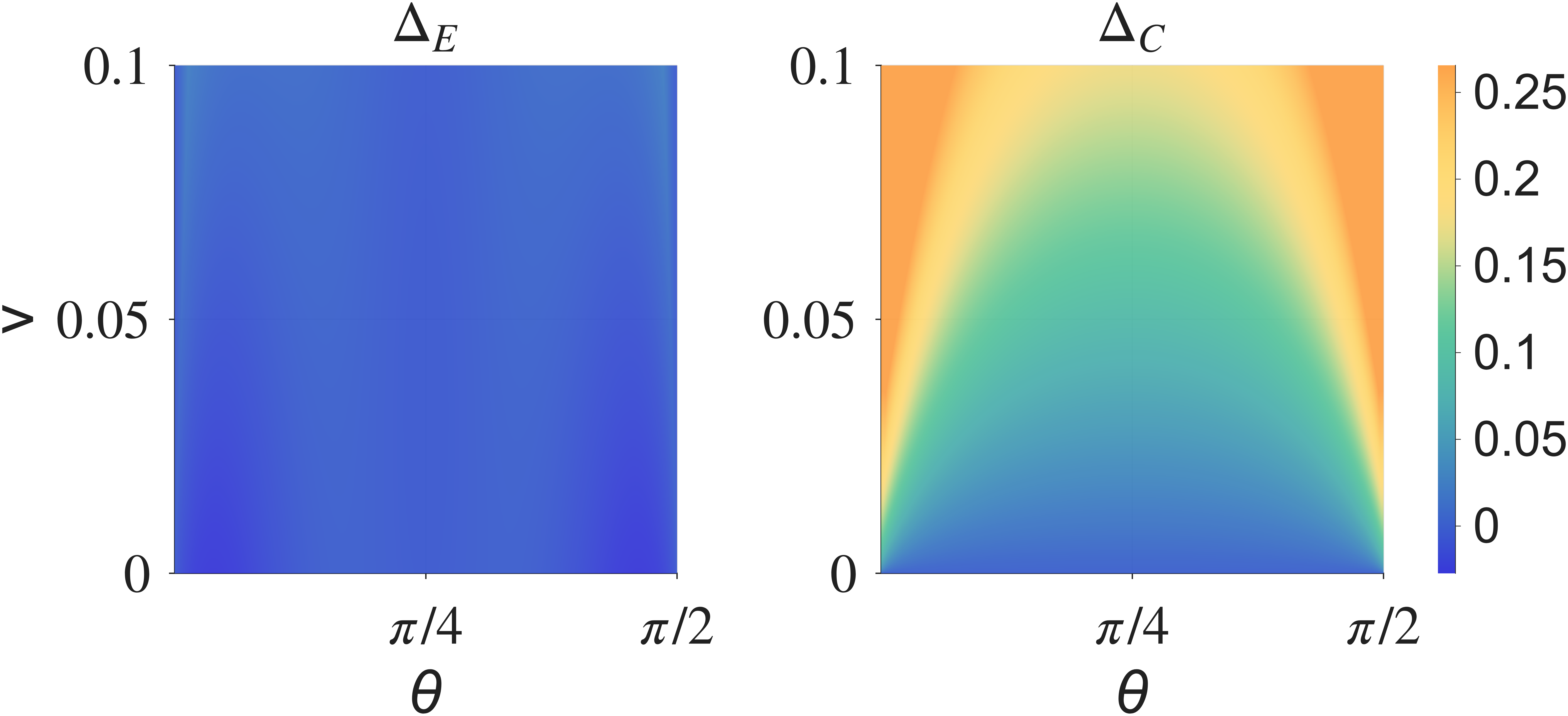}
\caption{The deviation in estimating GME-concurrence. $\Delta_C = \min \big\{ \sqrt{2(1-{\rm Tr}\rho_{A}^2)},\allowbreak \sqrt{2(1-{\rm Tr}\rho_{AB}^2)} \big\}\allowbreak - C_{\rm GM}(\rho_v)$ and $\Delta_{E} =  L^{1.8}(\rho_v) - C_{\rm GM}(\rho_v)$.}
\label{app:ghz3error}
\end{minipage}\hfill
\begin{minipage}[t]{0.48\textwidth}
\centering
\includegraphics[width=\linewidth]{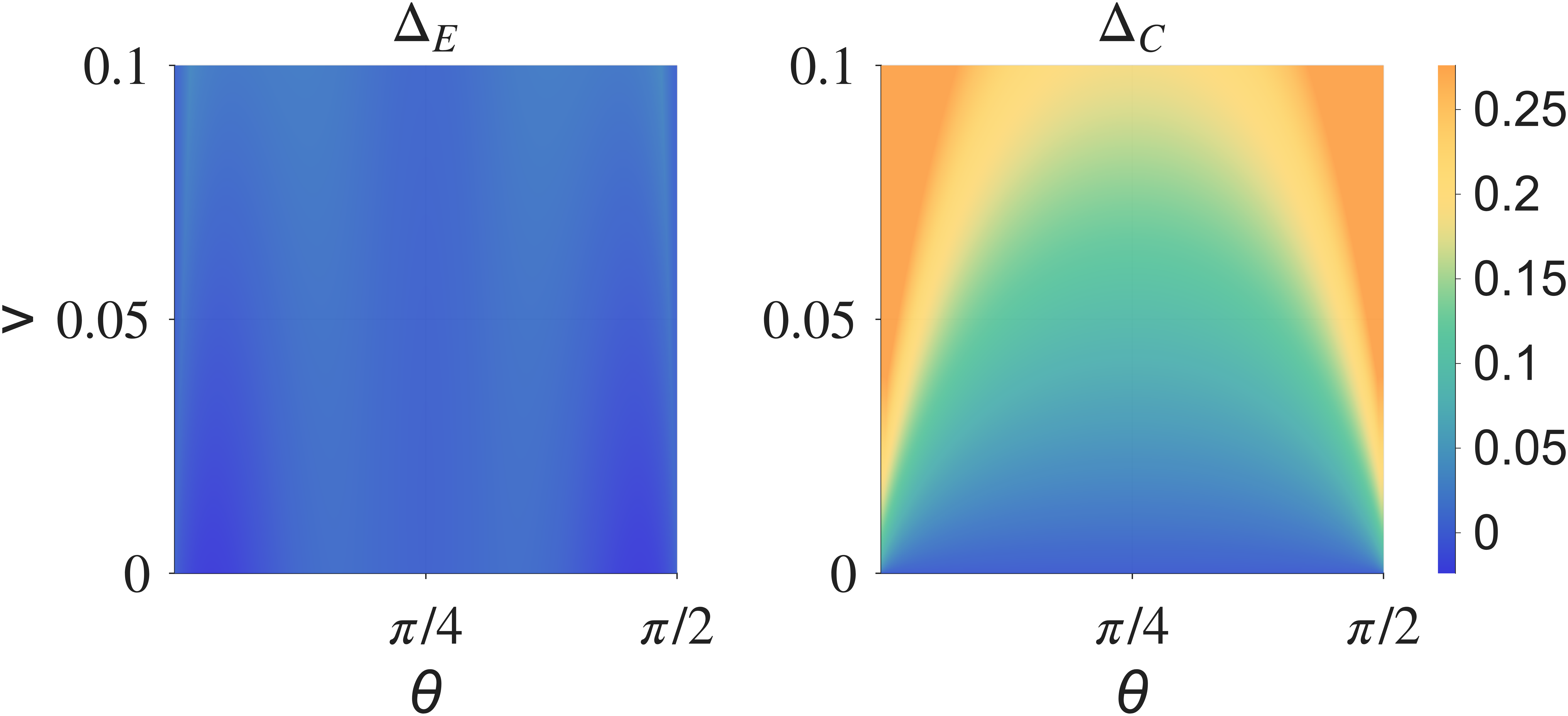}
\caption{The deviation in estimating GME-concurrence. $\Delta_C = \min \big\{ \sqrt{2(1-{\rm Tr}\rho_{A}^2)},\allowbreak \sqrt{2(1-{\rm Tr}\rho_{AB}^2)},\allowbreak \sqrt{2(1-{\rm Tr}\rho_{ABC}^2)} \big\}\allowbreak - C_{\rm GM}(\rho_{v,4})$ and $\Delta_{E} = L^{1.9}(\rho_{v,4}) - C_{\rm GM}(\rho_{v,4})$.}
\label{app:ghz4error}
\end{minipage}
\end{figure*}

First, consider a three-qubit generalized GHZ state $\ket{\Psi(\theta)}_{ABC}=\cos{\theta}\ket{000}+ \sin{\theta}\ket{111}$ with $\theta \in (0,\pi/2)$, its white-noise mixture is
\begin{align}
    \rho_v = (1-v)\ket{\Psi(\theta)}\bra{\Psi(\theta)}+\frac{v}{8} \mathbbm{1}_8 ,
\end{align}
where $v$ is the noise strength, and $\mathbbm{1}_8$ denotes the rank $8$ identity matrix. From photonic experiments \cite{GHZsource1,GHZsource2}, the noise is restricted to $v\in (0,0.1)$. In this case, we estimate GME-concurrence by using the correlation coefficients (\ref{app:bloch}). For $N$-qubit systems, we will throughout multiply by a constant factor $2$ for normalization. For the bipartition $1|2\cdots N$, define the correlation matrix $C$ associated with the $2 \times 2^{N-1}$-dimensional quantum state. Twice the geometric mean of the singular values of $C$ is denoted by $L$. The explicit expression of $L(\rho_v)$ is given in Eq.~(\ref{app:egmeghz}) below. $L(\rho_v)$ can be directly evaluated from measurement data, which provides an approximation for GME-concurrence as
\begin{align}    
\max_{\theta\in(0,\pi/2),v\in(0,0.1)}|C_{\rm GM}(\rho_v) - L^{1.8}(\rho_v) | \leq 0.048 ,
\end{align}
where $C_{\rm GM}(\rho_v)$, the formula for GME-concurrence, is given in Ref.~\cite{GMECon}. As illustrated in Fig.\ref{app:ghz3error}, the direct measurement of concurrence deviates significantly from the GME-concurrence, whereas our method maintains remarkable stability, with a maximum deviation of 0.048. 

In general, consider $N$-qubit noisy generalized GHZ states 
\begin{align}
    \rho_{v,N} = (1-v)\ket{\Psi_N(\theta)}\bra{\Psi_N(\theta)}+\frac{v}{2^N} \mathbbm{1}_{2^N} ,
\end{align}
where $\ket{\Psi_N(\theta)}= \cos\theta\ket{00...0}+\sin\theta\ket{11...1}$ is the generalized GHZ pure state. For $N=4$, it has
\begin{align}
    \max_{\theta\in(0,\pi/2),v\in(0,0.1)}|C_{\rm GM}(\rho_{v,4}) - L^{1.9}(\rho_{v,4}) | \leq 0.051,
\end{align}
as illustrated in Fig.~\ref{app:ghz4error}. Our method remains a better estimator for the GME-concurrence compared to direct measurement of concurrence. 

For all $N \geq 5$, it yields 
\begin{align}\label{app:n-error}
\max_{\theta\in(0,\pi/2),v\in(0,0.1)}
|C_{\rm GM}(\rho_{v,N}) - L^{2}(\rho_{v,N}) | \leq 0.058 . 
\end{align}
Thus, $L$ can be used to estimate the GME-concurrence of $N$-qubit noisy GHZ states. This can be proved as follows.  From Lemma \ref{app:lemma-5}, a straightforward calculation yields
\begin{equation}\label{app:egmeghz}
\begin{aligned}
L(\rho_{v,N})
&=\frac{2(1-v)}{2^{N/6}}
(\cos\theta\sin\theta)^{2/3}\\
&\quad\quad\times
\Bigl[(2^{N-1}-2)
(\cos^4\theta+\sin^4\theta)+1\Bigr]^{1/6},
\end{aligned}
\end{equation}
and the GME-concurrence of $\rho_{v,N}$ is given by \cite{GMECon}
\begin{equation}
C_{\mathrm{GM}}(\rho_{v,N})
=\max\Bigl\{0,\,(1-v)\sin2\theta
-\bigl(1-2^{1-N}\bigr)v\Bigr\}.
\end{equation}
Next, we show that increasing $N$ has a negligible impact on $L^2(\rho_{v,N})$ and $C_{\rm GM}(\rho_{v,N})$, implying that the influence of increasing $N$ on the deviation is also negligible. For fixed $v$ and $\theta$, we abbreviate
$L_N:=L(\rho_{v,N})$,
$C_N:=C_{\mathrm{GM}}(\rho_{v,N})$, and
$q_\theta:=\cos^4\theta+\sin^4\theta$. In fact, we have 
\begin{equation}\label{app:ratio-L}
\begin{aligned}
\frac{L_{N+1}^2}{L_N^2}
&=\left[
\frac{(2^N-2)q_\theta+1}
{2\bigl[(2^{N-1}-2)q_\theta+1\bigr]}
\right]^{1/3}\\
&\leq\left(\frac{2^N-2}{2(2^{N-1}-2)}\right)^{1/3}\\
&<1+\frac{1}{2^{N-1}-2},
\end{aligned}
\end{equation}
where the first inequality is from the inequality of $\frac{a+c}{b+c}\leq \frac{a}{b}$ for $a\geq b$, $a,b,c>0$, and the second is from the inequality of $(1+x)^{1/3}< 1+x$ for $x>0$. Since $L(\rho_{v,N}) \leq 1$, we obtain
\begin{equation}\label{app:s89}
\begin{aligned}
|L^2(\rho_{v,N+1})-L^2(\rho_{v,N})|&=L^2(\rho_{v,N+1})-L^2(\rho_{v,N})\\
&<\frac{1}{2^{N-1}-2}.
\end{aligned}
\end{equation}
Similarly, let $G(N)= 2(1-v)\cos\theta \sin\theta - \frac{2^{N-1}-1}{2^{N-1}} v $. For $0 \leq v \leq 0.1$, one has
\begin{equation}
\begin{aligned}
G(N)-G(N+1)
&\leq0.1\bigl(2^{1-N}-2^{-N}\bigr)\\
&=\frac{0.1}{2^N}.
\end{aligned}
\end{equation}
Since $C_{\rm GM}(\rho_{v,N})$ is monotonically decreasing with respect to $N$, it follows
\begin{equation}\label{app:diff-C}
\begin{aligned}
|C_{N+1}-C_N|
&=C_N-C_{N+1}\\
&\leq G(N)-G(N+1)\\
&\leq\frac{0.1}{2^N}.
\end{aligned}
\end{equation}
Combining Eqs.~\eqref{app:s89} and~\eqref{app:diff-C} for $N \geq 5$, we obtain
\begin{equation}
\begin{aligned}
|\Delta_{N+1}-\Delta_N|
&\leq |L_{N+1}^2-L_N^2|
      +|C_{N+1}-C_N|\\
&<\frac{1}{2^{N-1}-2}+\frac{0.1}{2^N}\\
&<\frac{4.1}{2^N},
\end{aligned}
\end{equation}
where $\Delta_N:=|C_N-L_N^2|$. This means
\begin{align}
    | \Delta_{N} - \Delta_{12} | < \sum_{n=12}^N \frac{4.1}{2^n} 
    < \sum_{n=12}^\infty \frac{4.1}{2^n} \approx 0.002 . 
\end{align}
We have numerically verified that Eq.~(\ref{app:n-error}) holds for all $5 \leq N\leq 12$, and $\Delta_{12} < 0.0544$. This establishes Eq.~(\ref{app:n-error})  for all $N \geq 5$.

\section{Connection to uncertainty relationships}\label{app:uncertainty}

This section restricts the discussion to pure states and proves Eqs.~\eqref{eqn8} and~\eqref{eqn9} in the main text. First, generalize the definition of $\Delta V^2$ to general $d \otimes d$-dimensional states,
\begin{align}
\Delta V^2 = \sum_{i=1}^{d^2-1}\Bigl[( \Delta (\Lambda_i \otimes \mathbbm{1}) )^2 + (\Delta (\mathbbm{1} \otimes \Lambda_i) )^2\Bigr],
\end{align}
where $\Lambda_i$ are the standard generators of $\mathbbm{SU}(d)$ and $(\Delta O)^2 = {\rm Tr}(\rho O^2) - ({\rm Tr}\rho O)^2$. Since for bipartite pure states $\ket{\psi}$ on Hilbert space $\mathcal{H}_A\otimes \mathcal{H}_B$, it follows ${\rm Tr}(\rho_A^2) = {\rm Tr}(\rho_B^2)$ and  $\sum_{i=1}^{d^2-1} ( \Delta (\Lambda_i \otimes \mathbbm{1}) )^2  = \sum_{i=1}^{d^2-1} (\Delta (\mathbbm{1} \otimes \Lambda_i) )^2$ for reduced density matrices $\rho_A$ and $\rho_B$. This implies that $\frac{1}{2} \Delta V^2 = \sum_{i=1}^{d^2-1} ( \Delta (\Lambda_i \otimes \mathbbm{1}) )^2 $. So, the total variance is given by
\begin{align}
    \frac{1}{2} \Delta V^2 &= \sum_{i=1}^{d^2-1}\Bigl[\bra{\psi} \Lambda_i^2 \otimes \mathbbm{1} \ket{\psi} - { \bra{\psi} \Lambda_i \otimes \mathbbm{1} \ket{\psi} }^2\Bigr] 
\\
\label{app:c3}
&= M_{\mathcal{H}} - \sum_{i=1}^{d^2-1} { \bra{\psi} \Lambda_i \otimes \mathbbm{1} \ket{\psi} }^2  ,
\end{align}
from Ref.\cite{Klyachko2007}, where $M_{\mathcal{H}} = 2(d^2 -1)/d$ is a constant associated with the Casimir operator of Lie algebra $\mathfrak{su}(d)$, and $\sum_i \Lambda_i^2 \otimes \mathbbm{1} = M_{\mathcal{H}} \mathbbm{1}$.

\begin{lemma}\label{app:lemma-8}
For any $d \otimes d$-dimensional pure state $\ket{\psi}$ on Hilbert space $\mathcal{H}_A\otimes\mathcal{H}_B$, $\Delta V^2(\psi)=4(d-1)+8S_2(\rho_A)$, where $S_2(\rho_A)=\sum_{i<j}\lambda_i\lambda_j$, and $\lambda_i$ and $\lambda_j$ are eigenvalues of $\rho_A$.
\end{lemma}

\begin{proof}
From Eq.~(7) of Ref.~\cite{Klyachko2007}, we have
\begin{align}
\frac12\Delta V^2(\psi)
=2\bigl(d-\operatorname{Tr}(\rho_A^2)\bigr)
=2\Bigl(d-\sum_i\lambda_i^2\Bigr).
\end{align}
Using $\sum_i\lambda_i=1$, we obtain
$\sum_i\lambda_i^2=(\sum_i\lambda_i)^2-2\sum_{i<j}\lambda_i\lambda_j
=1-2S_2(\rho_A)$. This implies that
\begin{align}
\frac12\Delta V^2(\psi)
=2\bigl(d-\operatorname{Tr}(\rho_A^2)\bigr)
=2(d-1)+4S_2(\rho_A).
\end{align}
This completes the proof.
\end{proof}

From Lemma~\ref{app:lemma-3} in Appendix~\ref{app:equal-dim}, it follows that $D=4\det\rho_A=4S_2(\rho_A)$. Setting $d=2$ gives $\Delta V^2(\psi)=4+8S_2(\rho_A)=4+2D(\ket{\psi})$. This proves Eq.~\eqref{eqn8} in the main text, namely,
\begin{equation}\label{app:89}
\Delta V^2=4+2D(\ket{\psi}).
\end{equation}

Note that any two-qubit state can be represented by
\begin{equation}
\begin{aligned}
\rho=\frac14\Bigl(&\mathbbm{1}
+\sum\nolimits_{i=1}^3
r_i\sigma_i\otimes\mathbbm{1}\\
&+\sum\nolimits_{j=1}^3
s_j\mathbbm{1}\otimes\sigma_j
+\sum\nolimits_{i,j=1}^3
t_{ij}\sigma_i\otimes\sigma_j\Bigr),
\end{aligned}
\end{equation}
where $r_i=\operatorname{Tr}(\rho\sigma_i\otimes\mathbbm{1})$,
$s_j=\operatorname{Tr}(\rho\mathbbm{1}\otimes\sigma_j)$, and
$t_{ij}=\operatorname{Tr}(\rho\sigma_i\otimes\sigma_j)$. Then
\begin{equation}
\operatorname{Tr}(\rho^2)
=\frac14\bigl(
1+|\boldsymbol r|^2
+|\boldsymbol s|^2
+|\boldsymbol t|^2
\bigr),
\end{equation}
which, for the pure state $\rho=\ket{\psi}\bra{\psi}$, implies
\begin{equation}
\sum_{i=1}^3r_i^2
+\sum_{j=1}^3s_j^2
+\sum_{i,j=1}^3t_{ij}^2=3.
\end{equation}
Since $\Delta C^2=9-|\boldsymbol t|^2$, the preceding identity gives
$\Delta V^2+\Delta C^2
=15-(|\boldsymbol r|^2+|\boldsymbol s|^2+|\boldsymbol t|^2)=12$.
Together with Eq.~\eqref{app:89}, this proves Eq.~\eqref{eqn9} in the main text as
\begin{equation}
\Delta C^2=8-2D(\ket{\psi}).
\end{equation}

\section{Experimental materials}\label{app:experimental}

This section summarizes the experimental data for the nine states studied in Fig.~\ref{result}. The density matrices reconstructed from 100 sets of coincidence measurements are shown in Fig.~\ref{app:tomo}(a)--(i), with all fidelities exceeding 0.98 (Table~\ref{app:fidelity}), and the corresponding correlation matrices $C(\ket{\psi})$ are used to evaluate the entanglement measure. For the one-sided CHSH tests, $\vartheta$ is scanned in $6^\circ$ steps, and all nine datasets are listed in Table~\ref{app:chsh9-perturbed-errors}, with three representative cases shown in Fig.~\ref{result} and the remaining six in Fig.~\ref{app:chsh6}.

\onecolumngrid
\noindent\begin{minipage}{\textwidth}
\vspace*{30pt}
\makeatletter
\def\@captype{table}
\makeatother
\setlength{\abovecaptionskip}{4pt}
\setlength{\belowcaptionskip}{4pt}
\begingroup
\centering
\caption{Fidelity of the experimental states with respect to their target states $|\psi(\theta)\rangle$. The parameter $\theta$ takes values from the set $\{0^\circ,15^\circ,22.5^\circ,30^\circ,45^\circ,60^\circ,75^\circ,80^\circ,90^\circ\}$. Fidelity is defined as $F(\rho_1,\rho_2)=\left(\operatorname{Tr}\sqrt{\sqrt{\rho_1}\rho_2\sqrt{\rho_1}}\right)^2$.}
\label{app:fidelity}
\small
\setlength{\tabcolsep}{10pt}
\begin{tabular*}{\textwidth}{@{\extracolsep{\fill}}l|*{9}{c}@{}}
\toprule\toprule
$\theta$
& $0^\circ$ & $15^\circ$ & $22.5^\circ$
& $30^\circ$ & $45^\circ$ & $60^\circ$
& $75^\circ$ & $80^\circ$ & $90^\circ$ \\
\midrule
Fidelity
& 0.9980 & 0.9851 & 0.9858
& 0.9894 & 0.9930 & 0.9865
& 0.9883 & 0.9872 & 0.9944 \\
\bottomrule\bottomrule
\end{tabular*}
\par
\endgroup
\par\vspace{14pt}
\makeatletter
\def\@captype{figure}
\makeatother
\centering
\includegraphics[width=\textwidth]{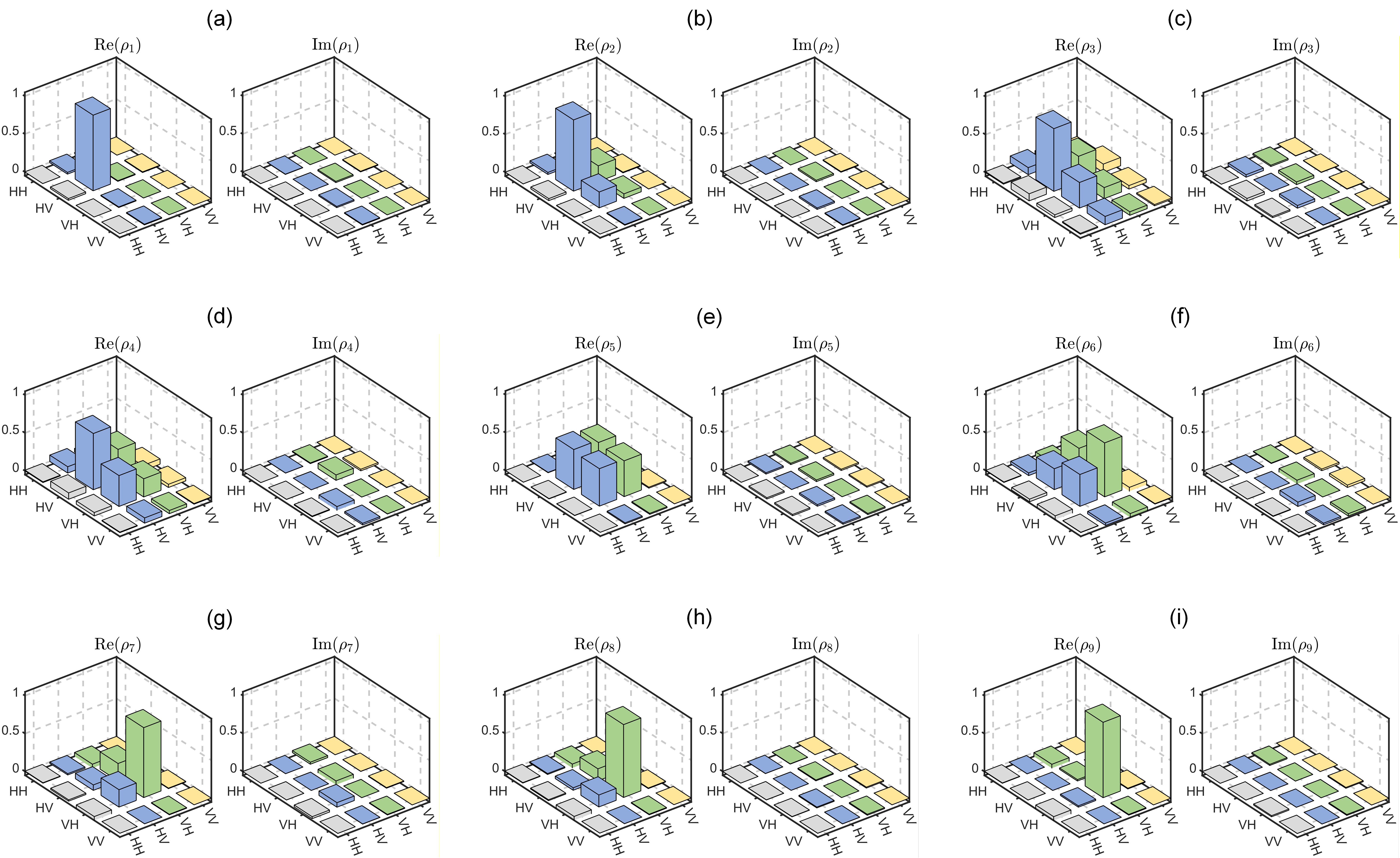}
\caption{The tomographic results for the nine states. (a) $\rho_1=|\psi(0^\circ)\rangle\langle\psi(0^\circ)|$. (b) $\rho_2=|\psi(15^\circ)\rangle\langle\psi(15^\circ)|$. (c) $\rho_3=|\psi(22.5^\circ)\rangle\langle\psi(22.5^\circ)|$. (d) $\rho_4=|\psi(30^\circ)\rangle\langle\psi(30^\circ)|$. (e) $\rho_5=|\psi(45^\circ)\rangle\langle\psi(45^\circ)|$. (f) $\rho_6=|\psi(60^\circ)\rangle\langle\psi(60^\circ)|$. (g) $\rho_7=|\psi(75^\circ)\rangle\langle\psi(75^\circ)|$. (h) $\rho_8=|\psi(80^\circ)\rangle\langle\psi(80^\circ)|$. (i) $\rho_9=|\psi(90^\circ)\rangle\langle\psi(90^\circ)|$. The ``Re'' represents the real part of the density matrices, and the ``Im'' represents the imaginary part.}
\label{app:tomo}
\par
\end{minipage}
\par
\clearpage

\noindent\begin{minipage}{\textwidth}
\vspace*{12pt}
\makeatletter
\def\@captype{table}
\makeatother
\setlength{\abovecaptionskip}{4pt}
\setlength{\belowcaptionskip}{4pt}
\begingroup
\caption{Measured CHSH values for nine states $|\psi(\theta)\rangle=\cos\theta|HV\rangle+\sin\theta|VH\rangle$, evaluated using $A_0=B_0=\sigma_3$, $A_1=B_1=\sigma_1$, and $\mathcal{B}=-2\cos\vartheta\langle A_0\otimes B_0\rangle+2\sin\vartheta\langle A_1\otimes B_1\rangle$ with $\vartheta$ scanned in $6^\circ$ steps.}
\label{app:chsh9-perturbed-errors}
\centering
\small
\renewcommand{\arraystretch}{1.50}
\setlength{\tabcolsep}{1.5pt}
\begin{tabular*}{\textwidth}{@{\extracolsep{\fill}}l|*{8}{c|}c@{}}
\toprule\toprule
\multirow{2}{*}{{\(\vartheta~(^\circ)\)}} 
& \multicolumn{9}{c}{\(\theta~(^\circ)\)} \\
\cmidrule(lr){2-10}
& 0 & 15 & 22.5 & 30 & 45 & 60 & 75 & 80 & 90 \\
\midrule
0
& $1.996{\pm}0.069$ & $1.995{\pm}0.102$ & $1.888{\pm}0.041$
& $1.927{\pm}0.124$ & $1.992{\pm}0.096$ & $1.949{\pm}0.122$
& $1.977{\pm}0.087$ & $1.975{\pm}0.068$ & $1.981{\pm}0.135$ \\
6
& $1.988{\pm}0.125$ & $2.071{\pm}0.140$ & $2.024{\pm}0.147$
& $2.090{\pm}0.040$ & $2.188{\pm}0.093$ & $2.116{\pm}0.042$
& $2.062{\pm}0.065$ & $2.031{\pm}0.161$ & $1.978{\pm}0.160$ \\
12
& $1.959{\pm}0.045$ & $2.125{\pm}0.026$ & $2.138{\pm}0.136$
& $2.231{\pm}0.108$ & $2.360{\pm}0.133$ & $2.259{\pm}0.030$
& $2.125{\pm}0.097$ & $2.064{\pm}0.154$ & $1.953{\pm}0.085$ \\
18
& $1.908{\pm}0.106$ & $2.155{\pm}0.138$ & $2.228{\pm}0.114$
& $2.346{\pm}0.047$ & $2.506{\pm}0.107$ & $2.377{\pm}0.083$
& $2.164{\pm}0.116$ & $2.074{\pm}0.051$ & $1.907{\pm}0.132$ \\
24
& $1.837{\pm}0.059$ & $2.162{\pm}0.028$ & $2.294{\pm}0.081$
& $2.436{\pm}0.076$ & $2.624{\pm}0.067$ & $2.470{\pm}0.120$
& $2.179{\pm}0.086$ & $2.062{\pm}0.097$ & $1.840{\pm}0.090$ \\
30
& $1.745{\pm}0.039$ & $2.145{\pm}0.165$ & $2.335{\pm}0.101$
& $2.500{\pm}0.145$ & $2.714{\pm}0.050$ & $2.536{\pm}0.049$
& $2.171{\pm}0.163$ & $2.027{\pm}0.088$ & $1.753{\pm}0.046$ \\
36
& $1.634{\pm}0.051$ & $2.105{\pm}0.068$ & $2.350{\pm}0.112$
& $2.536{\pm}0.038$ & $2.774{\pm}0.054$ & $2.573{\pm}0.129$
& $2.139{\pm}0.073$ & $1.970{\pm}0.060$ & $1.647{\pm}0.143$ \\
42
& $1.505{\pm}0.070$ & $2.042{\pm}0.123$ & $2.340{\pm}0.171$
& $2.544{\pm}0.128$ & $2.804{\pm}0.024$ & $2.583{\pm}0.072$
& $2.083{\pm}0.109$ & $1.892{\pm}0.177$ & $1.522{\pm}0.103$ \\
48
& $1.360{\pm}0.099$ & $1.956{\pm}0.055$ & $2.304{\pm}0.110$
& $2.524{\pm}0.137$ & $2.803{\pm}0.025$ & $2.564{\pm}0.105$
& $2.005{\pm}0.064$ & $1.793{\pm}0.062$ & $1.382{\pm}0.089$ \\
54
& $1.199{\pm}0.153$ & $1.849{\pm}0.062$ & $2.242{\pm}0.111$
& $2.477{\pm}0.115$ & $2.771{\pm}0.057$ & $2.517{\pm}0.082$
& $1.905{\pm}0.131$ & $1.674{\pm}0.098$ & $1.225{\pm}0.083$ \\
60
& $1.026{\pm}0.095$ & $1.721{\pm}0.148$ & $2.156{\pm}0.130$
& $2.402{\pm}0.169$ & $2.709{\pm}0.056$ & $2.443{\pm}0.044$
& $1.784{\pm}0.119$ & $1.536{\pm}0.182$ & $1.056{\pm}0.055$ \\
66
& $0.841{\pm}0.077$ & $1.575{\pm}0.117$ & $2.047{\pm}0.096$
& $2.301{\pm}0.094$ & $2.617{\pm}0.100$ & $2.341{\pm}0.043$
& $1.643{\pm}0.174$ & $1.382{\pm}0.159$ & $0.875{\pm}0.167$ \\
72
& $0.648{\pm}0.179$ & $1.411{\pm}0.121$ & $1.915{\pm}0.063$
& $2.175{\pm}0.126$ & $2.496{\pm}0.092$ & $2.215{\pm}0.079$
& $1.484{\pm}0.162$ & $1.213{\pm}0.034$ & $0.684{\pm}0.084$ \\
78
& $0.447{\pm}0.158$ & $1.232{\pm}0.188$ & $1.762{\pm}0.144$
& $2.025{\pm}0.052$ & $2.348{\pm}0.152$ & $2.063{\pm}0.078$
& $1.309{\pm}0.113$ & $1.030{\pm}0.170$ & $0.486{\pm}0.059$ \\
84
& $0.241{\pm}0.149$ & $1.039{\pm}0.184$ & $1.590{\pm}0.141$
& $1.853{\pm}0.078$ & $2.175{\pm}0.157$ & $1.890{\pm}0.048$
& $1.120{\pm}0.061$ & $0.837{\pm}0.080$ & $0.282{\pm}0.156$ \\
90
& $0.032{\pm}0.075$ & $0.835{\pm}0.175$ & $1.400{\pm}0.104$
& $1.661{\pm}0.053$ & $1.977{\pm}0.142$ & $1.695{\pm}0.071$
& $0.918{\pm}0.066$ & $0.634{\pm}0.058$ & $0.076{\pm}0.064$ \\
\bottomrule\bottomrule
\end{tabular*}
\par
\endgroup
\par\vspace{30pt}
\makeatletter
\def\@captype{figure}
\makeatother
\centering
\includegraphics[width=\textwidth]{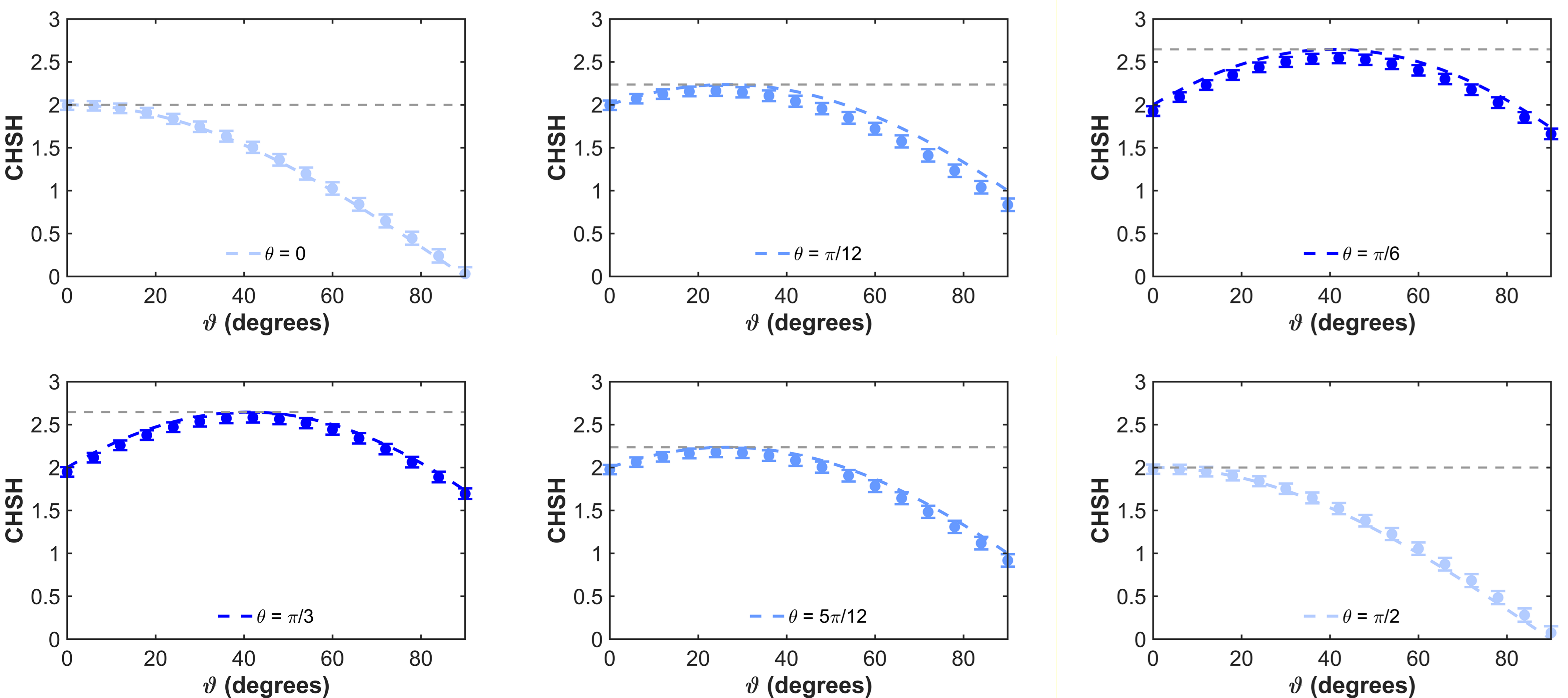}
\caption{CHSH correlators with six states $|\psi(\theta)\rangle=\cos\theta|HV\rangle+\sin\theta|VH\rangle$.}
\label{app:chsh6}
\par
\end{minipage}
\par
\clearpage
\twocolumngrid
\bibliography{references}

@article{Einstein1935,
  author = {Einstein, A. and Podolsky, B. and Rosen, N.},
  doi = {10.1103/PhysRev.47.777},
  journal = {Phys. Rev.},
  pages = {777--780},
  title = {Can Quantum-Mechanical Description of Physical Reality Be Considered Complete?},
  volume = {47},
  year = {1935}
}

@article{Werner,
  author = {Werner, Reinhard F.},
  doi = {10.1103/PhysRevA.40.4277},
  journal = {Phys. Rev. A},
  pages = {4277--4281},
  title = {Quantum states with {Einstein-Podolsky-Rosen} correlations admitting a hidden-variable model},
  volume = {40},
  year = {1989}
}

@article{Ma2011,
  author = {Ma, Z. H. and Chen, Z. H. and Chen, J. L. and Spengler, C. and Gabriel, A. and Huber, M.},
  doi = {10.1103/PhysRevA.83.062325},
  journal = {Phys. Rev. A},
  pages = {062325},
  title = {Measure of genuine multipartite entanglement with computable lower bounds},
  volume = {83},
  year = {2011}
}

@article{GMECon,
  author = {Hashemi Rafsanjani, S. M. and Huber, M. and Broadbent, C. J. and Eberly, J. H.},
  doi = {10.1103/PhysRevA.86.062303},
  journal = {Phys. Rev. A},
  pages = {062303},
  title = {Genuinely multipartite concurrence of {$N$}-qubit {$X$} matrices},
  volume = {86},
  year = {2012}
}

@article{Sy,
  author = {Svetlichny, George},
  doi = {10.1103/PhysRevD.35.3066},
  issue = {10},
  journal = {Phys. Rev. D},
  numpages = {0},
  pages = {3066--3069},
  title = {Distinguishing three-body from two-body nonseparability by a {Bell}-type inequality},
  volume = {35},
  year = {1987}
}

@article{Erhard2020,
  author = {Erhard, Manuel and Krenn, Mario and Zeilinger, Anton},
  doi = {10.1038/s42254-020-0193-5},
  journal = {Nat. Rev. Phys.},
  pages = {365--381},
  title = {Advances in high-dimensional quantum entanglement},
  volume = {2},
  year = {2020}
}

@article{Lib2025,
  author = {Lib, Ohad and Liu, Shuheng and Shekel, Ronen and He, Qiongyi and Huber, Marcus and Bromberg, Yaron and Vitagliano, Giuseppe},
  doi = {10.1103/PhysRevLett.134.210202},
  issue = {21},
  journal = {Phys. Rev. Lett.},
  numpages = {6},
  pages = {210202},
  title = {Experimental Certification of High-Dimensional Entanglement with Randomized Measurements},
  volume = {134},
  year = {2025}
}

@article{Hu2020,
  author = {Hu, Xiao-Min and Xing, Wen-Bo and Liu, Bi-Heng and Huang, Yun-Feng and Li, Chuan-Feng and Guo, Guang-Can and Erker, Paul and Huber, Marcus},
  doi = {10.1103/PhysRevLett.125.090503},
  issue = {9},
  journal = {Phys. Rev. Lett.},
  numpages = {6},
  pages = {090503},
  title = {Efficient Generation of High-Dimensional Entanglement through Multipath Down-Conversion},
  volume = {125},
  year = {2020}
}

@article{Bell1964,
  author = {Bell, J. S.},
  doi = {10.1103/PhysicsPhysiqueFizika.1.195},
  journal = {Physics},
  pages = {195--200},
  title = {On the {Einstein Podolsky Rosen} paradox},
  volume = {1},
  year = {1964}
}

@article{Hensen2015,
  author = {Hensen, B. and Bernien, H. and Dr{\'e}au, A. E. and Reiserer, A. and Kalb, N. and Blok, M. S. and Ruitenberg, J. and Vermeulen, R. F. L. and Schouten, R. N. and Abell{\'a}n, C. and Amaya, W. and Pruneri, V. and Mitchell, M. W. and Markham, M. and Twitchen, D. J. and Elkouss, D. and Wehner, S. and Taminiau, T. H. and Hanson, R.},
  doi = {10.1038/nature15759},
  journal = {Nature},
  pages = {682--686},
  title = {Loophole-free {Bell} inequality violation using electron spins separated by 1.3 km},
  volume = {526},
  year = {2015}
}

@article{Giustina2015,
  author = {Giustina, M. and Versteegh, M. A. M. and Wengerowsky, S. and Handsteiner, J. and Hochrainer, A. and Phelan, K. and Steinlechner, F. and Kofler, J. and Larsson, J.-{\AA}. and Abell{\'a}n, C. and Amaya, W. and Pruneri, V. and Mitchell, M. W. and Beyer, J. and Gerrits, T. and Lita, A. E. and Shalm, L. K. and Nam, S. W. and Scheidl, T. and Ursin, R. and Wittmann, B. and Zeilinger, A.},
  doi = {10.1103/PhysRevLett.115.250401},
  journal = {Phys. Rev. Lett.},
  pages = {250401},
  title = {Significant-Loophole-Free Test of {Bell}'s Theorem with Entangled Photons},
  volume = {115},
  year = {2015}
}

@article{Gisin2002,
  author = {Gisin, N. and Ribordy, G. and Tittel, W. and Zbinden, H.},
  doi = {10.1103/RevModPhys.74.145},
  journal = {Rev. Mod. Phys.},
  pages = {145--195},
  title = {Quantum Cryptography},
  volume = {74},
  year = {2002}
}

@article{Bennett1993,
  author = {Bennett, C. H. and Brassard, G. and Cr{\'e}peau, C. and Jozsa, R. and Peres, A. and Wootters, W. K.},
  doi = {10.1103/PhysRevLett.70.1895},
  journal = {Phys. Rev. Lett.},
  pages = {1895--1899},
  title = {Teleporting an Unknown Quantum State via Dual Classical and {Einstein-Podolsky-Rosen} Channels},
  volume = {70},
  year = {1993}
}

@article{Bennett1992,
  author = {Bennett, C. H. and Wiesner, S. J.},
  doi = {10.1103/PhysRevLett.69.2881},
  journal = {Phys. Rev. Lett.},
  pages = {2881--2884},
  title = {Communication via One- and Two-Particle Operators on {Einstein-Podolsky-Rosen} States},
  volume = {69},
  year = {1992}
}

@article{Horodecki2009,
  author = {Horodecki, Ryszard and Horodecki, Pawe\l{} and Horodecki, Micha\l{} and Horodecki, Karol},
  doi = {10.1103/RevModPhys.81.865},
  issue = {2},
  journal = {Rev. Mod. Phys.},
  month = {Jun},
  numpages = {0},
  pages = {865--942},
  publisher = {American Physical Society},
  title = {Quantum entanglement},
  volume = {81},
  year = {2009}
}

@article{Guhne2009,
  author = {G{\"u}hne, O. and T{\'o}th, G.},
  doi = {10.1016/j.physrep.2009.02.004},
  journal = {Phys. Rep.},
  pages = {1--75},
  title = {Entanglement Detection},
  volume = {474},
  year = {2009}
}

@article{Peres1996,
  author = {Peres, A.},
  doi = {10.1103/PhysRevLett.77.1413},
  journal = {Phys. Rev. Lett.},
  pages = {1413--1415},
  title = {Separability Criterion for Density Matrices},
  volume = {77},
  year = {1996}
}

@article{Horodecki1996,
  author = {Horodecki, M. and Horodecki, P. and Horodecki, R.},
  doi = {10.1016/S0375-9601(96)00706-2},
  journal = {Phys. Lett. A},
  pages = {1--8},
  title = {Separability of Mixed States: Necessary and Sufficient Conditions},
  volume = {223},
  year = {1996}
}

@article{Vedral1997,
  author = {Vedral, V. and Plenio, M. B. and Rippin, M. A. and Knight, P. L.},
  doi = {10.1103/PhysRevLett.78.2275},
  journal = {Phys. Rev. Lett.},
  pages = {2275--2279},
  title = {Quantifying Entanglement},
  volume = {78},
  year = {1997}
}

@article{Wootters1998,
  author = {Wootters, W. K.},
  doi = {10.1103/PhysRevLett.80.2245},
  journal = {Phys. Rev. Lett.},
  pages = {2245--2248},
  title = {Entanglement of Formation of an Arbitrary State of Two Qubits},
  volume = {80},
  year = {1998}
}

@article{Vidal2002,
  author = {Vidal, G. and Werner, R. F.},
  doi = {10.1103/PhysRevA.65.032314},
  journal = {Phys. Rev. A},
  pages = {032314},
  title = {Computable Measure of Entanglement},
  volume = {65},
  year = {2002}
}

@article{Vidal2000,
  author = {Vidal, G.},
  doi = {10.1080/09500340008244048},
  journal = {J. Mod. Opt.},
  pages = {355--376},
  title = {Entanglement monotones},
  volume = {47},
  year = {2000}
}

@article{Walter2016,
  author = {Walter, Michael and Doran, Brent and Gross, David and Christandl, Matthias},
  doi = {10.1126/science.1232957},
  journal = {Science},
  pages = {1205--1208},
  title = {Entanglement Polytopes: Multiparticle Entanglement from Single-Particle Information},
  volume = {340},
  year = {2013}
}

@article{Orus2014,
  author = {Or{\'u}s, R.},
  doi = {10.1016/j.aop.2014.06.013},
  journal = {Ann. Phys.},
  pages = {117--158},
  title = {A Practical Introduction to Tensor Networks: Matrix Product States and Projected Entangled Pair States},
  volume = {349},
  year = {2014}
}

@article{Kanitschar2025,
  author = {Kanitschar, F. and Huber, M.},
  doi = {10.1103/PhysRevLett.135.010802},
  journal = {Phys. Rev. Lett.},
  pages = {010802},
  title = {Practical Framework for Analyzing High-Dimensional Quantum Key Distribution Setups},
  volume = {135},
  year = {2025}
}

@article{Cao2023,
  author = {Cao, Sirui and Wu, Bujiao and Chen, Fusheng and Gong, Ming and Wu, Yulin and Ye, Yangsen and Zha, Chen and Qian, Haoran and Ying, Chong and Guo, Shaojun and Zhu, Qingling and Huang, He-Liang and Zhao, Youwei and Li, Shaowei and Wang, Shiyu and Yu, Jiale and Fan, Daojin and Wu, Dachao and Su, Hong and Deng, Hui and Rong, Hao and Li, Yuan and Zhang, Kaili and Chung, Tung-Hsun and Liang, Futian and Lin, Jin and Xu, Yu and Sun, Lihua and Guo, Cheng and Li, Na and Huo, Yong-Heng and Peng, Cheng-Zhi and Lu, Chao-Yang and Yuan, Xiao and Zhu, Xiaobo and Pan, Jian-Wei},
  doi = {10.1038/s41586-023-06195-1},
  journal = {Nature},
  pages = {738--742},
  title = {Generation of genuine entanglement up to 51 superconducting qubits},
  volume = {619},
  year = {2023}
}

@article{Gross2010,
  author = {Gross, D. and Liu, Y.-K. and Flammia, S. T. and Becker, S. and Eisert, J.},
  doi = {10.1103/PhysRevLett.105.150401},
  journal = {Phys. Rev. Lett.},
  pages = {150401},
  title = {Quantum State Tomography via Compressed Sensing},
  volume = {105},
  year = {2010}
}

@article{Brunner2014,
  author = {Brunner, N. and Cavalcanti, D. and Pironio, S. and Scarani, V. and Wehner, S.},
  doi = {10.1103/RevModPhys.86.419},
  journal = {Rev. Mod. Phys.},
  pages = {419--478},
  title = {{Bell} Nonlocality},
  volume = {86},
  year = {2014}
}

@article{Friis2019,
  author = {Friis, N. and Vitagliano, G. and Malik, M. and Huber, M.},
  doi = {10.1038/s42254-018-0003-5},
  journal = {Nat. Rev. Phys.},
  pages = {72--81},
  title = {Entanglement Certification From Theory to Experiment},
  volume = {1},
  year = {2019}
}

@article{Zhang2024,
  author = {Zhang, C. and Denker, S. and Asadian, A. and G{\"{u}}hne, O.},
  doi = {10.1103/PhysRevLett.133.040203},
  journal = {Phys. Rev. Lett.},
  pages = {040203},
  title = {Analyzing Quantum Entanglement with the {Schmidt} Decomposition in Operator Space},
  volume = {133},
  year = {2024}
}

@article{CHSH1969,
  author = {Clauser, J. F. and Horne, M. A. and Shimony, A. and Holt, R. A.},
  doi = {10.1103/PhysRevLett.23.880},
  journal = {Phys. Rev. Lett.},
  pages = {880},
  title = {Proposed Experiment to Test Local Hidden-Variable Theories},
  volume = {23},
  year = {1969}
}

@article{QFT,
  author = {Nishioka, T.},
  doi = {10.1103/RevModPhys.90.035007},
  journal = {Rev. Mod. Phys.},
  pages = {035007},
  title = {Entanglement entropy: Holography and renormalization group},
  volume = {90},
  year = {2018}
}

@article{RT1,
  author = {Ryu, S. and Takayanagi, T.},
  doi = {10.1103/PhysRevLett.96.181602},
  journal = {Phys. Rev. Lett.},
  pages = {181602},
  title = {Holographic Derivation of Entanglement Entropy from {AdS/CFT}},
  volume = {96},
  year = {2006}
}

@article{Huang2020,
  author = {Huang, H. Y. and Kueng, R. and Preskill, J.},
  doi = {10.1038/s41567-020-0932-7},
  journal = {Nat. Phys.},
  pages = {1050--1057},
  title = {Predicting many properties of a quantum system from very few measurements},
  volume = {16},
  year = {2020}
}

@article{Flammia2011,
  author = {Flammia, S. T. and Liu, Y.-K.},
  doi = {10.1103/PhysRevLett.106.230501},
  journal = {Phys. Rev. Lett.},
  pages = {230501},
  title = {Direct Fidelity Estimation from Few {Pauli} Measurements},
  volume = {106},
  year = {2011}
}

@article{Wehner2018,
  author = {Wehner, S. and Elkouss, D. and Hanson, R.},
  doi = {10.1126/science.aam9288},
  journal = {Science},
  pages = {eaam9288},
  title = {Quantum Internet: A Vision for the Road Ahead},
  volume = {362},
  year = {2018}
}

@article{Coles2012,
  author = {Coles, P. J.},
  doi = {10.1103/PhysRevA.85.042103},
  journal = {Phys. Rev. A},
  pages = {042103},
  title = {Unification of different views of decoherence and discord},
  volume = {85},
  year = {2012}
}

@article{Meng2024,
  author = {Meng, Shuyang and Curran, Fionnuala and Senno, Gabriel and Wright, Victoria J. and Farkas, M\'at\'e and Scarani, Valerio and Ac\'{\i}n, Antonio},
  doi = {10.1103/PhysRevA.110.L010403},
  issue = {1},
  journal = {Phys. Rev. A},
  month = {Jul},
  numpages = {6},
  pages = {L010403},
  publisher = {American Physical Society},
  title = {Maximal intrinsic randomness of a quantum state},
  volume = {110},
  year = {2024}
}

@article{Konig2009,
  author = {K{\"o}nig, R. and Renner, R. and Schaffner, C.},
  doi = {10.1109/TIT.2009.2025545},
  journal = {IEEE Trans. Inf. Theory},
  pages = {4337--4347},
  title = {The Operational Meaning of Min- and Max-Entropy},
  volume = {55},
  year = {2009}
}

@article{Cao2024,
  author = {Cao, H. and Morelli, S. and Rozema, L. A. and Zhang, C. and Tavakoli, A. and Walther, P.},
  doi = {10.1103/PhysRevLett.133.150201},
  journal = {Phys. Rev. Lett.},
  pages = {150201},
  title = {Genuine Multipartite Entanglement Detection with Imperfect Measurements: Concept and Experiment},
  volume = {133},
  year = {2024}
}

@article{Klyachko2007,
  author = {Klyachko, A. A. and {\"{O}}ztop, B. and Shumovsky, A. S.},
  doi = {10.1103/PhysRevA.75.032315},
  journal = {Phys. Rev. A},
  pages = {032315},
  title = {Quantification of entanglement via uncertainties},
  volume = {75},
  year = {2007}
}

@article{Gour2019,
  author = {Chitambar, E. and Gour, G.},
  doi = {10.1103/RevModPhys.91.025001},
  journal = {Rev. Mod. Phys.},
  pages = {025001},
  title = {Quantum resource theories},
  volume = {91},
  year = {2019}
}

@article{SH2022,
  author = {Morelli, Simon and Yamasaki, Hayata and Huber, Marcus and Tavakoli, Armin},
  doi = {10.1103/PhysRevLett.128.250501},
  issue = {25},
  journal = {Phys. Rev. Lett.},
  numpages = {6},
  pages = {250501},
  title = {Entanglement Detection with Imprecise Measurements},
  volume = {128},
  year = {2022}
}

@article{EntanglementWitness,
  author = {Chru{\'{s}}ci{\'{n}}ski, D. and Sarbicki, G.},
  doi = {10.1088/1751-8113/47/48/483001},
  journal = {J. Phys. A: Math. Theor.},
  pages = {483001},
  title = {Entanglement witnesses: construction, analysis and classification},
  volume = {47},
  year = {2014}
}

@article{Xu2014,
  author = {Xu, P. and Yuan, X. and Chen, L. K. and Lu, H. and Yao, X. C. and Ma, X. and Chen, Y. A. and Pan, J. W.},
  doi = {10.1103/PhysRevLett.112.140506},
  journal = {Phys. Rev. Lett.},
  pages = {140506},
  title = {Implementation of a Measurement-Device-Independent Entanglement Witness},
  volume = {112},
  year = {2014}
}

@article{Werner2017,
  author = {Schwonnek, R. and Dammeier, L. and Werner, R. F.},
  doi = {10.1103/PhysRevLett.119.170404},
  journal = {Phys. Rev. Lett.},
  pages = {170404},
  title = {State-independent uncertainty relations and entanglement detection in noisy systems},
  volume = {119},
  year = {2017}
}

@article{Coles2017,
  author = {Coles, Patrick J. and Berta, Mario and Tomamichel, Marco and Wehner, Stephanie},
  doi = {10.1103/RevModPhys.89.015002},
  issue = {1},
  journal = {Rev. Mod. Phys.},
  month = {Feb},
  numpages = {58},
  pages = {015002},
  publisher = {American Physical Society},
  title = {Entropic uncertainty relations and their applications},
  volume = {89},
  year = {2017}
}

@article{Friedland2013,
  author = {Friedland, S. and Gheorghiu, V. and Gour, G.},
  doi = {10.1103/PhysRevLett.111.230401},
  journal = {Phys. Rev. Lett.},
  pages = {230401},
  title = {Universal Uncertainty Relations},
  volume = {111},
  year = {2013}
}

@article{Robertson1929,
  author = {Robertson, H. P.},
  doi = {10.1103/PhysRev.34.163},
  journal = {Phys. Rev.},
  pages = {163},
  title = {The uncertainty principle},
  volume = {34},
  year = {1929}
}

@article{Yang2025,
  author = {Yang, Yan-Han and Liu, Xin-Zhu and Zheng, Xing-Zhou and Jiang, Jun-Li and Yang, Xue and Fei, Shao-Ming and Ma, Zhihao and Wang, Zizhu and Luo, Ming-Xing},
  doi = {10.1103/p5pd-749f},
  journal = {Phys. Rev. Lett.},
  pages = {020201},
  title = {Experimental Characterization of Quantumness Using the Uncertainty Principle, Coherence, and Nonlocality},
  volume = {135},
  year = {2025}
}

@article{Mahmudlu2023,
  author = {Mahmudlu, Hatam and Johanning, Robert and van Rees, Albert and Khodadad Kashi, Anahita and Epping, J{\"o}rn P. and Haldar, Raktim and Boller, Klaus-J. and Kues, Michael},
  doi = {10.1038/s41566-023-01193-1},
  journal = {Nat. Photon.},
  pages = {518--524},
  title = {Fully on-chip photonic turnkey quantum source for entangled qubit/qudit state generation},
  volume = {17},
  year = {2023}
}

@article{Saha2025,
  author = {Saha, Sagnik and Shalaev, Mikhail and O'Reilly, Jameson and Goetting, Isabella and Toh, George and Kalakuntla, Ashish and Yu, Yichao and Monroe, Christopher},
  doi = {10.1038/s41467-025-57557-4},
  journal = {Nat. Commun.},
  pages = {2533},
  title = {High-fidelity remote entanglement of trapped atoms mediated by time-bin photons},
  volume = {16},
  year = {2025}
}

@article{E91,
  author = {Ekert, Artur K.},
  doi = {10.1103/PhysRevLett.67.661},
  journal = {Phys. Rev. Lett.},
  pages = {661--663},
  title = {Quantum cryptography based on {Bell}'s theorem},
  volume = {67},
  year = {1991}
}

@article{GHZQC1,
  author = {Bravyi, S. and Gosset, D. and K{\"{o}}nig, R.},
  doi = {10.1126/science.aar3106},
  journal = {Science},
  pages = {308--311},
  title = {Quantum advantage with shallow circuits},
  volume = {362},
  year = {2018}
}

@article{GHZQC2,
  author = {de Oliveira, M. and Barbosa, L. S. and Galv{\~{a}}o, E. F.},
  doi = {10.22331/q-2024-04-09-1312},
  journal = {Quantum},
  pages = {1312},
  title = {Quantum advantage in temporally flat measurement-based quantum computation},
  volume = {8},
  year = {2024}
}

@article{GHZMetrology1,
  author = {Omran, A. and Levine, H. and Keesling, A. and Semeghini, G. and Wang, T. T. and Ebadi, S. and Bernien, H. and Zibrov, A. S. and Pichler, H. and Choi, S. and Cui, J. and Rossignolo, M. and Rembold, P. and Montangero, S. and Calarco, T. and Endres, M. and Greiner, M. and Vuleti{\'c}, V. and Lukin, M. D.},
  doi = {10.1126/science.aax9743},
  journal = {Science},
  pages = {570--574},
  title = {Generation and manipulation of {Schr{\"{o}}dinger} cat states in {Rydberg} atom arrays},
  volume = {365},
  year = {2019}
}

@article{GHZMetrology2,
  author = {Cao, Alec and Eckner, William J. and Lukin Yelin, Theodor and Young, Aaron W. and Jandura, Sven and Yan, Lingfeng and Kim, Kyungtae and Pupillo, Guido and Ye, Jun and Darkwah Oppong, Nelson and Kaufman, Adam M.},
  doi = {10.1038/s41586-024-07913-z},
  journal = {Nature},
  pages = {315--320},
  title = {Multi-qubit gates and {Schr{\"{o}}dinger} cat states in an optical clock},
  volume = {634},
  year = {2024}
}

@article{Gottesman1999,
  author = {Gottesman, D. and Chuang, I. L.},
  doi = {10.1038/46503},
  journal = {Nature},
  pages = {390--393},
  title = {Demonstrating the viability of universal quantum computation using teleportation and single-qubit operations},
  volume = {402},
  year = {1999}
}

@article{Tsallis,
  author = {Kim, Jeong San},
  doi = {10.1103/PhysRevA.81.062328},
  issue = {6},
  journal = {Phys. Rev. A},
  month = {Jun},
  numpages = {8},
  pages = {062328},
  publisher = {American Physical Society},
  title = {{Tsallis} entropy and entanglement constraints in multiqubit systems},
  volume = {81},
  year = {2010}
}

@article{Pan2001,
  author = {Pan, Jian-Wei and Daniell, Matthew and Gasparoni, Sara and Weihs, Gregor and Zeilinger, Anton},
  doi = {10.1103/PhysRevLett.86.4435},
  issue = {20},
  journal = {Phys. Rev. Lett.},
  month = {May},
  numpages = {0},
  pages = {4435--4438},
  publisher = {American Physical Society},
  title = {Experimental Demonstration of Four-Photon Entanglement and High-Fidelity Teleportation},
  volume = {86},
  year = {2001}
}

@incollection{GHZ1989,
  address = {Dordrecht},
  author = {Greenberger, Daniel M.
and Horne, Michael A.
and Zeilinger, Anton},
  booktitle = {{Bell}'s Theorem, Quantum Theory and Conceptions of the Universe},
  editor = {Kafatos, Menas},
  doi = {10.1007/978-94-017-0849-4_10},
  pages = {69--72},
  publisher = {Springer Netherlands},
  title = {Going Beyond {Bell}'s Theorem},
  year = {1989}
}

@article{larsson2014,
  author = {Larsson, Jan-{\AA}ke},
  doi = {10.1088/1751-8113/47/42/424003},
  journal = {J. Phys. A: Math. Theor.},
  number = {42},
  pages = {424003},
  publisher = {IOP Publishing},
  title = {Loopholes in {Bell} inequality tests of local realism},
  volume = {47},
  year = {2014}
}

@article{aerts1999,
  author = {Aerts, Sven and Kwiat, Paul and Larsson, Jan-{\AA}ke and {\.Z}ukowski, Marek},
  doi = {10.1103/PhysRevLett.83.2872},
  journal = {Phys. Rev. Lett.},
  number = {15},
  pages = {2872},
  publisher = {APS},
  title = {Two-photon {Franson}-type experiments and local realism},
  volume = {83},
  year = {1999}
}

@article{miklin2022,
  author = {Miklin, Nikolai and Chaturvedi, Anubhav and Bourennane, Mohamed and Paw{\l}owski, Marcin and Cabello, Ad{\'a}n},
  doi = {10.1103/PhysRevLett.129.230403},
  journal = {Phys. Rev. Lett.},
  number = {23},
  pages = {230403},
  publisher = {APS},
  title = {Exponentially decreasing critical detection efficiency for any {Bell} inequality},
  volume = {129},
  year = {2022}
}

@article{rosenfeld2017,
  author = {Rosenfeld, Wenjamin and Burchardt, Daniel and Garthoff, Robert and Redeker, Kai and Ortegel, Norbert and Rau, Markus and Weinfurter, Harald},
  doi = {10.1103/PhysRevLett.119.010402},
  journal = {Phys. Rev. Lett.},
  number = {1},
  pages = {010402},
  publisher = {APS},
  title = {Event-ready {Bell} test using entangled atoms simultaneously closing detection and locality loopholes},
  volume = {119},
  year = {2017}
}

@article{ballance2015,
  author = {Ballance, C. J. and Sch{\"a}fer, V. M. and Home, J. P. and Szwer, D. J. and Webster, S. C. and Allcock, D. T. C. and Linke, N. M. and Harty, T. P. and Aude Craik, D. P. L. and Stacey, D. N. and Steane, A. M. and Lucas, D. M.},
  doi = {10.1038/nature16184},
  journal = {Nature},
  number = {7582},
  pages = {384--386},
  publisher = {Nature Publishing Group UK London},
  title = {Hybrid quantum logic and a test of {Bell}'s inequality using two different atomic isotopes},
  volume = {528},
  year = {2015}
}

@article{ap2006,
  author = {Altepeter, Joseph B and Jeffrey, Evan R and Kwiat, Paul G},
  doi = {10.1016/S1049-250X(05)52003-2},
  journal = {Adv. At. Mol. Opt. Phys.},
  pages = {105--159},
  title = {Photonic state tomography},
  volume = {52},
  year = {2005}
}

@article{jm2001,
  author = {James, Daniel F. V. and Kwiat, Paul G. and Munro, William J. and White, Andrew G.},
  doi = {10.1103/PhysRevA.64.052312},
  issue = {5},
  journal = {Phys. Rev. A},
  numpages = {15},
  pages = {052312},
  title = {Measurement of qubits},
  volume = {64},
  year = {2001}
}

@article{OrthogonalMermin,
  author = {T\'oth, G\'eza and G\"uhne, Otfried and Seevinck, Michael and Uffink, Jos},
  doi = {10.1103/PhysRevA.72.014101},
  issue = {1},
  journal = {Phys. Rev. A},
  numpages = {2},
  pages = {014101},
  title = {Addendum to ``Sufficient conditions for three-particle entanglement and their tests in recent experiments''},
  volume = {72},
  year = {2005}
}

@article{Laskowski2011,
  author = {Laskowski, Wies\l{}aw and Markiewicz, Marcin and Paterek, Tomasz and \ifmmode \dot{Z}\else \.{Z}\fi{}ukowski, Marek},
  doi = {10.1103/PhysRevA.84.062305},
  issue = {6},
  journal = {Phys. Rev. A},
  month = {Dec},
  numpages = {8},
  pages = {062305},
  publisher = {American Physical Society},
  title = {Correlation-tensor criteria for genuine multiqubit entanglement},
  volume = {84},
  year = {2011}
}

@article{Hassan2008,
  author = {Hassan, Ali Saif M. and Joag, Pramod S.},
  doi = {10.1103/PhysRevA.77.062334},
  issue = {6},
  journal = {Phys. Rev. A},
  month = {Jun},
  numpages = {11},
  pages = {062334},
  publisher = {American Physical Society},
  title = {Experimentally accessible geometric measure for entanglement in {$\mathit{N}$}-qubit pure states},
  volume = {77},
  year = {2008}
}

@article{GuhneReimpellWerner2007,
  author = {G\"uhne, O. and Reimpell, M. and Werner, R. F.},
  doi = {10.1103/PhysRevLett.98.110502},
  issue = {11},
  journal = {Phys. Rev. Lett.},
  month = {Mar},
  numpages = {4},
  pages = {110502},
  publisher = {American Physical Society},
  title = {Estimating Entanglement Measures in Experiments},
  volume = {98},
  year = {2007}
}

@article{ZhangPRL2022,
  author = {Zhang, Chao and Zhang, Wen-Hao and Sekatski, Pavel and Bancal, Jean-Daniel and Zwerger, Michael and Yin, Peng and Li, Gong-Chu and Peng, Xing-Xiang and Chen, Lei and Han, Yong-Jian and Xu, Jin-Shi and Huang, Yun-Feng and Chen, Geng and Li, Chuan-Feng and Guo, Guang-Can},
  doi = {10.1103/PhysRevLett.129.190503},
  issue = {19},
  journal = {Phys. Rev. Lett.},
  month = {Oct},
  numpages = {6},
  pages = {190503},
  publisher = {American Physical Society},
  title = {Certification of Genuine Multipartite Entanglement with General and Robust Device-Independent Witnesses},
  volume = {129},
  year = {2022}
}

@article{GittsovichGuhne2010,
  author = {Gittsovich, Oleg and G\"uhne, Otfried},
  doi = {10.1103/PhysRevA.81.032333},
  issue = {3},
  journal = {Phys. Rev. A},
  month = {Mar},
  numpages = {11},
  pages = {032333},
  publisher = {American Physical Society},
  title = {Quantifying entanglement with covariance matrices},
  volume = {81},
  year = {2010}
}

@article{Proietti2021,
  author = {Proietti, Massimiliano and Ho, Joseph and Grasselli, Federico and Barrow, Peter and Malik, Mehul and Fedrizzi, Alessandro},
  doi = {10.1126/sciadv.abe0395},
  journal = {Sci. Adv.},
  number = {23},
  pages = {eabe0395},
  title = {Experimental quantum conference key agreement},
  volume = {7},
  year = {2021}
}

@article{Kimura2003,
  author = {Kimura, G.},
  doi = {10.1016/S0375-9601(03)00941-1},
  journal = {Phys. Lett. A},
  pages = {339--349},
  title = {The {Bloch} vector for {N}-level systems},
  volume = {314},
  year = {2003}
}

@book{CauchyBinet,
  author = {Broida, J. G. and Williamson, S. G.},
  pages = {208--214},
  publisher = {Addison-Wesley},
  title = {A Comprehensive Introduction to Linear Algebra},
  year = {1989}
}

@article{LU,
  author = {Cui, M. and Chang, J. and Zhao, M. J. and Huang,  X. and Zhang, T.},
  doi = {10.1007/s10773-017-3523-3},
  journal = {Int. J. Theor. Phys.},
  pages = {3579--3587},
  title = {Local unitary invariants of quantum states},
  volume = {56},
  year = {2017}
}

@article{Gour2005,
  author = {Gour, G.},
  doi = {10.1103/PhysRevA.71.012318},
  journal = {Phys. Rev. A},
  pages = {012318},
  title = {Family of concurrence monotones and its applications},
  volume = {71},
  year = {2005}
}

@article{S_kconcave,
  author = {Sra, S.},
  doi = {10.1080/03081087.2018.1527891},
  journal = {Linear Multilinear Algebra},
  pages = {1031--1038},
  title = {New concavity and convexity results for symmetric polynomials and their ratios},
  volume = {68},
  year = {2020}
}

@book{Concave,
  author = {Boyd, S. P. and Vandenberghe, L.},
  pages = {87},
  publisher = {Cambridge University Press},
  title = {Convex Optimization},
  year = {2004}
}

@article{Eltschka2014,
  author = {Eltschka, C. and Siewert, J.},
  doi = {10.1088/1751-8113/47/42/424005},
  journal = {J. Phys. A: Math. Theor.},
  pages = {424005},
  title = {Quantifying entanglement resources},
  volume = {47},
  year = {2014}
}

@article{GHZsource1,
  author = {Pont, Mathias and Corrielli, Giacomo and Fyrillas, Andreas and Agresti, Iris and Carvacho, Gonzalo and Maring, Nicolas and Emeriau, Pierre Emmanuel and Ceccarelli, Francesco and Albiero, Ricardo and Dias Ferreira, Paulo Henrique and Somaschi, Niccolo and Senellart, Jean and Sagnes, Isabelle and Morassi, Martina and Lema{\^i}tre, Aristide and Senellart, Pascale and Sciarrino, Fabio and Liscidini, Marco and Belabas, Nadia and Osellame, Roberto},
  doi = {10.1038/s41534-024-00830-z},
  journal = {npj Quantum Inf.},
  pages = {50},
  title = {High-fidelity four-photon {GHZ} states on chip},
  volume = {10},
  year = {2024}
}

@article{GHZsource2,
  author = {Wang, Zhao-An and Xie, Bo-Fu and Ming, Fei and Wang, Yi-Tao and Wang, Dong and Meng, Yu and Liu, Zheng-Hao and Xu, Kai and Tang, Jian-Shun and Ye, Liu and Li, Chuan-Feng and Guo, Guang-Can and Kais, Sabre},
  doi = {10.1103/PhysRevA.110.062220},
  journal = {Phys. Rev. A},
  pages = {062220},
  title = {Experimental test of generalized multipartite entropic uncertainty relations},
  volume = {110},
  year = {2024}
}

@article{NuclearNorm,
  author = {Recht, Benjamin and Fazel, Maryam and Parrilo, Pablo A.},
  doi = {10.1137/070697835},
  journal = {SIAM Rev.},
  number = {3},
  pages = {471--501},
  title = {Guaranteed Minimum-Rank Solutions of Linear Matrix Equations via Nuclear Norm Minimization},
  volume = {52},
  year = {2010}
}

@article{VollbrechtWerner2001,
  author = {Vollbrecht, K. G. H. and Werner, R. F.},
  doi = {10.1103/PhysRevA.64.062307},
  issue = {6},
  journal = {Phys. Rev. A},
  numpages = {15},
  pages = {062307},
  title = {Entanglement measures under symmetry},
  volume = {64},
  year = {2001}
}

@article{von-Neumann-trace-inequality,
  author = {Mirsky, L.},
  doi = {10.1007/BF01647331},
  journal = {Monatshefte f{\"u}r Mathematik},
  number = {4},
  pages = {303--306},
  publisher = {Springer-Verlag},
  title = {A trace inequality of {John von Neumann}},
  volume = {79},
  year = {1975}
}

@article{Brida2010,
  author  = {Brida, Giorgio and
             Degiovanni, Ivo Pietro and
             Florio, Angela and
             Genovese, Marco and
             Giorda, Paolo and
             Meda, Alice and
             Paris, Matteo G. A. and
             Shurupov, Alexander},
  title   = {Experimental Estimation of Entanglement at the Quantum Limit},
  journal = {Phys. Rev. Lett.},
  volume  = {104},
  number  = {10},
  pages   = {100501},
  year    = {2010},
  doi     = {10.1103/PhysRevLett.104.100501}
}

@article{Teo2012,
  author  = {Teo, Yong Siah and
             Englert, Berthold-Georg and
             {\v R}eh{\'a}{\v c}ek, Jaroslav and
             Hradil, Zden{\v e}k and
             Mogilevtsev, Dmitry},
  title   = {Verification of state and entanglement with incomplete tomography},
  journal = {New J. Phys.},
  volume  = {14},
  number  = {10},
  pages   = {105020},
  year    = {2012},
  doi     = {10.1088/1367-2630/14/10/105020}
}

@article{Bartkiewicz2015,
  author  = {Bartkiewicz, Karol and
             Horodecki, Pawe{\l} and
             Lemr, Karel and
             Miranowicz, Adam and
             {\.Z}yczkowski, Karol},
  title   = {Method for universal detection of two-photon polarization entanglement},
  journal = {Phys. Rev. A},
  volume  = {91},
  number  = {3},
  pages   = {032315},
  year    = {2015},
  doi     = {10.1103/PhysRevA.91.032315}
}

@article{Pezze2016,
  author  = {Pezz{\`e}, Luca and
             Li, Yan and
             Li, Weidong and
             Smerzi, Augusto},
  title   = {Witnessing entanglement without entanglement witness operators},
  journal = {Proc. Natl. Acad. Sci. U.S.A.},
  volume  = {113},
  number  = {41},
  pages   = {11459--11464},
  year    = {2016},
  doi     = {10.1073/pnas.1603346113}
}

@article{Gray2018,
  author  = {Gray, Johnnie and
             Banchi, Leonardo and
             Bayat, Abolfazl and
             Bose, Sougato},
  title   = {Machine-Learning-Assisted Many-Body Entanglement Measurement},
  journal = {Phys. Rev. Lett.},
  volume  = {121},
  number  = {15},
  pages   = {150503},
  year    = {2018},
  doi     = {10.1103/PhysRevLett.121.150503}
}

@article{Virzi2019,
  author  = {Virz{\`i}, Salvatore and
             Rebufello, Enrico and
             Avella, Alessio and
             Piacentini, Fabrizio and
             Gramegna, Marco and
             Ruo Berchera, Ivano and
             Degiovanni, Ivo Pietro and
             Genovese, Marco},
  title   = {Optimal estimation of entanglement and discord in two-qubit states},
  journal = {Sci. Rep.},
  volume  = {9},
  number  = {1},
  pages   = {3030},
  year    = {2019},
  doi     = {10.1038/s41598-019-39334-8}
}

@article{Feldman2022,
  author  = {Feldman, Noa and
             Kshetrimayum, Augustine and
             Eisert, Jens and
             Goldstein, Moshe},
  title   = {Entanglement Estimation in Tensor Network States via Sampling},
  journal = {PRX Quantum},
  volume  = {3},
  number  = {3},
  pages   = {030312},
  year    = {2022},
  doi     = {10.1103/PRXQuantum.3.030312}
}

@article{Hofmann2003,
  author  = {Hofmann, Holger F. and
             Takeuchi, Shigeki},
  title   = {Violation of local uncertainty relations as a signature of entanglement},
  journal = {Phys. Rev. A},
  volume  = {68},
  number  = {3},
  pages   = {032103},
  year    = {2003},
  doi     = {10.1103/PhysRevA.68.032103}
}

@article{Li2011,
  author  = {Li, Chuan-Feng and
             Xu, Jin-Shi and
             Xu, Xiao-Ye and
             Li, Ke and
             Guo, Guang-Can},
  title   = {Experimental investigation of the entanglement-assisted entropic uncertainty principle},
  journal = {Nat. Phys.},
  volume  = {7},
  number  = {10},
  pages   = {752--756},
  year    = {2011},
  doi     = {10.1038/nphys2047}
}

@article{Carmi2019,
  author  = {Carmi, Avishy and
             Cohen, Eliahu},
  title   = {Relativistic independence bounds nonlocality},
  journal = {Sci. Adv.},
  volume  = {5},
  number  = {4},
  pages   = {eaav8370},
  year    = {2019},
  doi     = {10.1126/sciadv.aav8370}
}

@article{Cohen2020,
  author  = {Cohen, Eliahu and
             Carmi, Avishy},
  title   = {In Praise of Quantum Uncertainty},
  journal = {Entropy},
  volume  = {22},
  number  = {3},
  pages   = {302},
  year    = {2020},
  doi     = {10.3390/e22030302}
}

@article{Matsuyama2021,
  author  = {Matsuyama, Kengo and
             Hofmann, Holger F. and
             Iinuma, Masataka},
  title   = {Experimental investigation of the relation between measurement uncertainties and non-local quantum correlations},
  journal = {J. Phys. Commun.},
  volume  = {5},
  number  = {11},
  pages   = {115012},
  year    = {2021},
  doi     = {10.1088/2399-6528/ac3109}
}

@article{Atzori2024,
  author  = {Atzori, Francesco and
             Virz{\`i}, Salvatore and
             Rebufello, Enrico and
             Avella, Alessio and
             Piacentini, Fabrizio and
             Cusini, Iris and
             Haka, Henri and
             Villa, Federica and
             Gramegna, Marco and
             Cohen, Eliahu and
             Degiovanni, Ivo Pietro and
             Genovese, Marco},
  title   = {Experimental Test of Nonlocality Limits from Relativistic Independence},
  journal = {PRX Quantum},
  volume  = {5},
  number  = {4},
  pages   = {040351},
  year    = {2024},
  doi     = {10.1103/PRXQuantum.5.040351}
}

@article{deVicente2007Bloch,
  author  = {de Vicente, Julio I.},
  title   = {Separability criteria based on the {Bloch} representation of density matrices},
  journal = {Quantum Inf. Comput.},
  volume  = {7},
  pages   = {624},
  year    = {2007},
  doi     = {10.26421/QIC7.7-5}
}

@article{deVicente2007Concurrence,
  author  = {de Vicente, Julio I.},
  title   = {Lower bounds on concurrence and separability conditions},
  journal = {Phys. Rev. A},
  volume  = {75},
  pages   = {052320},
  year    = {2007},
  doi     = {10.1103/PhysRevA.75.052320}
}

@article{deVicente2008CM,
  author  = {de Vicente, Julio I.},
  title   = {Further results on entanglement detection and quantification from the correlation matrix criterion},
  journal = {J. Phys. A: Math. Theor.},
  volume  = {41},
  pages   = {065309},
  year    = {2008},
  doi     = {10.1088/1751-8113/41/6/065309}
}
\end{document}